\documentclass[aps,prapplied,reprint,onecolumn,amsmath,amssymb,floatfix]{revtex4-2}

\usepackage{graphicx}
\usepackage[T1]{fontenc}
\usepackage{bm}
\usepackage{hyperref}
\hypersetup{colorlinks=true,linkcolor=blue,citecolor=blue,urlcolor=blue}

\begin{document}

\title{Structure-dependent squeezing and readout performance of Josephson array parametric amplifiers: Kerr-free SNAIL cells outperform fluxonium and Blochnium}

\author{Ahmad Salmanogli}
\email{ahmadsalmanoghli@aybu.edu.tr}
\affiliation{Department of Electrical and Electronics Engineering, Ankara Yildirim Beyazit University, Ankara, Turkey}

\date{\today}

\begin{abstract}
Josephson parametric amplifiers provide quantum-limited amplification for superconducting-qubit readout and serve as key sources of squeezed microwave vacuum states. However, the influence of the nonlinear element's internal structure on amplifier performance has not been systematically investigated under comparable conditions. In this study, the SNAIL, fluxonium, and Blochnium configurations are examined as three operating regimes of a common superconducting loop comprising a small Josephson junction in parallel with a chain of $N$ larger junctions, characterized by the parameter $\beta_{L} = \alpha N$. We incorporate $M = 20$ identical cells into a 7 GHz array amplifier and derive the three-wave-mixing and Kerr nonlinearities directly from the exact cell potential. The analysis establishes that Kerr cancellation is possible only for $\beta_{L} < 1$, a condition satisfied by the SNAIL $(\beta_{L} = 0.45)$, but not by the fluxonium or Blochnium. Harmonic-balance and master-equation simulations are employed to evaluate gain, bandwidth, pump power, Stark shift, compression point, noise figure, squeezing spectra, and readout signal-to-noise ratio. All three architectures achieve 20 dB gain over a 9.60 MHz bandwidth, with 0.499 added noise quanta, but only the SNAIL array reaches the loss-limited squeezing of $-22.2$ dB $(-17.6$ and $-18.0$ dB for the fluxonium and Blochnium arrays). Nevertheless, their nonlinear characteristics produce substantial differences. The SNAIL array exhibits a $-116.9$ dBm 1 dB compression point, providing a $\sim$6.5 dB improvement over the alternatives. Conversely, the Blochnium requires 18 dB higher pump power and exhibits a $-238$ MHz frequency shift. For short arrays $(M \le 5)$, the residual Kerr nonlinearity degrades squeezing in the fluxonium and Blochnium architectures by 11--18 dB. Furthermore, chain self-resonances limit super-inductance-based implementations to single-cell configurations, which exhibit photon blockade and deliver only approximately 1 dB of quantum gain. A readout-oriented comparison shows that only the SNAIL array combines an assignment error of $2\times 10^{-3}$ after 200 ns with headroom for about 76 frequency-multiplexed readout tones. These results identify the Kerr-free SNAIL architecture as the most suitable candidate for robust, squeezing-enhanced superconducting-qubit readout.
\end{abstract}

\maketitle

\section{Introduction}

In superconducting quantum processors, qubit states are typically inferred through dispersive readout, in which the quantum-state-dependent response of a readout resonator is encoded in the amplitude and phase of a microwave probe signal reflected from or transmitted through the resonator \cite{ref1}. This measurement technique enables indirect, non-demolition interrogation of the qubit state \cite{ref2,ref3} by exploiting the interaction between the qubit and the resonator, without directly exciting the qubit transition. The informative signal contains only a few photons per measurement time, and a cryogenic high-electron-mobility-transistor (HEMT) amplifier \cite{ref4,ref5} adds the equivalent of five to twenty noise photons. Achieving fast, high-fidelity, single-shot qubit readout requires a low-noise first-stage amplification chain \cite{ref6}, ideally operating close to the fundamental quantum limit. For phase-preserving amplification, the minimum added noise is half a photon per mode, whereas phase-sensitive amplification can, in principle, achieve zero added noise in the amplified quadrature \cite{ref7,ref8}. These limits arise from the quantum constraints imposed on amplification processes and highlight the importance of quantum-limited amplifiers, such as Josephson parametric amplifiers (JPAs) \cite{ref9,ref10}, in superconducting quantum measurement architectures.

JPAs have emerged as key components of superconducting-qubit measurement architectures, providing near-quantum-limited amplification in both conventional and frequency-multiplexed readout configurations \cite{ref9,ref10}. Their practical implementation imposes several important performance requirements \cite{ref11,ref12,ref13,ref14,ref15}. First, the amplifier must minimize added noise to preserve the signal-to-noise ratio (SNR) and maximize readout fidelity. Second, it must accommodate the combined input power of multiple frequency-multiplexed readout tones while maintaining sufficient dynamic range and avoiding gain compression. Third, it must exhibit long-term operational stability, with minimal sensitivity to fluctuations in pump power, magnetic flux bias, and other operating conditions that may arise during extended calibration and quantum-computation sequences. Furthermore, the ability to generate high-quality squeezed microwave states provides an additional functionality, particularly in measurement regimes where vacuum fluctuations constitute a fundamental limitation on sensitivity and readout performance. A JPA is essentially a nonlinear resonant circuit incorporating Josephson junctions, in which parametric amplification is achieved by applying a pump signal at a frequency determined by the underlying nonlinear mixing mechanism. In three-wave mixing (3WM) \cite{ref12,ref16,ref17,ref18}, the pump frequency is typically close to twice the signal-resonator frequency, whereas in four-wave mixing (4WM) \cite{ref19,ref20,ref21}, it is generally close to the resonator frequency under the corresponding pump convention. Following the initial demonstrations of parametric amplification and de-amplification in Josephson circuits \cite{ref22}, JPA technology has progressed considerably, encompassing flux-tunable lumped-element and distributed architectures \cite{ref19}, nondegenerate ring-modulator amplifiers \cite{ref23}, and broadband implementations, as reviewed in Ref.~\cite{ref11}. An important consequence of degenerate parametric amplification is the simultaneous amplification and de-amplification of two orthogonal field quadratures. Accordingly, when a JPA is driven by a pump signal with vacuum fluctuations at its input, it can generate squeezed vacuum states \cite{ref19,ref24}. Subsequent developments have extended microwave squeezing to broadband operating regimes using traveling-wave parametric amplifiers \cite{ref25} and Kerr-free Josephson metamaterial platforms \cite{ref26}; parametric amplification and nonclassical correlations have also been investigated in cryogenic semiconductor circuits \cite{ref27}. Such squeezed microwave states offer a valuable resource for quantum measurement applications because they can suppress fluctuations below the vacuum-noise level in a selected quadrature, thereby improving measurement sensitivity when the amplification and detection stages are appropriately configured to exploit the generated squeezing \cite{ref28,ref29,ref30}.

The practical limit of both amplification and squeezing is set by the nonlinearity that the junctions bring with them. The quartic (Kerr) part of the Josephson potential shifts the resonance as photons accumulate, which compresses the gain, rotates and distorts the squeezing ellipse and introduces non-Gaussian corrections near the parametric threshold \cite{ref31,ref32}. One effective strategy for improving the dynamic range of JPA is to distribute the superconducting phase across an array of Josephson junctions, thereby reducing the effective Kerr nonlinearity and increasing the saturation power \cite{ref19,ref33,ref34}. An alternative approach involves engineering the nonlinear circuit element itself through the incorporation of advanced superconducting devices, such as Fluxonium \cite{ref35,ref36,ref37} and Blochnium \cite{ref38,ref39}, which provide additional flexibility in tailoring the circuit's nonlinear response. Another promising approach employs the superconducting nonlinear asymmetric inductive element (SNAIL), consisting of a small Josephson junction connected in parallel with a series array of larger junctions and threaded by an external magnetic flux. This configuration introduces a flux-tunable third-order nonlinearity, enabling efficient 3WM \cite{ref17}. In SNAIL-based Josephson junction arrays, the effective Kerr coefficient can be tuned close to or through zero while maintaining a finite three-wave-mixing interaction. This independent control of nonlinear processes suppresses unwanted self-phase modulation and enhances the amplifier's dynamic range and saturation power \cite{ref40,ref41,ref42,ref43}. The loop that defines the SNAIL is also the loop that defines two of the most coherent superconducting qubits. In the fluxonium a small junction is shunted by a super-inductance made of about a hundred large junctions \cite{ref35,ref36,ref44}, which yields long coherence times and strongly anharmonic transitions \cite{ref37,ref45}. In the Blochnium the chain is lengthened until its impedance far exceeds the resistance quantum; the junction phase delocalizes and the relevant variable becomes the quasi-charge, so that the circuit is the charge--flux dual of the transmon \cite{ref38,ref46,ref47}. These three circuits differ only in the size of the small junction relative to the chain junctions, in the number of chain junctions and in the charging regime. It is therefore natural to ask how this structural difference propagates into the performance of an amplifier built from such cells, and in particular into the squeezing it generates.

These elements have so far been studied in separate contexts and with different design rules, so that their consequences for an amplifier cannot be read off from the published results. In this work they are compared within a unified model. Each structure is described by the same cell potential with two parameters, the junction ratio $\alpha$ and the chain length N, and the screening ratio $\beta_{L} = \alpha N$ distinguishes the single-well SNAIL $(\beta_{L}<1)$ from the multi-well fluxonium and Blochnium $(\beta_{L}>>1)$. Arrays of $M$ identical cells are designed to resonate at the same frequency with the same charging energy, port coupling and internal loss. We derive the nonlinear coefficients analytically, prove that a Kerr-free flux exists only for $\beta_{L}<1$, and evaluate gain, bandwidth, pump power, pump-induced Stark shift and 1-dB compression point with a harmonic-balance model that keeps the exact potential. Squeezing is computed both from Gaussian input--output theory \cite{ref8,ref48,ref49} and from a Lindblad master equation \cite{ref50,ref51} with the Kerr and sixth-order terms, whose output spectrum is obtained with the quantum regression theorem \cite{ref52,ref53}. The added noise, noise figure and readout signal-to-noise ratio (SNR) of a realistic cryogenic chain complete the analysis, and the self-resonances of the junction chains set the dilution that each structure can actually reach. Comparative analyses of this kind, based on quantum correlation, signal-to-noise ratio and fidelity, have been reported for other classes of quantum hardware \cite{ref54}.

The paper is organized as follows: Section~II introduces the array amplifier, the three cells, their Hamiltonians and critical parameters, the theory of degenerate amplification and squeezing, and the readout figures of merit. Section~III presents the simulations: structure-resolved nonlinearity, amplifier performance, squeezing and its dependence on array dilution, the readout SNR, and a readout-oriented comparison of the three options for a quantum-computing readout circuit. Section~IV summarizes the conclusions. Finally, all derivations, numerical methods and validations are collected in the Appendices.

\section{Theoretical background}

\subsection{Josephson-array parametric amplifier}

\begin{figure*}[tb]
\centering
\includegraphics[width=\textwidth]{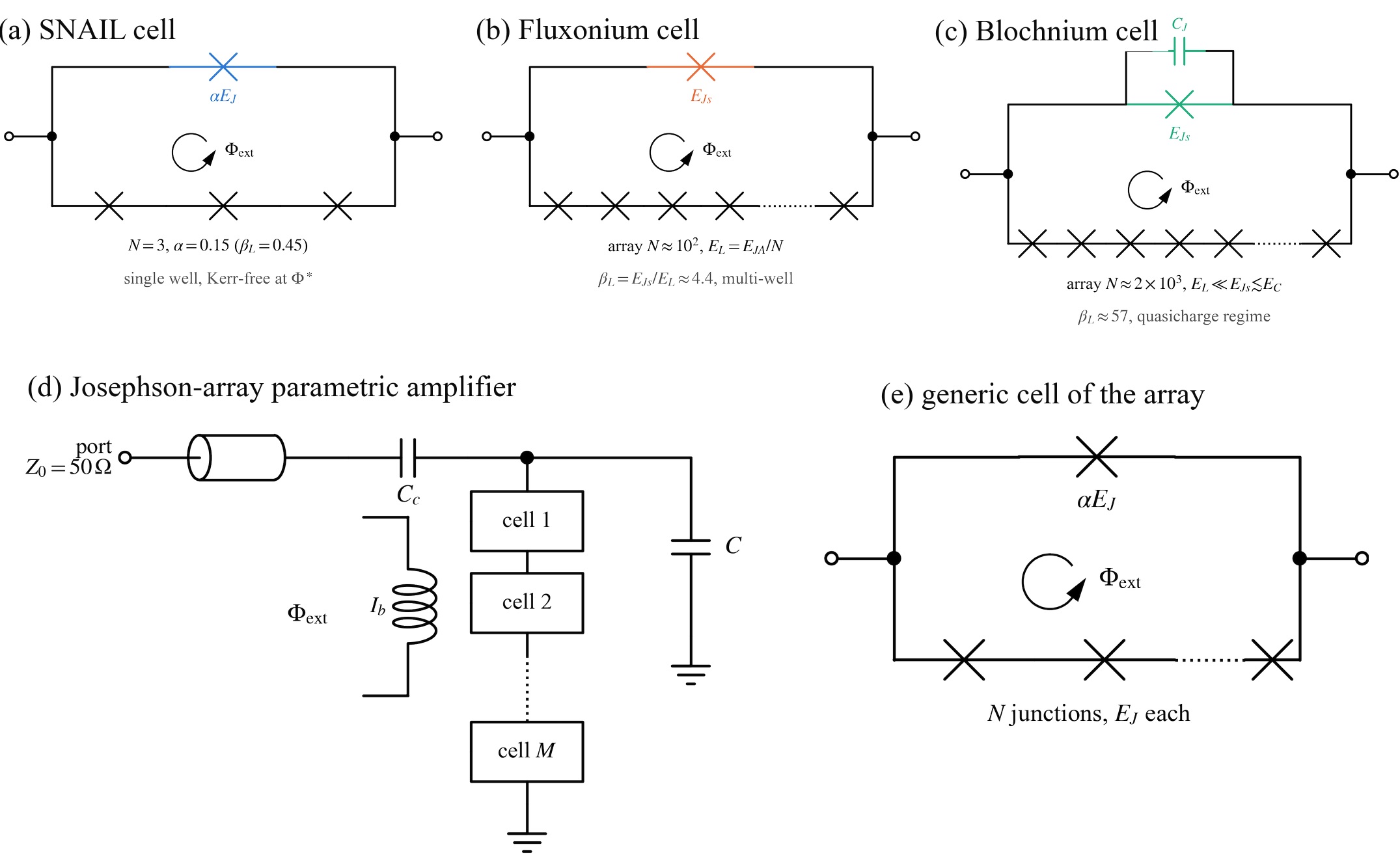}
\caption{Circuit schematics. (a) SNAIL cell: a small junction $(\alpha E_{J})$ in a loop with $N = 3$ larger junctions. (b) Fluxonium cell: a small junction shunted by a super-inductance made of a chain of $N\sim 100$ junctions, $\beta_{L} = E_{\mathrm{Js}}/E_{L}$ $>1$. (c) Blochnium cell: a small junction with $E_{\mathrm{Js}}\lesssim E_{C}$ (its capacitance $C_{J}$ is drawn explicitly) shunted by a chain of $N\sim 2000$ junctions, $\beta_{L}\sim 57$. (d) Josephson-array parametric amplifier: $M$ identical cells in series, shunt capacitance $C$, coupling capacitor $C_{c}$ to the 50 $\Omega$ port, flux bias $I_{b}$; signal and pump enter, the amplified signal and the squeezed vacuum leave through the same port. (e) Generic cell and its potential, Eq.~\eqref{eq:1}.}
\label{fig:1}
\end{figure*}

Figure~\ref{fig:1} illustrates the circuits compared in this work. Figs.~\ref{fig:1}(a)--\ref{fig:1}(c) show the three nonlinear cells drawn in the same way, to emphasize that they share one topology: a superconducting loop that contains a single small Josephson junction in one branch and a series chain of $N$ larger, nominally identical junctions in the other, threaded by an external magnetic flux $\Phi_{\mathrm{ext}}$ \cite{ref17,ref35,ref38}. In the SNAIL of Fig.~\ref{fig:1}(a) the chain is short $(N = 3)$ and the small junction (blue) has a sizeable fraction $\alpha = 0.15$ of the Josephson energy of a chain junction. In the fluxonium of Fig.~\ref{fig:1}(b) the chain contains $N \approx 10^{2}$ junctions and acts as an almost linear super-inductance, with inductive energy $E_{L} = E_{\mathrm{JA}}/N$, that shunts the small junction $E_{\mathrm{Js}}$ (orange). In the Blochnium of Fig.~\ref{fig:1}(c) the chain is lengthened to $N \approx 2\times 10^{3}$ junctions and the small junction is in the charge regime, $E_{\mathrm{Js}} \lesssim E_{C}$, which is why its capacitance $C_{J}$ is drawn explicitly (green). The three cells therefore differ only in the two numbers $\alpha$ and $N$ and in the charging regime of the small junction, a difference that is condensed into the screening ratio $\beta_{L} = \alpha N$ quoted under each panel. Fig.~\ref{fig:1}(d) shows how any of these cells are turned into an amplifier, and Fig.~\ref{fig:1}(e) defines the generic cell used in the analysis.

The amplifier of Fig.~\ref{fig:1}(d) is a chain of $M$ identical cells in series, shunted by a capacitance $C$ with charging energy $E_{C} = e^{2}/2C$ and coupled through a capacitor $C_{c}$ to a 50 $\Omega$ transmission line that sets the external decay rate $\kappa_{\mathrm{ext}}$; internal dissipation adds $\kappa_{\mathrm{int}} = \omega_{a}/Q_{i}$, where $Q_{i}$ is the internal quality factor, and $\kappa = \kappa_{\mathrm{ext}} + \kappa_{\mathrm{int}}$ is the total linewidth of the mode. A dc current $I_{b}$ in an on-chip flux line threads the same flux $\Phi_{\mathrm{ext}}$ through every cell. Pump, signal and output share the same port, so that the device operates in reflection and a circulator separates the incoming from the outgoing waves (Fig.~\ref{fig:2}) \cite{ref40,ref42}. In the following, the cell potential is derived, although it has been called the SNAIL potential \cite{ref17}, the analysis is not restricted to the SNAIL: all three structures are described by it, for some reasons. (i) \textit{Topology:} The circuits of Figs.~\ref{fig:1}(a)--\ref{fig:1}(c) are electrically the same loop. The SNAIL potential is simply the Josephson energy of this loop written for arbitrary $\alpha$ and $N$, and the fluxonium and Blochnium Hamiltonians follow from it in the limits $N \gg 1$ and $E_{\mathrm{Js}}$ and $E_{C}$ (Secs.~II C and II D) \cite{ref17,ref36,ref38}. (ii) \textit{Fair comparison:} One potential allows the three amplifiers to be designed with identical rules (the same $\omega_{a}$, $E_{C}$, $M$, $\kappa_{\mathrm{ext}}$ and $Q_{i})$, so that every difference in performance can be traced back to $\alpha$ and $N$ alone. (iii) \textit{Generality:} The expansion coefficients, the Kerr-free condition, the Stark shift and the dilution laws derived below hold for every member of this family and have to be derived only once. The SNAIL is discussed first (Sec.~II B) because its regime, $\beta_{L} < 1$, is the one in which the potential has a single well, which makes it the natural reference. Each cell [Fig.~\ref{fig:1}(e)] is a superconducting loop formed by a small junction with Josephson energy $\alpha E_{J}$ and a chain of $N$ junctions with Josephson energy $E_{J}$ each, threaded by the flux $\Phi_{\mathrm{ext}}$, with reduced flux $\varphi_{\mathrm{ext}} = 2\pi \Phi_{\mathrm{ext}}/\Phi_{0}$. Fluxoid quantization requires the phase $\varphi$ across the small junction and the phases $\theta_{j}$ of the chain junctions to satisfy $\varphi - \Sigma_{j}\theta_{j} = \varphi_{\mathrm{ext}}$ (mod $2\pi)$ \cite{ref55}. If the chain junctions are identical and their internal modes lie far above the signal (Sec.~III E), the phase divides equally among them, $\theta_{j} = (\varphi - \varphi_{\mathrm{ext}})/N$, and the sum of the Josephson energies of the $N + 1$ junctions, $-\alpha E_{J} \cos \varphi - \Sigma_{j}E_{J} \cos \theta_{j}$, gives the cell potential \cite{ref17,ref55} introduced as:

\begin{equation}
U_{\mathrm{cell}}(\varphi)=-\alpha E_{J}\cos\varphi-NE_{J}\cos\left(\frac{\varphi-\varphi_{\mathrm{ext}}}{N}\right)=E_{J}\,u(\varphi),\qquad u(\varphi)=-\alpha\cos\varphi-N\cos\left(\frac{\varphi-\varphi_{\mathrm{ext}}}{N}\right)
\label{eq:1}
\end{equation}

where $\varphi$ is the gauge-invariant phase difference across the cell, which equals the phase across the small junction; $E_{J} = (\Phi_{0}/2\pi)I_{c}$ is the Josephson energy of one chain junction with critical current $I_{c}$; $\alpha E_{J}$ $(\alpha < 1)$ is the Josephson energy of the small junction; $N$ is the number of chain junctions; $\Phi_{0} = h/2e$ is the flux quantum; and $u(\varphi)$ is the dimensionless cell potential in units of $E_{J}$. The first term of Eq.~\eqref{eq:1} is the energy of the small junction and the second term is the energy of the $N$ chain junctions, each of which carries the phase $(\varphi - \varphi_{\mathrm{ext}})/N$; because the cosine is even, it coincides with the form $-NE_{J}$ $\cos [(\varphi_{\mathrm{ext}} - \varphi)/N]$ used in Ref.~\cite{ref17}. For $M$ identical cells in series the phase $\hat{\varphi}$ across the array also divides equally among the cells (Appendix~A), and the single-mode Hamiltonian of the amplifier expresses \cite{ref40,ref41} as:

\begin{equation}
\hat{H}=4{{E}_{C}}{{\hat{n}}^{2}}+M{{E}_{J}}u\left( \frac{{\hat{\varphi }}}{M} \right),\qquad \left[ \hat{\varphi },\hat{n} \right]=i
\label{eq:2}
\end{equation}

Here $\hat{\varphi}$ is the phase across the whole array, i.e. the node phase of the shunt capacitor, and $\hat{n}$ the number of Cooper pairs that have charged this capacitor; the two are canonically conjugate. $E_{C} = e^{2}/2C$ is the charging energy of the node $(C$ includes the coupling capacitance $C_{c})$, and $ME_{J}u(\hat{\varphi}/M)$ is the Josephson energy of $M$ cells, each carrying the phase $\hat{\varphi}/M$. The first term is the electrostatic (kinetic) energy and the second term is the Josephson (potential) energy of the circuit. To obtain a weakly nonlinear oscillator description from Eq.~\eqref{eq:2}, the cell potential is expanded in a Taylor series about its minimum, $\varphi_{\min}$, satisfying $u'(\varphi_{\min}) = 0$. The $k^{\mathrm{th}}$ derivative of the potential evaluated at this equilibrium point is denoted by $c_{k}$ \cite{ref17,ref40}:

\begin{equation}
u({{\varphi }_{\min }}+\vartheta )=u({{\varphi }_{\min }})+\sum\limits_{k\ge 2}{\frac{{{c}_{k}}}{k!}}{{\vartheta }^{k}},\qquad {{c}_{k}}={{u}^{(k)}}({{\varphi }_{\min }})
\label{eq:3}
\end{equation}

where $\vartheta = \varphi - \varphi_{\min}$ is the deviation of the cell phase from equilibrium, and the coefficients $c_{k} = d^{k}u/d\varphi^{k}$ at $\varphi_{\min}$ $(k \ge 2)$ are dimensionless: $c_{2} > 0$ is the curvature of the well, i.e. the inverse inductance of a cell in units of the chain-junction inductance $L_{J} = (\Phi_{0}/2\pi)^{2}/E_{J}$ (the cell inductance is $L_{J}/c_{2}$ and the array inductance $ML_{J}/c_{2})$; $c_{3}$ measures the asymmetry of the well and generates three-wave mixing; and $c_{4}$ is the quartic (Kerr) coefficient. Inserting Eq.~\eqref{eq:3} into Eq.~\eqref{eq:2} and writing the deviation of the array phase from its equilibrium value as $\hat{\Theta}=\hat{\varphi}-M\varphi_{\min}=M\hat{\vartheta}$, each cell carrying $\vartheta = \Theta /M$, the Hamiltonian becomes, up to a constant \cite{ref40,ref55},

\begin{equation}
\hat{H}=4{{E}_{C}}{{\hat{n}}^{2}}+\frac{M{{E}_{J}}{{c}_{2}}}{2}{{\left( \frac{{\hat{\Theta }}}{M} \right)}^{2}}+\sum\limits_{k\ge 3}{\frac{(M{{E}_{J}}){{c}_{k}}}{k!}{{\left( \frac{{\hat{\Theta }}}{M} \right)}^{k}}}
\label{eq:4}
\end{equation}

The prefactor of each order follows from $M$ cells that contribute $ME_{J}c_{k}(\Theta /M)^{k}/k!$ each. The quadratic part of Eq.~\eqref{eq:4} is a harmonic oscillator with inductive energy $E_{J}c_{2}/M$. It is diagonalized by the ladder operators $\hat{a}$ and $\hat{a}^{\dagger}$ through $\hat{\Theta}={{\varphi}_{\text{zpf}}}(\hat{a}+{{\hat{a}}^{\dagger}})$ and
\begin{equation*}
\hat{n}=-i(\hat{a}-{{\hat{a}}^{\dagger }})/2{{\varphi }_{\text{zpf}}}
\end{equation*}
, which preserve the commutator; requiring the non-resonant terms $\hat{a}^{2}$ and $\hat{a}^{\dagger2}$ of the kinetic and potential energies to cancel fixes $\varphi_{\mathrm{zpf}}$ and leaves $\hbar{{\omega}_{a}}({{\hat{a}}^{\dagger}}\hat{a}+1/2)$ with (Appendix~A) \cite{ref40,ref55}, and $\omega_{a}$ and $\varphi_{\mathrm{zpf}}$ are introduced as:

\begin{equation}
\hbar {{\omega }_{a}}=\sqrt{\frac{8{{E}_{C}}{{E}_{J}}{{c}_{2}}}{M}},\qquad {{\varphi }_{\text{zpf}}}={{\left( \frac{2{{E}_{C}}M}{{{E}_{J}}{{c}_{2}}} \right)}^{1/4}}
\label{eq:5}
\end{equation}

where $\omega_{a}$ is the angular resonance frequency of the array (signal) mode, $\hbar$ the reduced Planck constant and $\varphi_{\mathrm{zpf}}$ the zero-point fluctuation of the array phase, i.e. its root-mean-square value in the ground state, $\langle0|\hat{\Theta}^{2}|0\rangle=\varphi_{\mathrm{zpf}}^{2}$. Combining the two expressions of Eq.~\eqref{eq:2}, gives $\varphi_{\mathrm{zpf}}^{2} = 4E_{C}/\hbar \omega_{a} = \pi Z_{a}/R_{Q}$, where $Z_{a} = 1/\omega_{a}C$ is the characteristic impedance of the mode and $R_{Q} = h/4e^{2} \approx 6.45$ $k\Omega$ is the superconducting resistance quantum; in this design $(Z_{a} \approx 117$ $\Omega)$ leads to $\varphi_{\mathrm{zpf}} = 0.239$. Substituting the same transformation into the higher-order terms of Eq.~\eqref{eq:4} gives the nonlinear Hamiltonian, in which every order of the potential is diluted by a power of $M$ \cite{ref40,ref41}:

\begin{equation}
\hat{H}=\hbar {{\omega }_{a}}{{\hat{a}}^{\dagger }}\hat{a}+\sum\limits_{k\ge 3}{{{g}_{k}}}{{\left( \hat{a}+{{{\hat{a}}}^{\dagger }} \right)}^{k}},\qquad {{g}_{k}}=\frac{{{E}_{J}}{{c}_{k}}\varphi _{\text{zpf}}^{k}}{k!{{M}^{k-1}}}
\label{eq:6}
\end{equation}

where $\hat{a}$ $(\hat{a}^{\dagger})$ denote the annihilation and creation operators, respectively, for photons in the array mode. The zero-point energy contribution has been omitted, while $g_{k}$ represents the $k^{\mathrm{th}}$ nonlinear coupling strength expressed in energy units. The factor $M^{1-k}$ accounts for the nonlinear dilution associated with the junction array: because the total superconducting phase is distributed uniformly across $(M)$ cells, each cell experiences only a fraction $(1/M)$ of the total phase. Consequently, the $k^{\mathrm{th}}$ nonlinear contribution scales as $M^{-k}$ per cell, while the combined contribution from all $(M)$ cells scales as $(M^{1-k})$. In this expansion, the $(k=3)$ term describes three-wave mixing (3WM), which enables the conversion of a pump photon into two lower-frequency photons, as discussed in Section~II E, whereas the $(k=4)$ term gives rise to the Kerr nonlinearity. In the absence of an external pump, the cubic interaction does not contain a photon-number-conserving contribution at first order; nevertheless, it can generate effective nonlinear corrections through second-order perturbation processes \cite{ref40,ref41}. Keeping the number-conserving part of the quartic term, ${{(\hat{a}+{{\hat{a}}^{\dagger}})}^{4}}\to 6{{\hat{a}}^{\dagger 2}}{{\hat{a}}^{2}}+12{{\hat{a}}^{\dagger}}\hat{a}+3$, and adding the second-order energy shift of the cubic term, $-(g_{3}^{2}/\hbar{{\omega}_{a}})(30{{n}^{2}}+30n+11)$, gives the energies $E_{n}$ of the Fock states $|n\rangle$ (Appendix~A). The Kerr coefficient measures how much the transition frequency of the mode changes when one photon is added. Starting from the ground state, the first photon costs the energy $E_{1} - E_{0}$ (transition 0 $\to$ 1) and the second photon the energy $E_{2} - E_{1}$ (transition 1 $\to$ 2). For a linear (harmonic) oscillator both are equal to $\hbar \omega_{a}$, so that their difference, $K = (E_{2} - E_{1}) - (E_{1} - E_{0}) = E_{2} - 2E_{1} + E_{0}$, vanishes; a nonzero value is caused only by the nonlinearity. It is the discrete second derivative of the level energies with respect to the photon number. With the level energies of Eq.~\eqref{eq:A8} in Appendix~A, $E_{n} \approx \hbar \omega_{a}n + 6g_{4}(n^{2} + n) - (g_{3}^{2}/\hbar \omega_{a})(30n^{2} + 30n + 11)$, the two transition energies are \cite{ref40,ref41}

\begin{equation}
E_{1}-E_{0}=\hbar\omega_{a}+12g_{4}-\frac{60g_{3}^{2}}{\hbar\omega_{a}},\qquad E_{2}-E_{1}=\hbar\omega_{a}+24g_{4}-\frac{120g_{3}^{2}}{\hbar\omega_{a}}\qquad\Rightarrow\qquad K=12g_{4}-\frac{60g_{3}^{2}}{\hbar\omega_{a}}
\label{eq:7}
\end{equation}

The quartic term contributes $6g_{4}[(4 + 2)$ $-$ (1 + $1)] = 24g_{4}$ to the second transition and $12g_{4}$ to the first, and the cubic term $-(g_{3}^{2}/\hbar \omega_{a})(191 - 71) = -120g_{3}^{2}/\hbar \omega_{a}$ and $-60g_{3}^{2}/\hbar \omega_{a}$; the differences, $12g_{4}$ and $-60g_{3}^{2}/\hbar \omega_{a}$, are the two contributions to $K$. Each additional photon therefore shifts the next transition by $K/\hbar$, downward for $K < 0$ and upward for $K > 0$. In the simulations, the same quantity is evaluated from the exact spectrum of Eq.~\eqref{eq:2} [Eq.~\eqref{eq:A11}, Appendix~A]. In terms of $K$, the low-energy Hamiltonian is a Kerr oscillator \cite{ref40,ref41} expressed as:

\begin{equation}
{{\hat{H}}_{\text{eff}}}=\hbar {{\omega }_{{{a}'}}}{{\hat{a}}^{\dagger }}\hat{a}+\frac{K}{2}{{\hat{a}}^{\dagger 2}}{{\hat{a}}^{2}},\qquad K=12\left( {{g}_{4}}-\frac{5g_{3}^{2}}{\hbar {{\omega }_{a}}} \right)
\label{eq:8}
\end{equation}

In this $\mathrm{equation},{{\omega}_{{{a}'}}}={{\omega}_{a}}+K/\hbar$ is the frequency of the 0 $\to$ 1 transition, re-normalized by the nonlinearity, and $K$ is the self-Kerr coefficient: each photon added to the mode shifts its frequency by $K/\hbar$. Eq.~\eqref{eq:8} reveals the competition between the direct quartic contribution, $(12g_{4})$, and the effective nonlinear contribution arising from the cubic interaction, $-60g_{3}^{2}/\hbar \omega_{a}$. Because the cubic contribution is always negative, $K$ can vanish only where $g_{4} > 0$, i.e. where $c_{4} > 0$; this is the origin of the Kerr-free point of Sec.~II B. Throughout this work the arrays are compared at a fixed resonance frequency and charging energy, i.e. $E_{J}$ is chosen such that $\omega_{a}/2\pi = 7$ GHz. Then $\varphi_{\mathrm{zpf}}^{2} = 4E_{C}/\hbar \omega_{a}$ is the same for every structure, and Eq.~\eqref{eq:5} introduces $E_{J}c_{2}\varphi_{\mathrm{zpf}}^{2} = M\hbar \omega_{a}/2$. Using this relation to eliminate $E_{J}$ from $g_{3}$ and $g_{4}$ of Eq.~\eqref{eq:6} and inserting them into Eq.~\eqref{eq:8}, Eq.~\eqref{eq:5}--Eq.~\eqref{eq:8} reduce to two dimensionless structure factors \cite{ref40} (Appendix~A) introduced as:

\begin{equation}
{{g}_{3}}={{\tilde{g}}_{3}}\frac{\sqrt{{{E}_{C}}\hbar {{\omega }_{a}}}}{M},\qquad K=\tilde{K}\frac{{{E}_{C}}}{{{M}^{2}}},\qquad {{\tilde{g}}_{3}}=\frac{{{c}_{3}}}{6{{c}_{2}}},\qquad \tilde{K}=\frac{{{c}_{4}}}{{{c}_{2}}}-\frac{5}{3}\frac{c_{3}^{2}}{c_{2}^{2}}
\label{eq:9}
\end{equation}

In Eq.~\eqref{eq:9}, $\tilde{g}_{3}$ is the dimensionless three-wave-mixing factor and $\tilde{K}$ the dimensionless Kerr factor; the dimensionless quartic factor $\tilde{g}_{4}$, which enters $\tilde{K}$ together with $\tilde{g}_{3}$, is introduced in Eq.~\eqref{eq:10}. They depend only on the cell, through $c_{2}$, $c_{3}$ and $c_{4}$ (i.e. on $\alpha$, $N$ and $\varphi_{\mathrm{ext}})$, whereas the energy scales $\sqrt{E_{C}\hbar \omega_{a}}/M$ and $E_{C}/M^{2}$ depend only on the array design; for $E_{C}/h = 0.1$ GHz, $\omega_{a}/2\pi = 7$ GHz and $M = 20$ they equal $h \times 41.8$ MHz and $h \times 250$ kHz. Eq.~\eqref{eq:9} therefore separates the role of the cell structure $({{\tilde{g}}_{3}},\tilde{K})$ from that of the array design $(E_{C}$, $M)$: the array dilutes the Kerr coefficient as $M^{-2}$ but the 3WM coupling only as $M^{-1}$, whereas the cell decides $\mathrm{whether}\tilde{K}\mathrm{can}$ vanish at all. The quartic coupling $g_{4}$ of Eq.~\eqref{eq:6} has a dimensionless form of the same kind. Using Eq.~\eqref{eq:5} in the form $E_{J}c_{2}\varphi_{\mathrm{zpf}}^{2} = M\hbar \omega_{a}/2$, as for Eq.~\eqref{eq:9}, it becomes [Appendix~A, Eq.~\eqref{eq:A10}] \cite{ref40,ref41}:

\begin{equation}
g_{4}=\tilde{g}_{4}\frac{E_{C}}{M^{2}},\qquad\tilde{g}_{4}=\frac{c_{4}}{12c_{2}},\qquad\tilde{K}=12\tilde{g}_{4}-60\tilde{g}_{3}^{2}
\label{eq:10}
\end{equation}

Thus, $\tilde{g}_{4} = c_{4}/12c_{2}$ is the dimensionless quartic (direct Kerr) factor and $-60\tilde{g}_{3}^{2}$ the dimensionless cubic contribution; their sum is the Kerr factor $\tilde{K}$ of Eq.~\eqref{eq:9}. Eq.~\eqref{eq:9} lists only ${{\tilde{g}}_{3}}$ and $\tilde{K}$ because these two combinations are all that the amplifier needs: $\tilde{g}_{3}$ sets the parametric coupling $\mathrm{and}\tilde{K}\mathrm{the}$ Kerr shift. The values of Table~\ref{tab:1} show how the two parts combine. For the SNAIL at its Kerr-free flux, $12\tilde{g}_{4} = +0.297$ and $-60\tilde{g}_{3}^{2} = -0.297$ cancel exactly, because $c_{4} > 0$ near $\Phi_{0}/2$. For the fluxonium, $12\tilde{g}_{4} = -0.790$ and $-60\tilde{g}_{3}^{2} = -0.383$ are both negative and add up $\mathrm{to}\tilde{K} = -1.173$, and for the Blochnium, $12\tilde{g}_{4} = -0.983$ and $-60\tilde{g}_{3}^{2} = -0.004$ $\mathrm{give}\tilde{K}=$ $-0.987$. A Kerr-free point therefore requires a positive quartic factor, which the long-chain cells cannot provide that (Sec.~II C).

\subsection{SNAIL}

Figure~\ref{fig:1}(a) shows the SNAIL \cite{ref17}: a superconducting loop in which one small junction (blue cross, Josephson energy $\alpha E_{J})$ is placed in parallel with a short chain of $N$ large junctions (black crosses, $E_{J}$ each; usually $N = 2$ or 3). The loop is threaded by the flux $\Phi_{\mathrm{ext}}$, and the element is connected to the rest of the circuit through its two terminal nodes. The adjective asymmetric refers to the different number and size of the junctions in the two branches. Because the two branches respond differently to the phase, a flux bias makes the potential an asymmetric (non-even) function of $\varphi$ and creates the cubic term needed for 3WM, whereas a symmetric dc SQUID $(N = 1$, $\alpha = 1)$ produces only even orders \cite{ref17,ref40}. When a single SNAIL is shunted by a capacitance $C$ $(M = 1)$, its complete Hamiltonian is \cite{ref17,ref40} presented as:

\begin{equation}
\hat{H}_{S}=4E_{C}\hat{n}^{2}-\alpha E_{J}\cos\hat{\varphi}-NE_{J}\cos\left(\frac{\hat{\varphi}-\varphi_{\mathrm{ext}}}{N}\right)
\label{eq:11}
\end{equation}

where $\hat{n}$ and $\hat{\varphi}$ are the Cooper-pair number and the phase of the node between the SNAIL and the capacitor, $E_{C} = e^{2}/2C$, and the two cosines are the Josephson energies of the small junction and of the chain, Eq.~\eqref{eq:1}; Eq.~\eqref{eq:2} is the generalization of Eq.~\eqref{eq:11} to $M$ cells. The potential is single valued, i.e. it has one minimum in every period $2\pi N$ of $\varphi$, when the chain is stiff compared with the small junction. Treating the chain as a linear inductance $NL_{J}$ and the small junction as an inductance $L_{J}/\alpha$, this is the familiar rf-SQUID condition that the loop inductance be smaller than the Josephson inductance of the small junction, $NL_{J} < L_{J}/\alpha$, i.e. $\alpha < 1/N$ or $\beta_{L} = \alpha N < 1$ (Appendix~B) \cite{ref17,ref56}. The equilibrium phase follows from the stationarity condition $u'(\varphi_{\min}) = 0$, which states that the supercurrent $\alpha I_{c}*\sin (\varphi_{\min})$ through the small junction is balanced by the supercurrent through the chain, and the expansion coefficients follow from successive derivatives of Eq.~\eqref{eq:1}, each derivative of the chain term bringing a factor $1/N$ from the chain rule \cite{ref17,ref40}:

\begin{equation}
\alpha \sin {{\varphi }_{\min }}+\sin \theta =0,\qquad \theta =\frac{{{\varphi }_{\min }}-{{\varphi }_{\text{ext}}}}{N}
\label{eq:12}
\end{equation}

\begin{equation}
{{c}_{2}}=\alpha \cos {{\varphi }_{\min }}+\frac{\cos \theta }{N},\qquad {{c}_{3}}=-\alpha \sin {{\varphi }_{\min }}-\frac{\sin \theta }{{{N}^{2}}},\qquad {{c}_{4}}=-\alpha \cos {{\varphi }_{\min }}-\frac{\cos \theta }{{{N}^{3}}}
\label{eq:13}
\end{equation}

In Eqs.~\eqref{eq:12} and (13), $\varphi_{\min}$ is the equilibrium phase of the small junction, $\theta = (\varphi_{\min} - \varphi_{\mathrm{ext}})/N$ is the equilibrium phase across each chain junction, and $c_{2}$, $c_{3}$ and $c_{4}$ are the curvature, cubic and quartic coefficients of Eq.~\eqref{eq:3} at the minimum. At zero flux the potential is symmetric, $\varphi_{\min} = \theta = 0$, so that $c_{3} = 0$ and $c_{4} = -\alpha - 1/N^{3} < 0$: the element is a weak, negative Kerr nonlinearity without 3WM. A flux bias breaks the symmetry and creates $c_{3} \neq 0$. Moreover, the small-junction contribution to $c_{4}$, $-\alpha \cos \varphi_{\min}$, changes sign when $\varphi_{\min}$ passes $\pi /2$, so that near $\Phi_{0}/2$ the quartic term becomes positive and can compensate the always negative cubic contribution to $K$. Setting $\tilde{K} = 0$ in Eq.~\eqref{eq:9} and multiplying by $c_{2}^{2}$ gives the condition for this cancellation at a flux $\Phi^{*}$ \cite{ref40,ref41}:

\begin{equation}
\tilde{K}=0\quad \Leftrightarrow \quad {{c}_{2}}{{c}_{4}}=\frac{5}{3}c_{3}^{2},\qquad {{c}_{3}}\ne 0
\label{eq:14}
\end{equation}

Together with Eqs.~\eqref{eq:12} and (13), Eq.~\eqref{eq:14} is a single transcendental equation for $\varphi_{\mathrm{ext}}$, which we solve numerically by bracketing the sign change of $c_{2}c_{4} - 5c_{3}^{2}/3$ along the ground-state branch \cite{ref40,ref41}; the condition $c_{3} \neq 0$ excludes trivial solutions without 3WM. The SNAIL is thus controlled by five critical parameters with distinct roles. (i) The junction ratio $\alpha$ sets the asymmetry of the loop: it must satisfy $\alpha < 1/N$ for a single-well potential and must exceed a minimum value for a Kerr-free flux to exist $(\alpha \gtrsim 0.04$ for $N = 3$, Appendix~B). (ii) The chain length $N$ determines how the phase is shared between the two branches; $N = 2$ or 3 keeps the chain nonlinear enough for $c_{4}$ to change sign, and $N + 1 = 4$ junctions per cell keep the total junction count of the array low (Sec.~III E). (iii) The external flux $\Phi_{\mathrm{ext}}$ tunes $c_{2}$, $c_{3}$ and $c_{4}$ continuously; it selects the operating point $\Phi^{*}$ and, through $c_{2}(\Phi_{\mathrm{ext}})$, the resonance frequency. (iv) The number of cells $M$ dilutes the nonlinearities [Eq.~\eqref{eq:9}] and raises the saturation power as $M^{2}$ (Sec.~III C). (v) The junction inductance $L_{J} = (\Phi_{0}/2\pi)^{2}/E_{J}$, or equivalently the critical current $I_{c}$, sets together with $c_{2}$ and $M$ the array inductance $ML_{J}/c_{2}$ and hence the resonance frequency [Eq.~\eqref{eq:5}]. For $N = 3$ we choose $\alpha = 0.15$ $(\beta_{L} = 0.45)$, for which the Kerr-free flux is $\Phi^{*} = 0.424\Phi_{0}$ with $c_{2} = 0.227$ and $\tilde{g}_{3}=-0.0703$; the 7-GHz array of $M = 20$ cells then requires $E_{J}/h = 5,393$ GHz, i.e. $I_{c} = 10.9$ $\mu A$ and $L_{J} = 30.3$ pH per chain junction (Table~\ref{tab:2}). This choice balances two opposite trends, shown in Fig.~\ref{fig:3}(a) \cite{ref40,ref41}. Figure~\ref{fig:3} collects the parameter dependences of the three cells that motivate the choices made in Secs.~II B--II D; its panel (a) shows, for the SNAIL with $N = 3$, the Kerr-free flux $\Phi^{*}$ (solid), the curvature $c_{2}(\Phi^{*})$ (dashed) and the 3WM factor $|\tilde{g}_{3}(\Phi^{*})|$ (dash-dotted), together with the quartic factor $\tilde{g}_{4}(\Phi^{*})=c_{4}/12c_{2}$ of Eq.~\eqref{eq:10} (right axis) as functions of $\alpha$. A Kerr-free point exists from $\alpha \approx 0.04$ up to the single-well limit $\alpha = 1/N \approx 0.33$. Along this range $c_{2}(\Phi^{*})$ falls from about 0.30 to zero while $|\tilde{g}_{3}|$ grows from almost zero to about 0.6, the quartic factor $\tilde{g}_{4}=5\tilde{g}_{3}^{2}$ required by the Kerr-free condition from almost zero to about 2, and $\Phi^{*}$ approaches $\Phi_{0}/2$. The dotted line marks the chosen $\alpha = 0.15$, where $c_{2} = 0.227$ and $|\tilde{g}_{3}| = 0.070$, and the quartic factor is $\tilde{g}_{4}=0.0247$ (Table~\ref{tab:1}). Increasing $\alpha$ moves $\Phi^{*}$ toward $\Phi_{0}/2$, where the curvature $c_{2} \to 0$: the array inductance diverges, larger junctions are needed to reach 7 GHz, and the resonance becomes sensitive to flux noise, since $(\partial\omega_{a}/\partial\Phi)/\omega_{a}=(\partial c_{2}/\partial\Phi)/2c_{2}$ by Eq.~\eqref{eq:5}. Decreasing $\alpha$ makes the two branches respond more alike, which reduces $|c_{3}|$ and thus $g_{3}$, so that a stronger pump is needed for the same gain. With $\alpha = 0.15$ the SNAIL keeps a 3WM factor comparable to that of the fluxonium (Table~\ref{tab:1}) at a flux where $c_{2}$ is still about half of its zero-flux value $\alpha + 1/N = 0.483$, and the flux slope of the 7-GHz array remains moderate, $\partial f_{0}/\partial \Phi = -14.7$ $\mathrm{GHz}/\Phi_{0}$ (Sec.~III B).

\subsection{Fluxonium}

Figure~\ref{fig:1}(b) shows the fluxonium \cite{ref35}: the same loop as in Fig.~\ref{fig:1}(a), in which the small junction [orange cross, Josephson energy EJs, written EJ in Eq.~\eqref{eq:16} following the qubit literature] is shunted by a long chain of $N \approx 10^{2}$ large junctions with Josephson energy $E_{\mathrm{JA}} \gg E_{\mathrm{Js}}$ and charging energy $E_{\mathrm{CA}}$ each. Because each chain junction carries only the small phase $(\varphi - \varphi_{\mathrm{ext}})/N$, the chain behaves as a nearly linear super-inductance $L_{A} = NL_{\mathrm{JA}}$, with a large inductance but a small stray capacitance \cite{ref35,ref44}. Expanding the chain term of Eq.~\eqref{eq:1} for $N \gg 1$ makes this explicit \cite{ref35,ref36}:

\begin{equation}
-NE_{JA}\cos\left(\frac{\varphi-\varphi_{\mathrm{ext}}}{N}\right)=-NE_{JA}+\frac{E_{L}}{2}\left(\varphi-\varphi_{\mathrm{ext}}\right)^{2}-\frac{E_{L}}{24N^{2}}\left(\varphi-\varphi_{\mathrm{ext}}\right)^{4}+\ldots,\qquad E_{L}=\frac{E_{JA}}{N}
\label{eq:15}
\end{equation}

The chain thus contributes a parabolic energy with the inductive energy $E_{L} = E_{\mathrm{JA}}/N$, much smaller than the Josephson energy of the small junction, whereas its quartic correction is suppressed by $1/N^{2}$. In this limit of a linear super-inductance the Hamiltonian is \cite{ref35,ref36}

\begin{equation}
{{\hat{H}}_{F}}=4{{E}_{C}}{{\hat{n}}^{2}}-{{E}_{J}}\cos \hat{\varphi }+\frac{{{E}_{L}}}{2}{{\left( \hat{\varphi }-{{\varphi }_{\text{ext}}} \right)}^{2}},\qquad {{E}_{L}}=\frac{{{E}_{JA}}}{N}=\frac{{{({{\Phi }_{0}}/2\pi )}^{2}}}{{{L}_{A}}}
\label{eq:16}
\end{equation}

In Eq.~\eqref{eq:16}, $\hat{\varphi}$ is the phase across the small junction (equal to the phase across the super-inductance up to $\varphi_{\mathrm{ext}})$, $\hat{n}$ the number of Cooper pairs on the capacitance that shunts the junction, $E_{C}$ the corresponding charging energy, $E_{J}$ the Josephson energy of the small junction, $E_{L} = (\Phi_{0}/2\pi)^{2}/L_{A}$ the inductive energy of the super-inductance $L_{A} = NL_{\mathrm{JA}}$, and $L_{\mathrm{JA}} = (\Phi_{0}/2\pi)^{2}/E_{\mathrm{JA}}$ the inductance of one chain junction. The parabola confines the phase and the cosine superimposes a corrugation with period $2\pi$; the number of wells inside the parabola is set by the screening ratio $\beta_{L} = E_{J}/E_{L}$. The critical parameters of the fluxonium are therefore (i) $E_{J}/E_{C}$ $\approx$ 1--10, which sets the barrier height between wells and thereby the qubit frequency and matrix elements; (ii) $\beta_{L} > 1$, which produces a multi-well potential with a sweet spot at $\Phi_{0}/2$, where two wells are degenerate and the qubit is insensitive to flux noise to first order; and (iii) a chain that remains a linear, phase-slip-free inductor, which requires $E_{\mathrm{JA}} \gg E_{\mathrm{CA}}$. A phase slip is the tunneling of the phase of one chain junction by $2\pi$, which changes the fluxoid of the loop by one flux quantum. In the phase regime it is a tunneling event through the barrier $2E_{\mathrm{JA}}$ of the junction potential with the Wentzel--Kramers--Brillouin (WKB) action $\sqrt{8{{E}_{JA}}/{{E}_{CA}}}$; matching the WKB solution to the oscillator states in the two wells (instanton method) gives the phase-slip amplitude per junction \cite{ref57,ref58} (detail in Appendix~F):

\begin{equation}
{{\nu }_{A}}\simeq \frac{4}{\sqrt{\pi }}{{\left( 8E_{JA}^{3}{{E}_{CA}} \right)}^{1/4}}\exp \left( -\sqrt{\frac{8{{E}_{JA}}}{{{E}_{CA}}}} \right)
\label{eq:17}
\end{equation}

Here $\nu_{A}$ is the energy amplitude of a coherent quantum phase slip in one chain junction, and $E_{\mathrm{JA}}$ and $E_{\mathrm{CA}} = e^{2}/2C_{A}$ are the Josephson and charging energies of a chain junction with capacitance $C_{A}$. The exponent is the WKB action, and the prefactor contains the attempt frequency of the junction, its plasma frequency $\hbar{{\omega}_{pA}}=\sqrt{8{{E}_{JA}}{{E}_{CA}}}$. The same instanton determines the charge dispersion of a transmon, $\varepsilon_{0} = 4\nu$ [Eq.~\eqref{eq:21}] \cite{ref59}. Phase slips in different junctions interfere with random Aharonov--Casher phases set by the offset charges of the islands and are negligible when $\sqrt{N}{{\nu}_{A}}\ll{{E}_{L}}$ \cite{ref57,ref58}; for $E_{\mathrm{JA}}/E_{\mathrm{CA}} \gtrsim 100$ the exponential factor is below $10^{-12}$. With the native parameters of the qubit-grade fluxonium adopted in this work (Table~\ref{tab:1}, Appendix~F), $E_{J}/h = 4.0$, $E_{C}/h = 1.0$ and $E_{L}/h = 0.9$ GHz $(\beta_{L} = 4.4)$, the exact spectrum gives $f_{01} = 0.50$ GHz at half flux with an anharmonicity of 2,930 MHz [Fig.~\ref{fig:3}(b), Appendix~F]. As a cell of an amplifier array, the fluxonium corresponds to the generic cell of Fig.~\ref{fig:1}(e) with $\alpha = \beta_{L}/N$ and $N = 100$. In the large-\textit{N} limit the chain phase $\theta = (\varphi_{\min} - \varphi_{\mathrm{ext}})/N$ is small, so that $\cos \theta \approx 1$ and $\sin \theta \approx \theta$; inserting these approximations into Eq.~\eqref{eq:12} and Eq.~\eqref{eq:13} and keeping the leading order in $1/N$, the expansion coefficients simplify to \cite{ref17,ref36} (Appendix~B):

\begin{equation}
{{c}_{2}}\simeq \alpha \cos {{\varphi }_{\min }}+\frac{1}{N},\qquad {{c}_{3}}\simeq -\alpha \sin {{\varphi }_{\min }},\qquad {{c}_{4}}\simeq -\alpha \cos {{\varphi }_{\min }},\qquad {{\varphi }_{\text{ext}}}={{\varphi }_{\min }}+{{\beta }_{L}}\sin {{\varphi }_{\min }}
\label{eq:18}
\end{equation}

where the last relation is the equilibrium condition, Eq.~\eqref{eq:12}, in the same limit. It maps the flux onto the equilibrium phase and is single valued only for $\beta_{L} < 1$, because $d\varphi_{\mathrm{ext}}/d\varphi_{\min} = 1 + \beta_{L} \cos \varphi_{\min}$ changes sign for $\beta_{L} > 1$. In this limit the chain contributes only the curvature $1/N$ (it is linear), whereas $c_{3}$ and $c_{4}$ originate entirely from the small junction. Inserting Eq.~\eqref{eq:18} into the Kerr-free condition, Eq.~\eqref{eq:14} \cite{ref41}, and dividing by $\alpha^{2}$ gives a quadratic equation for $x = \cos \varphi_{\min}$ (Appendix~B):

\begin{equation}
2{{x}^{2}}-\frac{3x}{{{\beta }_{L}}}-5=0,\qquad x=\frac{1}{4}\left( \frac{3}{{{\beta }_{L}}}-\sqrt{\frac{9}{\beta _{L}^{2}}+40} \right)\ge -1\quad \Leftrightarrow \quad {{\beta }_{L}}\le 1
\label{eq:19}
\end{equation}

The physically admissible root must satisfy $-1 \le x \le 1$ and lie on a stable branch, $c_{2} > 0$; it reaches $x = -1$ exactly at $\beta_{L} = 1$. Eq.~\eqref{eq:19} is a central structural result: a Kerr-free operating point requires $\beta_{L}$ $<1$. The fluxonium regime, $\beta_{L}$ $>1$, is precisely the regime in which the cubic contribution to $K$ always outweighs the quartic one, so that a fluxonium cell remains a Kerr element $(\tilde{K}\le -0.81$ on its ground-state branch) for every flux.

\subsection{Blochnium}

Figure~\ref{fig:1}(c) shows the Blochnium \cite{ref38}: again, the same loop, but the small junction (green cross, $E_{\mathrm{Js}})$ now has a very small area, so that its charging energy is comparable to or larger than its Josephson energy, $E_{\mathrm{Js}} \lesssim E_{C}$. Its capacitance $C_{J}$ is therefore drawn explicitly, because it dominates the dynamics of the junction, and the chain is lengthened to $N \approx 2\times 10^{3}$ junctions. The resulting super-inductance has an impedance Z = $\sqrt{L_{A}}/C_{J}$ far above the resistance quantum $R_{Q} = h/4e^{2}$, so that the inductive energy is the smallest energy of the circuit, $E_{L} \ll E_{J} \lesssim E_{C}$ \cite{ref38}; the Blochnium is a fluxonium-type circuit pushed to the opposite limit, and its use as a parametric amplifier has been analyzed separately \cite{ref39}. In this regime the phase of the small junction is not localized in one well but delocalizes over many wells, and the natural variable is the quasi-charge $q$, which is conserved modulo $2e$ by the $2\pi -\mathrm{periodic}$ Josephson potential (Bloch theorem) \cite{ref46}. The junction is then best described by its Bloch bands $E_{s}(q)$, obtained by diagonalizing the junction Hamiltonian at fixed quasi-charge. Because the super-inductance is slow $(E_{L}$ is the smallest scale), it can be treated adiabatically: the junction stays in its lowest band $s = 0$, and projecting the full Hamiltonian onto this band (a Born--Oppenheimer approximation) leaves the band energy $E_{0}(q)$ as a periodic potential for the quasi-charge, while the super-inductance acts as its kinetic energy. The circuit thus becomes the charge--flux dual of the transmon \cite{ref38,ref47}:

\begin{equation}
{{\hat{H}}_{J}}=4{{E}_{C}}{{\left( \hat{n}-\frac{q}{2e} \right)}^{2}}-{{E}_{J}}\cos \hat{\varphi }\ \to \ {{E}_{s}}(q),\qquad {{\hat{H}}_{B}}\simeq {{E}_{0}}(\hat{q})+\frac{{{E}_{L}}}{2}{{\left( \hat{\varphi }-{{\varphi }_{\text{ext}}} \right)}^{2}}
\label{eq:20}
\end{equation}

In Eq.~\eqref{eq:20}, ${{\hat{H}}_{J}}$ is the Hamiltonian of the small junction at fixed quasi-charge $q$, $\hat{n}$ the number of Cooper pairs that have tunneled through it, $E_{C} = e^{2}/2C_{J}$ and $E_{J}$ its charging and Josephson energies, and $E_{s}(q)$ $(s = 0$, 1, \ldots{}) its Bloch bands, which are 2\textit{e}-periodic in $q$. ${{\hat{H}}_{B}}$ is the effective Hamiltonian of the Blochnium projected on the lowest band, in which the quasi-charge $\hat{q}$ and the super-inductance phase $\hat{\varphi}$ are conjugate variables, $[\hat{\varphi},\hat{q}/2e]=i$; the inductive term plays the role of the kinetic energy and $E_{0}(\hat{q})$ that of a periodic potential. Equation~\eqref{eq:20} is the transmon Hamiltonian with the roles of charge and phase exchanged, $-E_{J} \cos \varphi \leftrightarrow E_{0}(q)$ and $4E_{C}n^{2} \leftrightarrow E_{L}\varphi^{2}/2$, and the depth of the quasi-charge potential is the width $\varepsilon_{0}$ of the lowest band. In the tight-binding limit $E_{J} \gg E_{C}$ this band is formed by coherent $2\pi$ phase slips of the junction between neighboring minima of $-E_{J} \cos \varphi$, with amplitude $\nu = \varepsilon_{0}/4$, so that $E_{0}(q) \approx -(\varepsilon_{0}/2)$ $\cos (\pi q/e)$; $\varepsilon_{0}$ follows from the asymptotic expansion of the Mathieu characteristic values and equals the charge dispersion of the transmon, given for the lowest level $(m = 0)$ by Eq. 2.5 of Ref.~\cite{ref59}, whose Eq. 2.3 also gives the cosine shape of the band \cite{ref59} (Appendix~F):

\begin{equation}
{{\epsilon }_{0}}\simeq {{2}^{5}}{{E}_{C}}\sqrt{\frac{2}{\pi }}{{\left( \frac{{{E}_{J}}}{2{{E}_{C}}} \right)}^{3/4}}{{e}^{-\sqrt{8{{E}_{J}}/{{E}_{C}}}}}
\label{eq:21}
\end{equation}

Here $\varepsilon_{0}$ is the peak-to-peak width of the lowest Bloch band, and the exponential factor is the same WKB action of a $2\pi$ phase slip that enters Eq.~\eqref{eq:17}. Eq.~\eqref{eq:21} holds only for $E_{J}/E_{C} \gg 1$. For the Blochnium ratio $E_{J}/E_{C}$ $\sim$ 0.55 the bands are nearly free-charge parabolas separated by gaps of order $E_{J}$ \cite{ref46}; for $E_{J}/h = 3.4$, $E_{C}/h = 6.2$ GHz the lowest band has a width of 4.67 GHz and a minimum gap of 3.40 GHz [Fig.~\ref{fig:3}(c)], whereas Eq.~\eqref{eq:21} would give 7.4 GHz. The critical parameters are therefore $E_{L}<<\varepsilon_{0}$, $E_{J}/E_{C}\lesssim 1$, an impedance Z = $\sqrt{L}/C$ $>>$ $R_{Q}$ and a chain length $N\sim 10^{3}$. With $E_{L}/h = 0.06$ GHz the native Blochnium has $f_{01} = 1.631$ GHz and a Kerr coefficient of +235 MHz at half flux, i.e. $K/\kappa$ $\sim$2 for the amplifier linewidth used below (Appendix~F). Such an element saturates at the single-photon level. In the phase regime of an amplifier array the Blochnium ratio $\beta_{L}\sim 57$ pins the junction phase on the ground-state branch \cite{ref36,ref38}:

\begin{equation}
|{{\varphi }_{\min }}|\le \frac{\pi }{1+{{\beta }_{L}}},\qquad |{{\tilde{g}}_{3}}|\simeq \frac{|\tan {{\varphi }_{\min }}|}{6}\le \frac{1}{6}\tan \frac{\pi }{1+{{\beta }_{L}}}\approx 0.009
\label{eq:22}
\end{equation}

where the first relation follows from the equilibrium condition of Eq.~\eqref{eq:18}, $\varphi_{\mathrm{ext}} = \varphi_{\min} + \beta_{L} \sin \varphi_{\min}$ $\approx$ (1 + $\beta_{L})\varphi_{\min}$ with $\varphi_{\mathrm{ext}} \le \pi$, and the second from ${{\tilde{g}}_{3}}={{c}_{3}}/6{{c}_{2}}\approx -{{\beta}_{L}}\sin{{\varphi}_{\min}}/[6(1+{{\beta}_{L}}\cos{{\varphi}_{\min}})]$ for $\beta_{L} \gg 1$ (Appendix~B). The same limit gives $\tilde{K}\approx{{c}_{4}}/{{c}_{2}}\approx -1$, so that a Blochnium cell is essentially a pure Kerr element with very weak 3WM.

\begin{table*}[tb]
\caption{Critical parameters of the three structures. Native values are those of the isolated qubit-grade circuits (Appendix~F); array values refer to the amplifier cell at its operating flux.}
\label{tab:1}
\squeezetable
\setlength{\tabcolsep}{4pt}
\centering
\resizebox{\ifdim\width>\linewidth \linewidth\else \width\fi}{!}{%
\begin{tabular}{lccc}
\hline\hline
\textbf{Parameter} & \textbf{SNAIL} & \textbf{Fluxonium} & \textbf{Blochnium} \\ \hline
Loop elements & small junction + short chain & small junction + super-inductance & small junction + very large super-inductance \\
Chain junctions per cell $N$ & 3 & 100 & 2000 \\
Junction ratio $\alpha$ & 0.15 & 0.044 & 0.0284 \\
Screening ratio $\beta_{L}$ $=\alpha N$ & 0.45 & 4.4 & 56.7 \\
Potential landscape & single well & few wells & many wells (quasi-charge) \\
Native $(E_{J}$, $E_{C}$, $E_{L})/h$ (GHz) & -- & (4.0, 1.0, 0.9) & (3.4, 6.2, 0.06) \\
Native $f_{01}$ at $\Phi_{0}/2$ (GHz) & -- & 0.500 & 1.631 \\
Native Kerr at $\Phi_{0}/2$ (MHz) & -- & +2,930 & +235 \\
Array operating flux $\Phi_{\mathrm{ext}}/\Phi_{0}$ & 0.424 (Kerr-free) & 0.450 & 0.450 \\
$c_{2}$ at the operating flux & 0.227 & 0.048 & 0.029 \\
3WM factor ${{\tilde{g}}_{3}}$ & $-0.0703$ & $-0.0799$ & $-0.0080$ \\
Quartic factor ${{\tilde{g}}_{4}}$ & 0.0247 & $-0.0658$ & $-0.0819$ \\
Kerr factor $\tilde{K}$ & 0 & $-1.173$ & $-0.987$ \\
Stark factor $|\tilde{K}/\tilde{g}_{3}^{2}+57/2|$ & 28.5 & 155 & 15,252 \\
Kerr-free point & yes $(\beta_{L}<1)$ & no $(\beta_{L}>1)$ & no $(\beta_{L}>>1)$ \\
\hline\hline
\end{tabular}}
\end{table*}

\subsection{Degenerate three-wave-mixing amplification and squeezing}

Parametric amplification is the transfer of energy from a strong pump to a weak signal through a time-modulated reactance \cite{ref8,ref12}. In a JPA the modulated reactance is the Josephson inductance. In 3WM the pump at $\omega_{p}$ modulates the inductance through the cubic term of the potential, and energy conservation, $\omega_{p} = \omega_{s} + \omega_{i}$, requires that each converted pump photon creates one signal photon at $\omega_{s}$ and one idler photon at $\omega_{i}$ \cite{ref12,ref22}. When the pump is set at $\omega_{p} \approx 2\omega_{a}$, signal and idler fall inside the same resonance, symmetrically about $\omega_{p}/2$: this is the degenerate mode of operation considered here. For a signal exactly at $\omega_{p}/2$ signal and idler coincide, and the gain depends on the phase of the signal relative to the pump: the quadrature in phase with the pump-induced modulation is amplified and the orthogonal one is de-amplified (phase-sensitive amplification). A signal detuned from $\omega_{p}/2$ has a distinct idler and experiences a phase-independent gain (phase-preserving amplification) \cite{ref8,ref22}. With vacuum at the input, the same process converts vacuum fluctuations into correlated photon pairs, i.e. into a squeezed vacuum whose fluctuations in the de-amplified quadrature lie below the vacuum level \cite{ref19,ref49}. Three-wave mixing has two practical advantages over 4WM: the pump, at about $2\omega_{a}$, lies far outside the signal band and is easily filtered, and the parametric coupling is set by $g_{3}$, which can be engineered independently of the Kerr coefficient $K$ (Sec.~II B) \cite{ref17,ref40,ref41}. The analysis below proceeds in three steps: the pumped Hamiltonian [Eq.~\eqref{eq:23} and Eq.~\eqref{eq:25}], the linear input--output theory that gives the gain and the Gaussian squeezing [Eq.~\eqref{eq:28}--Eq.~\eqref{eq:34}], and the master equation that adds the Kerr and sixth-order terms [Eq.~\eqref{eq:35} and Eq.~\eqref{eq:36}]. A pump at $\omega_{p}\sim 2\omega_{a}$ displaces the mode, $\hat{a}\to \hat{a}+{{\alpha}_{p}}{{e}^{-i{{\omega}_{p}}t}}$, where $\alpha_{p}$ is the complex amplitude of the intracavity pump field. Inserted into the cubic term of Eq.~\eqref{eq:6}, the displacement produces terms that oscillate at $\omega_{p}$ and create or annihilate photons in pairs \cite{ref40,ref41}:

\begin{equation}
g_{3}\left(\hat{a}+\hat{a}^{\dagger}+\alpha_{p}e^{-i\omega_{p}t}+\alpha_{p}^{\ast}e^{i\omega_{p}t}\right)^{3}\supset3g_{3}\left(\alpha_{p}e^{-i\omega_{p}t}\hat{a}^{\dagger2}+\alpha_{p}^{\ast}e^{i\omega_{p}t}\hat{a}^{2}\right)
\label{eq:23}
\end{equation}

The same displacement inserted into the quartic term of Eq.~\eqref{eq:6} produces, besides further mixing terms, a term that conserves the photon number and is proportional to the number of pump photons $|\alpha_{p}|^{2}$. Together with the second-order contributions of the cubic term, which differ from those that enter the Kerr coefficient because the pump is far detuned from the mode, it is the origin of the pump-induced (ac Stark) shift $\Delta_{S}$ of the mode frequency \cite{ref40,ref41}, which Ref.~\cite{ref41} derives explicitly [its Eq.~\eqref{eq:3}] for a pump at $2\omega_{a}$ (Appendix~E):

\begin{equation}
g_{4}\left(\hat{a}+\hat{a}^{\dagger}+\alpha_{p}e^{-i\omega_{p}t}+\alpha_{p}^{\ast}e^{i\omega_{p}t}\right)^{4}\supset24g_{4}|\alpha_{p}|^{2}\hat{a}^{\dagger}\hat{a},\qquad\hbar\Delta_{S}\simeq\left(24g_{4}-\frac{63g_{3}^{2}}{\hbar\omega_{a}}\right)|\alpha_{p}|^{2}=2K|\alpha_{p}|^{2}+\frac{57g_{3}^{2}}{\hbar\omega_{a}}|\alpha_{p}|^{2}
\label{eq:24}
\end{equation}

In the second term of Eq.~\eqref{eq:24}, the factor $g_{4}$ counts the ways in which the quartic term combines two pump factors with two mode operators: choosing the two pump factors among the four gives the multinomial weight 6, the pump part averages to $2|\alpha_{p}|^{2}$ over one pump period, and the mode part $(\hat{a}+\hat{a}^{\dagger})^{2}$ contains the number-conserving term $2\hat{a}^{\dagger}\hat{a}$, so that $6 \times 2|\alpha_{p}|^{2} \times 2 = 24|\alpha_{p}|^{2}$. The cubic term contributes in second order through two processes: the rectification of the pump, which displaces the equilibrium phase and contributes $-72g_{3}^{2}|\alpha_{p}|^{2}/\hbar \omega_{a}$, and the virtual sum-frequency process at $\omega_{p} + \omega_{a} \approx 3\omega_{a}$, which contributes $+9g_{3}^{2}|\alpha_{p}|^{2}/\hbar \omega_{a}$. Their sum, $-63g_{3}^{2}/\hbar \omega_{a}$ per pump photon, differs from the weight $-120g_{3}^{2}/\hbar \omega_{a}$ with which the cubic term enters $2K$ [Eq.~\eqref{eq:8}], which would describe a drive close to the resonance; Eq.~\eqref{eq:24} agrees with Eq.~(3) of Ref.~\cite{ref41} and is derived in Appendix~E \cite{ref40,ref41}. Two consequences follow. First, at the Kerr-free point the Kerr part $2K|\alpha_{p}|^{2}$ vanishes, but the cubic remainder $57g_{3}^{2}|\alpha_{p}|^{2}/\hbar \omega_{a}$ does not; because the pump amplitude required for a given gain fixes $g_{3}|\alpha_{p}| = \varepsilon /6$, this remainder is the same for every structure, 0.47 MHz at 20 dB, i.e. only 5\% of the gain bandwidth. Second, the Kerr part grows with the square of the pump amplitude, so that a cell with a weak 3WM coupling, which needs a large $|\alpha_{p}|$ for the same gain, detunes itself strongly (Sec.~III B). The pair-creation terms of Eq.~\eqref{eq:23} are resonant for $\omega_{p} \approx 2\omega_{a}$, whereas all other terms of the expansion, except the number-conserving term of Eq.~\eqref{eq:24}, oscillate rapidly and average out (rotating-wave approximation). In the frame rotating at $\omega_{p}/2$ the Hamiltonian is \cite{ref22,ref40,ref41}:

\begin{equation}
\frac{{{{\hat{H}}}_{\text{rot}}}}{\hbar }=\Delta {{\hat{a}}^{\dagger }}\hat{a}+\frac{K}{2}{{\hat{a}}^{\dagger 2}}{{\hat{a}}^{2}}+\frac{\varepsilon }{2}\left( {{{\hat{a}}}^{\dagger 2}}+{{{\hat{a}}}^{2}} \right),\qquad \varepsilon =6{{g}_{3}}|{{\alpha }_{p}}|,\qquad \Delta ={{\omega }_{a}}+{{\Delta }_{S}}-\frac{{{\omega }_{p}}}{2}
\label{eq:25}
\end{equation}

Here ${{\hat{H}}_{\text{rot}}}$ is the Hamiltonian in the frame rotating at $\omega_{p}/2$, $\omega_{p}$ the pump angular frequency, $|\alpha_{p}|^{2}$ the mean number of pump photons in the mode, $\varepsilon$ is the two-photon (parametric) pump rate, $\Delta$ is the detuning between the pump-shifted mode frequency and $\omega_{p}/2$, $\Delta_{S}$ is the pump-induced (Stark) frequency shift, and $K$ is the Kerr coefficient; in Eq.~\eqref{eq:25} $g_{3}$ and $K$ are in angular-frequency units (divided by $\hbar)$, and the pump phase is chosen such that $\varepsilon$ is real and positive. The last term creates and annihilates photon pairs; it is the generator of the squeezing operator $\hat{S}(r)=\exp [r({{\hat{a}}^{2}}-{{\hat{a}}^{\dagger 2}})/2]$ \cite{ref49,ref60}.

The pump also shifts the mode frequency by $\Delta_{S}$ [Eq.~\eqref{eq:24}]. To express this shift through quantities that are fixed by the design, the pump strength is measured relative to its threshold value. The linearized equations of motion derived below [Eq.~\eqref{eq:28} with $K = 0]$ become unstable when the pair-creation rate $\varepsilon$ reaches half the linewidth, $\varepsilon = \kappa /2$. This follows from the quantum Langevin equation [expressed in Eq.~\eqref{eq:28}] with $K = \Delta = 0$ and without the noise inputs, written together with its Hermitian conjugate. The solutions are proportional to $e^{\lambda t}$, and the 2 $\times$ 2 linear system for $\hat{a}$ and $\hat{a}^{\dagger}$ has nontrivial solutions only if its determinant vanishes \cite{ref8,ref12,ref49}:

\begin{equation}
\frac{d\hat{a}}{dt}=-\frac{\kappa}{2}\hat{a}-i\varepsilon\hat{a}^{\dagger},\quad\frac{d\hat{a}^{\dagger}}{dt}=-\frac{\kappa}{2}\hat{a}^{\dagger}+i\varepsilon\hat{a}\quad\Rightarrow\quad\left(\lambda+\frac{\kappa}{2}\right)^{2}=\varepsilon^{2},\quad\lambda_{\pm}=-\frac{\kappa}{2}\pm\varepsilon
\label{eq:26}
\end{equation}

The two roots, $\lambda_{\pm} = -(\kappa /2 \mp \varepsilon)$, are the relaxation rates of the quadratures $\hat{X}_{\mp}$ introduced below [Eq.~\eqref{eq:31}]: the pump speeds up the relaxation of one quadrature and slows down that of the other. The slower rate, $\kappa /2 - \varepsilon$, reaches zero at $\varepsilon = \kappa /2$; for larger $\varepsilon$ the root $\lambda_{+}$ becomes positive, fluctuations grow exponentially and the amplifier turns into a parametric oscillator. $\varepsilon = \kappa /2$ is therefore the parametric threshold, and the gain diverges at the same point, because the common denominator of $S_{11}(0)$ and $S_{12}(0)$ in Eq.~\eqref{eq:29}, $\kappa^{2}/4 - \varepsilon^{2} = \lambda_{+}\lambda_{-}$, vanishes \cite{ref8,ref22,ref49}. The dimensionless ratio $x = 2\varepsilon /\kappa$ therefore measures how close the amplifier is driven to threshold, and writing $\varepsilon = x\kappa /2$ is a definition, not an additional assumption. The value of $x$ is then calculated from the required gain: Eq.~\eqref{eq:30} gives $x = 0.905$ for 20 dB. Since $\varepsilon = 6g_{3}|\alpha_{p}|$, the pump amplitude follows as $|\alpha_{p}| = x\kappa /12|g_{3}|$, and inserting it into Eq.~\eqref{eq:24} and expressing $g_{3}$ and $K$ through the structure factors of Eq.~\eqref{eq:9} makes the shift a pure structure property, apart from the structure-independent cubic remainder \cite{ref40,ref41} (Appendix~E):

\begin{equation}
\Delta_{S}\simeq\frac{\tilde{K}+57\tilde{g}_{3}^{2}/2}{72\tilde{g}_{3}^{2}}\frac{\kappa}{\omega_{a}}x^{2}\kappa,\qquad\theta_{p}=\frac{2\varphi_{\mathrm{zpf}}|\alpha_{p}|}{M}=\frac{x\kappa}{3|\tilde{g}_{3}|\omega_{a}},\qquad x=\frac{2\varepsilon}{\kappa}
\label{eq:27}
\end{equation}

Here $x = 2\varepsilon /\kappa$ is the normalized pump strength $(x \to 1$ is the parametric threshold, at which the linearized gain diverges), $|\alpha_{p}| = x\kappa /12|g_{3}|$ the corresponding pump amplitude, and $\theta_{p}$ is the pump-induced phase swing of each cell; it is calculated as follows. The pump displaces the array phase by ${{\Theta}_{p}}(t)={{\varphi}_{\text{zpf}}}({{\alpha}_{p}}{{e}^{-i{{\omega}_{p}}t}}+\alpha_{p}^{*}{{e}^{i{{\omega}_{p}}t}})=2{{\varphi}_{\text{zpf}}}|{{\alpha}_{p}}|\cos ({{\omega}_{p}}t-\arg{{\alpha}_{p}})$, because the array phase is ${{\varphi}_{\text{zpf}}}(\hat{a}+{{\hat{a}}^{\dagger}})$ (Sec.~II A). This phase oscillation of amplitude $2\varphi_{\mathrm{zpf}}|\alpha_{p}|$ divides equally among the $M$ cells (Appendix~A), so that each cell oscillates with the amplitude $\theta_{p} = 2\varphi_{\mathrm{zpf}}|\alpha_{p}|/M$; with $|\alpha_{p}| = x\kappa /12|g_{3}|$ and $\varphi_{\mathrm{zpf}} = 2(E_{C}/\hbar \omega_{a})^{1/2}$ this becomes the second relation of Eq.~\eqref{eq:27}, $\theta_{p} = x\kappa /3|\tilde{g}_{3}|\omega_{a}$. For the SNAIL array, $\theta_{p} = 2 \times 0.239$ $\times$ 2.57/20 = 0.062 rad (Table~\ref{tab:2}). Both quantities are independent of $E_{C}$ and $M$: the Stark factor $|\tilde{K}/\tilde{g}_{3}^{2}+57/2|$ (Table~\ref{tab:1}) measures how strongly a structure detunes itself when it is pumped hard enough to amplify. The constant 57/2 of the Stark factor follows from Eq.~\eqref{eq:24} in two steps \cite{ref40,ref41}. First, the cubic term enters the Stark shift with the weight $-63g_{3}^{2}/\hbar \omega_{a} = (-72 + 9)g_{3}^{2}/\hbar \omega_{a}$ per pump photon (pump rectification and virtual sum-frequency process, Appendix~E), but it enters the Kerr coefficient, $2K = 24g_{4} - 120g_{3}^{2}/\hbar \omega_{a}$ [Eq.~\eqref{eq:8}], with the weight $-120g_{3}^{2}/\hbar \omega_{a}$; writing $24g_{4} - 63g_{3}^{2}/\hbar \omega_{a} = 2K$ + (120 $-$ $63)g_{3}^{2}/\hbar \omega_{a}$ leaves the cubic remainder $57g_{3}^{2}/\hbar \omega_{a}$. Second, by Eq.~\eqref{eq:9} this remainder scales with the array design exactly as the Kerr coefficient, $g_{3}^{2}/\hbar \omega_{a} = \tilde{g}_{3}^{2}E_{C}/M^{2}$ and $K = \tilde{K}E_{C}/M^{2}$, so that $\hbar \Delta_{S}/|\alpha_{p}|^{2} = 2K + 57g_{3}^{2}/\hbar \omega_{a} = (2E_{C}/M^{2})(\tilde{K} + 57\tilde{g}_{3}^{2}/2)$; the 1/2 is the factor 2 of the Kerr part $2K$ taken out of the bracket. Inserting $|\alpha_{p}|^{2} = x^{2}\kappa^{2}/144g_{3}^{2}$ cancels $E_{C}/M^{2}$ and gives Eq.~\eqref{eq:27}, whose structure-dependent prefactor $(\tilde{K} + 57\tilde{g}_{3}^{2}/2)/\tilde{g}_{3}^{2} = \tilde{K}/\tilde{g}_{3}^{2}$ + 57/2 is the Stark factor. With $\tilde{K} = 12\tilde{g}_{4} - 60\tilde{g}_{3}^{2}$ [Eq.~\eqref{eq:10}] the same factor reads $12\tilde{g}_{4}/\tilde{g}_{3}^{2}$ $-$ 63/2, i.e. the bracket of Eq.~\eqref{eq:24} in dimensionless form. For the SNAIL at its Kerr-free point $\tilde{K} = 0$, so that the Stark factor is the cubic constant alone, 57/2 = 28.5; for the fluxonium and the Blochnium $\tilde{K}/\tilde{g}_{3}^{2} \approx -184$ and $-15,280$ dominate, and the constant +57/2 only reduces their magnitudes to 155 and 15,252 (Table~\ref{tab:1}). The fluctuations obey the quantum Langevin equation with the input--output relation \cite{ref8,ref48} and introduced as:

\begin{equation}
\frac{d\hat{a}}{dt}=-\frac{i}{\hbar }\left[ \hat{a},{{{\hat{H}}}_{\text{rot}}} \right]-\frac{\kappa }{2}\hat{a}+\sqrt{{{\kappa }_{\text{ext}}}}{{\hat{a}}_{\text{in}}}+\sqrt{{{\kappa }_{\text{int}}}}{{\hat{b}}_{\text{in}}},\qquad {{\hat{a}}_{\text{out}}}={{\hat{a}}_{\text{in}}}-\sqrt{{{\kappa }_{\text{ext}}}}\hat{a}
\label{eq:28}
\end{equation}

Here $\hat{a}_{\mathrm{in}}$ and $\hat{a}_{\mathrm{out}}$ are the incoming and outgoing fields of the 50 $\Omega$ port, normalized to photon flux, $\hat{b}_{\mathrm{in}}$ is the input field of the internal loss channel, which feeds vacuum (or thermal) noise into the mode, and $\kappa_{\mathrm{ext}}$ and $\kappa_{\mathrm{int}}$ are the corresponding decay rates; the output is the reflected input plus the field radiated by the mode. The gain follows from Eq.~\eqref{eq:28} in four steps \cite{ref8,ref22,ref48} (details in Appendix~C). (i) For $K = 0$ and $\Delta = 0$, Eq.~\eqref{eq:25} gives $-(i/\hbar)[\hat{a},{{\hat{H}}_{\text{rot}}}]=-i\varepsilon{{\hat{a}}^{\dagger}}$, so that Eq.~\eqref{eq:28} couples $\hat{a}$ only to its own conjugate: $d\hat{a}/dt=-(\kappa /2)\hat{a}-i\varepsilon{{\hat{a}}^{\dagger}}+\sqrt{{{\kappa}_{\text{ext}}}}{{\hat{a}}_{\text{in}}}+\sqrt{{{\kappa}_{\text{int}}}}{{\hat{b}}_{\text{in}}}$. (ii) In the frequency domain, $\hat{a}(t)=\int{{\hat{a}}}[\omega]{{e}^{-i\omega t}}d\omega /2\pi$, this equation and its Hermitian conjugate form a 2 $\times$ 2 linear system for $\hat{a}[\omega]$ and ${{\hat{a}}^{\dagger}}[-\omega]$, where $\omega$ is the offset of the signal from $\omega_{p}/2$ and $-\omega$ that of its idler. (iii) Solving the system and inserting the result into the output relation, $\hat{a}_{\mathrm{out}}=\hat{a}_{\mathrm{in}}-\sqrt{\kappa_{\mathrm{ext}}}\hat{a}$, gives ${{\hat{a}}_{\text{out}}}[\omega]={{S}_{11}}{{\hat{a}}_{\text{in}}}[\omega]+{{S}_{12}}\hat{a}_{\text{in}}^{\dagger}[-\omega]$ plus the contributions of the internal port, with the reflection (signal-to-signal) and conversion (idler-to-signal) coefficients \cite{ref8,ref48} as:

\begin{equation}
S_{11}(\omega)=1-\frac{\kappa_{\mathrm{ext}}\left(\kappa/2-i\omega\right)}{\left(\kappa/2-i\omega\right)^{2}-\varepsilon^{2}},\qquad S_{12}(\omega)=\frac{i\varepsilon\kappa_{\mathrm{ext}}}{\left(\kappa/2-i\omega\right)^{2}-\varepsilon^{2}}
\label{eq:29}
\end{equation}

(iv) A signal exactly at $\omega_{p}/2$ $(\omega = 0)$ is reflected with the power gain $G_{0} = |S_{11}(0)|^{2}$. The quadrature in phase with the pump receives both the reflected and the converted contribution, which add in amplitude, so that its power gain is $G_{\mathrm{ps}} = (|S_{11}| + |S_{12}|)^{2}$. For $\eta = \kappa_{\mathrm{ext}}/\kappa \to 1$ the numerator of $G_{0}$ becomes $\kappa^{2}/4 + \varepsilon^{2}$, and with $\varepsilon = x\kappa /2$ the two gains are \cite{ref8,ref22}:

\begin{equation}
{{G}_{0}}={{\left( \frac{{{\kappa }_{\text{ext}}}\kappa /2-{{\kappa }^{2}}/4+{{\varepsilon }^{2}}}{{{\kappa }^{2}}/4-{{\varepsilon }^{2}}} \right)}^{2}}\approx {{\left( \frac{1+{{x}^{2}}}{1-{{x}^{2}}} \right)}^{2}},\qquad {{G}_{\text{ps}}}={{\left( \sqrt{{{G}_{0}}}+\sqrt{{{G}_{0}}-1} \right)}^{2}},\qquad \sqrt{{{G}_{0}}}B\simeq \kappa
\label{eq:30}
\end{equation}

where $B$ is the full width at half maximum of the gain. Near threshold the factor $\kappa /2 - \varepsilon - i\omega$ in the denominator of Eq.~\eqref{eq:29} varies fastest with $\omega$, so that the gain is the Lorentzian $G(\omega) \approx G_{0}/[1 + (2\omega /B)^{2}]$ of full width $B \approx 2(\kappa /2 - \varepsilon) = \kappa (1 - x)$ centered at $\omega_{p}/2$, with $\sqrt{G_{0}} \approx (\kappa /2)/(\kappa /2 - \varepsilon)$ = 1/(1 $-$ $x)$. Here $G_{0}$ is the phase-preserving power gain of a signal at $\omega_{p}/2$ and $G_{\mathrm{ps}}$ the maximum phase-sensitive gain, that of the amplified quadrature. Both depend only on $x$: 20 dB of phase-preserving gain requires $x = 0.905$, and $\sqrt{G_{0}}B \approx \kappa$ is the constant amplitude-gain--bandwidth product of a single-mode parametric amplifier \cite{ref8,ref11}. The same equations explain why the output field is squeezed \cite{ref49,ref60} (Appendix~D). Adding and subtracting the equation of step (i) and its Hermitian conjugate gives the equations of motion of the quadratures $\hat{X}_{\pm}=\hat{a}e^{\mp i\pi/4}+\hat{a}^{\dagger}e^{\pm i\pi/4}$. For real $\varepsilon$ the parametric term does not mix them but changes their damping rates, $d\hat{X}_{\pm}/dt=-(\kappa/2\pm\varepsilon)\hat{X}_{\pm}$ + noise inputs, so that $\hat{X}_{+}$ relaxes faster (rate $\kappa /2 + \varepsilon)$ and $\hat{X}_{-}$ more slowly (rate $\kappa /2 - \varepsilon)$ than the quadratures of the unpumped mode. In the frequency domain, and together with the output relation, these equations read \cite{ref8,ref48}:

\begin{equation}
\left(\frac{\kappa}{2}\pm\varepsilon-i\omega\right)\hat{X}_{\pm}[\omega]=\sqrt{\kappa_{\mathrm{ext}}}\,\hat{X}_{\pm}^{\mathrm{in}}[\omega]+\sqrt{\kappa_{\mathrm{int}}}\,\hat{X}_{\pm}^{b}[\omega],\qquad\hat{X}_{\pm}^{\mathrm{out}}=\hat{X}_{\pm}^{\mathrm{in}}-\sqrt{\kappa_{\mathrm{ext}}}\,\hat{X}_{\pm}
\label{eq:31}
\end{equation}

Here $\hat{X}_{\pm}^{\mathrm{in}}$ and $\hat{X}_{\pm}^{b}$ are the corresponding quadratures of $\hat{a}_{\mathrm{in}}$ and $\hat{b}_{\mathrm{in}}$. At the center of the band, $\omega = 0$, the solution of Eq.~\eqref{eq:31} inserted into the output relation gives, with $\kappa_{\mathrm{ext}} = \eta \kappa$ and $\varepsilon = x\kappa /2$ \cite{ref8,ref48}:

\begin{equation}
\hat{X}_{\pm}^{\mathrm{out}}[0]=\left(1-\frac{2\eta}{1\pm x}\right)\hat{X}_{\pm}^{\mathrm{in}}[0]-\frac{2\sqrt{\eta(1-\eta)}}{1\pm x}\hat{X}_{\pm}^{b}[0],\qquad\eta=1:\ \hat{X}_{\pm}^{\mathrm{out}}[0]=-\frac{1\mp x}{1\pm x}\hat{X}_{\pm}^{\mathrm{in}}[0]
\label{eq:32}
\end{equation}

For $\eta = 1$ the reflection factor $1 - 2\eta /(1 \pm x)$ becomes $-(1 \mp x)/(1 \pm x)$: fluctuations that enter in $\hat{X}_{+}$ are de-amplified by the amplitude factor (1 $-$ $x)/(1 + x)$ and those that enter in $\hat{X}_{-}$ are amplified by (1 + $x)/(1 - x)$. Eq.~\eqref{eq:30} identifies these factors as $1/\sqrt{G_{\mathrm{ps}}}$ and $\sqrt{G_{\mathrm{ps}}}$: with $\sqrt{G_{0}}$ = (1 + $x^{2})/(1 - x^{2})$ and $\sqrt{G_{0}} - 1) = 2x/(1 - x^{2})$, $\sqrt{G_{\mathrm{ps}}} = \sqrt{G_{0}} + \sqrt{G_{0}} - 1)$ = (1 + $x)^{2}/(1 - x^{2})$ = (1 + $x)/(1 - x)$. Because the vacuum at the input has the same noise in every quadrature, the output noise of $\hat{X}_{+}$ falls below the vacuum level by the factor $1/G_{\mathrm{ps}}$ and that of $\hat{X}_{-}$ rises above it by $G_{\mathrm{ps}}$: the output is a squeezed vacuum whose uncertainty product equals that of the vacuum, as required by the commutation relation. Microscopically, each converted pump photon creates a pair of photons at $\omega_{p}/2 \pm \omega$, and every output quadrature contains both members of a pair, because the output at $\omega_{p}/2 + \omega$ is the reflected signal plus the converted idler, $\hat{a}_{\mathrm{out}}[\omega]=S_{11}\hat{a}_{\mathrm{in}}[\omega]+S_{12}\hat{a}_{\mathrm{in}}^{\dagger}[-\omega]$ (step (iii)). For vacuum at the input and $\eta = 1$ the noise of the output quadrature $\hat{X}_{\theta}$ at $\omega = 0$ is therefore \cite{ref8,ref49}:

\begin{equation}
S_{\theta}(0)=|S_{11}|^{2}+|S_{12}|^{2}+2S_{11}\,\mathrm{Im}S_{12}\,\sin2\theta,\qquad S_{+}(0)=\left(|S_{11}|-|S_{12}|\right)^{2}=\frac{1}{G_{\mathrm{ps}}},\qquad S_{-}(0)=\left(|S_{11}|+|S_{12}|\right)^{2}=G_{\mathrm{ps}}
\label{eq:33}
\end{equation}

The first two terms are the vacuum noises carried by the signal sideband at $\omega_{p}/2 + \omega$ and by the idler sideband at $\omega_{p}/2 - \omega$, which are uncorrelated at the input and add. The third term is their interference. The pair process correlates the two sidebands, $\langle\hat{a}_{\mathrm{out}}[\omega]\hat{a}_{\mathrm{out}}[-\omega]\rangle\propto S_{11}S_{12}\neq0$, and the sign of the resulting term depends on the quadrature angle $\theta$. For $\hat{X}_{+}$ $(\theta = \pi /4)$ it is negative, because $S_{11} < 0$ and $\mathrm{Im} S_{12} > 0$, and it removes most of the first two terms, leaving $(|S_{11}| - |S_{12}|)^{2} = 1/G_{\mathrm{ps}}$, where $|S_{11}|^{2} - |S_{12}|^{2} = 1$ for $\eta = 1$; for $\hat{X}_{-}$ $(\theta = -\pi /4)$ it adds and gives $(|S_{11}| + |S_{12}|)^{2} = G_{\mathrm{ps}}$. This is how the correlation between the two members of each pair cancels part of the vacuum noise in $\hat{X}_{+}$. Fourier transforming the quadrature equations at arbitrary $\omega$, inserting them into the output relation and normalizing to the vacuum noise gives the output quadrature spectra, with the collection efficiency $\eta = \kappa_{\mathrm{ext}}/\kappa$ \cite{ref48,ref49} (derivation in Appendix~D):

\begin{equation}
{{S}_{\pm }}(\omega )=1\mp \frac{4\eta x}{{{(1\pm x)}^{2}}+{{(2\omega /\kappa )}^{2}}},\qquad \eta =\frac{{{\kappa }_{\text{ext}}}}{\kappa }
\label{eq:34}
\end{equation}

where $S_{+}$ is the squeezed and $S_{-}$ the anti-squeezed quadrature. Here $\omega$ is the frequency offset from $\omega_{p}/2$, and $\eta = \kappa_{\mathrm{ext}}/\kappa$ is the fraction of the intracavity field that leaves through the port; the remaining fraction $1 - \eta$ is lost in the internal bath and replaced by vacuum, which limits the squeezing at threshold to $S_{+}(0) = 1 - \eta$. Eq.~\eqref{eq:34} is exact only for a quadratic Hamiltonian. To include the Kerr and sixth-order terms, we solve the Lindblad master equation \cite{ref50,ref51} for the intracavity state \cite{ref31,ref48} as:

\begin{equation}
\frac{d\hat{\rho }}{dt}=-\frac{i}{\hbar }\left[ {{{\hat{H}}}_{\text{rot}}}+\frac{\hbar {{K}_{6}}}{6}{{{\hat{a}}}^{\dagger 3}}{{{\hat{a}}}^{3}},\hat{\rho } \right]+\kappa \left( \bar{n}+1 \right)\mathcal{D}[\hat{a}]\hat{\rho }+\kappa \bar{n}\mathcal{D}[{{\hat{a}}^{\dagger }}]\hat{\rho }
\label{eq:35}
\end{equation}

where $\mathcal{D}[\hat{c}]\hat{\rho}=\hat{c}\hat{\rho}{{\hat{c}}^{\dagger}}-({{\hat{c}}^{\dagger}}\hat{c}\hat{\rho}+\hat{\rho}{{\hat{c}}^{\dagger}}\hat{c})/2$, $K_{6}$ is the sixth-order (two-photon-dependent) Kerr term and $\bar{n}$ is the thermal occupation of the baths, $\bar{n}={{[\exp (\hbar{{\omega}_{a}}/{{k}_{B}}T)-1]}^{-1}}\approx 5\times{{10}^{-8}}$ at $T = 20$ mK; $\hat{\rho}$ is the density operator of the intracavity field, the first dissipator describes the emission of photons into the port and the internal bath and the second their thermal absorption, and $K$ and $K_{6}$ enter in angular-frequency units, $K/\hbar$ and $K_{6}/\hbar$, as in Eq.~\eqref{eq:25}. The squeezing of the travelling output field follows from the time-normal-ordered correlation of the intracavity quadrature, evaluated with the quantum regression theorem \cite{ref48,ref49} [Appendix~D, where Eq.~\eqref{eq:35} is solved explicitly, first analytically for K = K6 = 0 and then numerically]:

\begin{equation}
{{S}_{\theta }}(\omega )=1+{{\kappa }_{\text{ext}}}\int_{-\infty }^{\infty }{d}\tau {{e}^{i\omega \tau }}\left\langle :\Delta {{{\hat{X}}}_{\theta }}(\tau )\Delta {{{\hat{X}}}_{\theta }}(0): \right\rangle ,\qquad {{\hat{X}}_{\theta }}=\hat{a}{{e}^{-i\theta }}+{{\hat{a}}^{\dagger }}{{e}^{i\theta }}
\label{eq:36}
\end{equation}

In Eq.~\eqref{eq:36}, $S_{\theta}(\omega)$ is the noise spectrum of the output quadrature ${{\hat{X}}_{\theta}}$ at the angle $\theta$, normalized such that vacuum gives $S_{\theta} = 1$; $\Delta{{\hat{X}}_{\theta}}={{\hat{X}}_{\theta}}-\langle{{\hat{X}}_{\theta}}\rangle$ is the fluctuation, the operator ``: \ldots{} :'' denotes time-normal ordering, and the squeezing and anti-squeezing are the minimum and maximum of $S_{\theta}(0)$ over $\theta$. For $K = K_{6} = 0$, Eq.~\eqref{eq:36} reproduces Eq.~\eqref{eq:34} exactly, which we use to validate the numerical truncation (Appendix~D) \cite{ref48,ref49}.

\subsection{Noise figure, signal-to-noise ratio and dynamic range}

The usefulness of a JPA in a qubit-readout chain is quantified by three groups of figures of merit, defined in this section \cite{ref8,ref13,ref61}: (i) the noise added by the amplifier, expressed as an added photon number, a noise temperature or a noise figure [Eqs.~\eqref{eq:37} and (38)]; (ii) the improvement of the signal-to-noise ratio of the complete chain, which depends on how the noise and gain of the JPA combine with the noise of the following HEMT and on whether squeezed light is used [Eqs.~\eqref{eq:39} and (40)]; and (iii) the dynamic range, i.e. the ratio of the largest signal that is amplified without distortion to the noise floor of the amplifier [Eqs.~\eqref{eq:41} and (42)]. A fourth condition, specific to arrays, is that the internal modes of the junction chains stay away from the amplifier mode [Eq.~\eqref{eq:44}]. The same noise, gain and dynamic-range budget governs the integrated cryogenic receiver stages that follow the first amplifier \cite{ref62,ref63}.

The added noise of a linear amplifier referred to its input is bounded by the Caves limit, and is converted into a noise temperature in the usual way \cite{ref7,ref8}:

\begin{equation}
{{n}_{\text{add}}}\ge \frac{1}{2}\left| 1-\frac{1}{G} \right|,\qquad {{T}_{N}}=\frac{\hbar {{\omega }_{a}}}{{{k}_{B}}}{{n}_{\text{add}}}
\label{eq:37}
\end{equation}

Here $n_{\mathrm{add}}$ is the noise added by the amplifier, referred to its input, in photons per unit bandwidth (quanta), $G$ the power gain, $T_{N}$ the noise temperature, $k_{B}$ Boltzmann's constant and $\omega_{a}$ the signal angular frequency. For large gain the bound is half a photon for phase-preserving amplification, whereas a phase-sensitive amplifier can amplify one quadrature without added noise \cite{ref7}. Two noise figures are reported. The conventional noise figure refers $T_{N}$ to $T_{0} = 290$ K \cite{ref64,ref65}; it is almost zero for any Josephson amplifier and hides the quantum limit. The quantum noise figure refers the added noise to the vacuum noise $n_{\mathrm{vac}} = 0.5$ at the input \cite{ref7,ref8}, and equals 3.01 dB for an ideal phase-preserving amplifier and 0 dB for an ideal phase-sensitive one:

\begin{equation}
\text{NF}=10{{\log }_{10}}\left( 1+\frac{{{T}_{N}}}{{{T}_{0}}} \right),\qquad \text{N}{{\text{F}}_{Q}}=10{{\log }_{10}}\frac{{{n}_{\text{vac}}}+{{n}_{\text{add}}}}{{{n}_{\text{vac}}}},\qquad {{n}_{\text{vac}}}=\frac{1}{2}
\label{eq:38}
\end{equation}

\begin{figure*}[tb]
\centering
\includegraphics[width=\textwidth]{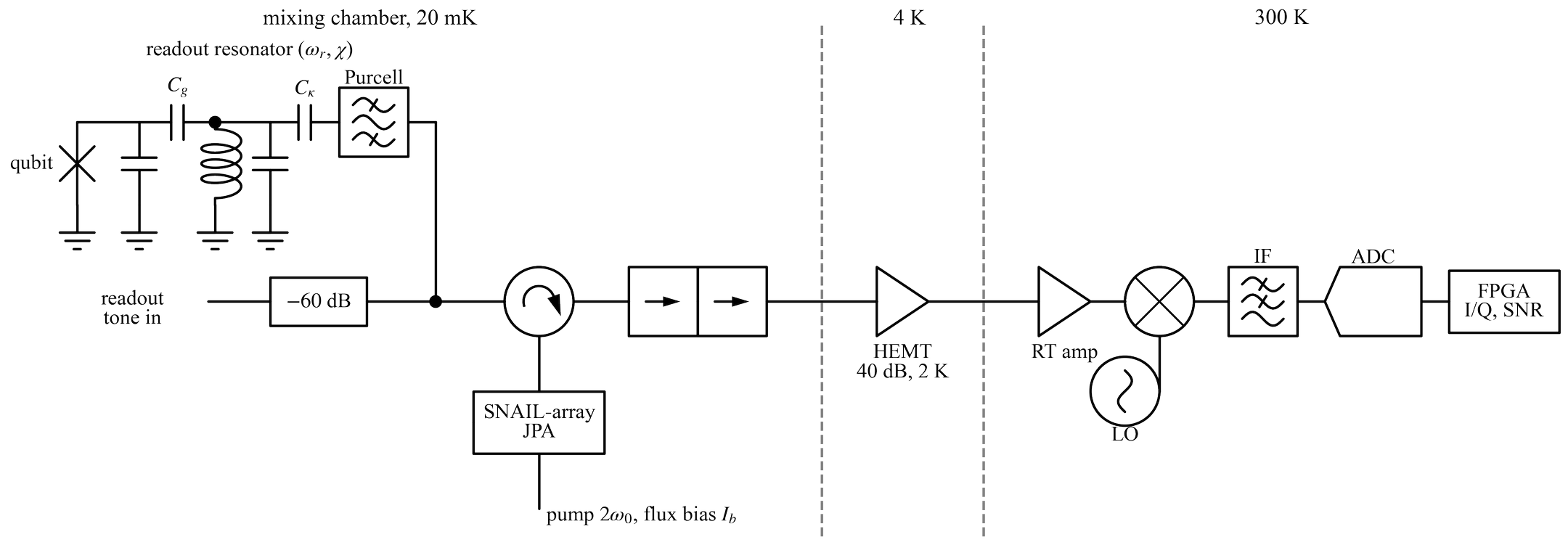}
\caption{Analog readout chain considered in Sec.~III F. The readout tone reaches the resonator through -60 dB of attenuation; the reflected signal is routed by a circulator to the array JPA (pump at $2\omega_{0}$ and flux bias $I_{b})$, passes two isolators, the HEMT at 4 K (G = 40 dB, $T_{\mathrm{HEMT}} = 2$ K) and a room-temperature amplifier, and is down-converted by an IQ mixer, filtered and digitized. The JPA input is also where squeezed vacuum from a second, identical JPA would be injected for squeezing-enhanced readout.}
\label{fig:2}
\end{figure*}

Here NF is the conventional noise figure with the reference temperature $T_{0} = 290$ K, $\mathrm{NF}_{Q}$ the quantum noise figure and $n_{\mathrm{vac}}$ = 1/2 the vacuum noise per mode \cite{ref7,ref64}. Figure~\ref{fig:2} shows the analog readout chain in which the amplifier is embedded \cite{ref1,ref9,ref13}. The readout tone, generated at room temperature, is attenuated by 60 dB on its way to the mixing chamber to suppress thermal photons, reflects from the readout resonator that is dispersively coupled to the qubit, and is routed by a circulator to the array JPA, which is pumped at $2\omega_{0}$ and flux biased by $I_{b}$. The amplified signal passes two isolators, which protect the qubit from the pump and from the noise of the following stages, the HEMT at the 4-K stage and a room-temperature amplifier, before it is down-converted by an IQ mixer, filtered and digitized. The JPA input is also the point where squeezed vacuum from a second, identical JPA can be injected. In the readout chain of Fig.~\ref{fig:2} the JPA is followed by a lossy link of efficiency $\eta_{\mathrm{out}}$ and by the HEMT with $n_{H} = k_{B}T_{\mathrm{HEMT}}/\hbar \omega$ noise photons. The Friis formula then gives the system noise referred to the JPA input \cite{ref8,ref64,ref65} introduced as:

\begin{equation}
{{n}_{\text{sys}}}=\frac{1}{2}+{{n}_{\text{add}}}+\frac{(1-{{\eta }_{\text{out}}})/2+{{n}_{H}}}{{{\eta }_{\text{out}}}G},\qquad {{T}_{\text{sys}}}={{T}_{\text{JPA}}}+\frac{{{T}_{\text{HEMT}}}}{{{G}_{\text{JPA}}}}+\frac{{{T}_{\text{RT}}}}{{{G}_{\text{JPA}}}{{G}_{\text{HEMT}}}}
\label{eq:39}
\end{equation}

and the SNR improvement with respect to a chain without JPA, $n_{\mathrm{sys}}^{(0)}$. Here $n_{\mathrm{sys}}$ is the total noise of the chain referred to the JPA input, including the half photon of vacuum, $\eta_{\mathrm{out}}$ the power transmission between the JPA and the HEMT, $n_{H} = k_{B}T_{\mathrm{HEMT}}/\hbar \omega$ the HEMT noise in quanta; in the same way, $T_{\mathrm{sys}}$ the system noise temperature, $T_{\mathrm{JPA}}$, $T_{\mathrm{HEMT}}$ and $T_{\mathrm{RT}}$ the noise temperatures of the JPA, the HEMT and the room-temperature amplifier, and $G_{\mathrm{JPA}}$ and $G_{\mathrm{HEMT}}$ the gains of the first two stages; the second form shows that a large $G_{\mathrm{JPA}}$ suppresses the contribution of all subsequent stages \cite{ref65}. Equation~\eqref{eq:39} also shows what remains when the JPA gain is large: the last term becomes negligible and $n_{\mathrm{sys}}$ approaches 1/2 + $n_{\mathrm{add}}$, i.e. the vacuum noise at the input plus the noise added by the JPA, and for a phase-sensitive JPA $(n_{\mathrm{add}} \to 0)$ only the vacuum half photon is left. This half photon is not added by any component of the chain; it is the zero-point fluctuation of the field that carries the signal, and no amplifier can remove it. The noise can be reduced further only by reducing these input fluctuations themselves in the measured quadrature, i.e. by replacing the vacuum at the readout resonator by squeezed vacuum; this is how the squeezing generated by the JPA (Sec.~II E) enters the readout. Eq.~\eqref{eq:40} quantifies both steps: the SNR improvement of the chain with a JPA, and the reduced input noise when squeezed vacuum is used. If the readout quadrature is illuminated with squeezed vacuum delivered with efficiency $\eta_{\mathrm{in}}$ and detected phase-sensitively, its input noise is reduced to $S_{\mathrm{eff}}$ \cite{ref29,ref30,ref49}:

\begin{equation}
\Delta \text{SNR}=10{{\log }_{10}}\frac{n_{\text{sys}}^{(0)}}{{{n}_{\text{sys}}}},\qquad {{S}_{\text{eff}}}={{\eta }_{\text{in}}}{{S}_{+}}(0)+1-{{\eta }_{\text{in}}}
\label{eq:40}
\end{equation}

Here $\Delta \mathrm{SNR}$ is the improvement of the signal-to-noise ratio in dB, $n_{\mathrm{sys}}^{(0)}=1/2+[(1-\eta_{\mathrm{out}})/2+n_{H}]/\eta_{\mathrm{out}}$ the system noise without JPA, $S_{\mathrm{eff}}$ the noise of the squeezed readout quadrature at the resonator (vacuum = 1), $\eta_{\mathrm{in}}$ is the efficiency with which the squeezed vacuum reaches the readout resonator, and $S_{+}(0)$ the squeezing of Eq.~\eqref{eq:34} at zero offset. Both parts of Eq.~\eqref{eq:40} follow from simple arguments. The first relation holds because the JPA amplifies the signal and the input noise by the same factor: referred to the JPA input, the signal is the same with and without the JPA, so that the ratio of the two SNRs equals the inverse ratio of the input-referred system noises, $n_{\mathrm{sys}}^{(0)}/n_{\mathrm{sys}}$. The second relation describes the loss between the squeezer and the readout resonator. A lossy link of power transmission $\eta_{\mathrm{in}}$ acts like a beam splitter \cite{ref60}: the field that arrives at the resonator is ${{\hat{a}}_{\text{res}}}=\sqrt{{{\eta}_{\text{in}}}}{{\hat{a}}_{\text{sq}}}+\sqrt{1-{{\eta}_{\text{in}}}}\hat{v}$, where ${{\hat{a}}_{\text{sq}}}$ is the squeezed field and $\hat{v}$ the vacuum that enters through the loss port. Because the two fields are uncorrelated, their quadrature variances add with the weights $\eta_{\mathrm{in}}$ and $1 - \eta_{\mathrm{in}}$: $S_{\mathrm{eff}} = \eta_{\mathrm{in}}S_{+}(0)$ + (1 $-$ $\eta_{\mathrm{in}}) \times 1$, where 1 is the vacuum variance. Loss therefore always pulls the squeezing back toward the vacuum level: with $\eta_{\mathrm{in}} = 0.8$ even perfect squeezing, $S_{+}(0) \to 0$, gives at best $S_{\mathrm{eff}} = 0.2$, i.e. $-7.0$ dB. The upper end of the dynamic range is set by the input 1-dB compression point $P_{\mathrm{1dB}}$, the input power at which the gain has dropped by 1 dB; it is defined with the input power $P_{\mathrm{in}}$ of a coherent signal of photon flux $|\alpha_{\mathrm{in}}|^{2}$ \cite{ref33,ref40,ref64}:

\begin{equation}
G({{P}_{1\text{dB}}})={{G}_{0}}-1\ \text{dB},\qquad {{P}_{\text{in}}}=\hbar \omega |{{\alpha }_{\text{in}}}{{|}^{2}}
\label{eq:41}
\end{equation}

where $P_{\mathrm{1dB}}$ is the input 1-dB compression point, $G_{0}$ is the small-signal gain, $G(P)$ is the gain at the input power $P$, $P_{\mathrm{in}}$ is the signal power at the JPA input, $\omega$ is the signal angular frequency and $|\alpha_{\mathrm{in}}|^{2}$ is the signal photon flux (photons per second); its calculation is described in Sec.~III C. $P_{\mathrm{1dB}}$ is, however, not the dynamic range itself but only its upper end. The dynamic range is the ratio of the largest input power that is amplified without significant distortion, $P_{\mathrm{1dB}}$, to the smallest input power that can still be distinguished from the noise, i.e. the input-referred noise power $P_{N}$ of the amplifier in its bandwidth, which consists of the vacuum noise and the added noise of Eq.~\eqref{eq:37} \cite{ref64,ref66}:

\begin{equation}
\mathrm{DR}=\frac{P_{1\mathrm{dB}}}{P_{N}},\qquad P_{N}=\hbar\omega_{a}\left(\frac{1}{2}+n_{\mathrm{add}}\right)\frac{B}{2\pi}
\label{eq:42}
\end{equation}

where $B$ is the full width at half maximum of the gain [Eq.~\eqref{eq:30}] in angular units and $n_{\mathrm{add}}$ the added noise; in decibels DR = $P_{\mathrm{1dB}} - P_{N}$ with both powers in dBm. The three arrays compared here have the same bandwidth and added noise (Sec.~III B), so that their dynamic ranges differ only through $P_{\mathrm{1dB}}$; this is why $P_{\mathrm{1dB}}$ is the quantity compared in Sec.~III C, where DR is also given.

Finally, the single-mode description requires the internal modes of the junction chain to lie above the pump. The chain is a discrete transmission line: every junction is an inductance $L_{\mathrm{JA}} = (\Phi_{0}/2\pi)^{2}/E_{\mathrm{JA}}$ in parallel with a capacitance $C_{A}$, and every island between two junctions has a capacitance $C_{0}$ to ground. Kirchhoff's current law at island $n$, with node flux $\Phi_{n}$, reads \cite{ref44} as:

\begin{equation}
C_{0}\ddot{\Phi}_{n}+C_{A}\left(2\ddot{\Phi}_{n}-\ddot{\Phi}_{n+1}-\ddot{\Phi}_{n-1}\right)+\frac{2\Phi_{n}-\Phi_{n+1}-\Phi_{n-1}}{L_{JA}}=0
\label{eq:43}
\end{equation}

Standing waves ${{\Phi}_{n}}\propto \cos (kn+\delta){{e}^{-i\omega t}}$ solve Eq.~\eqref{eq:43} if ${{\omega}^{2}}[{{C}_{0}}+2{{C}_{A}}(1-\cos k)]=2(1-\cos k)/{{L}_{JA}}$, and the boundary conditions at the two ends of a chain of $N_{\mathrm{tot}}$ junctions quantize the wave number, $k \to \pi k/N_{\mathrm{tot}}$ with $k = 1$, 2, \ldots{}. This gives the self-resonances of the chain, which coincide with Eq.~(7) of Ref.~\cite{ref44} when its junction number $N$ and junction capacitance $C_{J}$ are replaced by $N_{\mathrm{tot}}$ and $C_{A}$ \cite{ref44} introduced as:

\begin{equation}
{{\omega }_{k}}={{\omega }_{pA}}\sqrt{\frac{1-\cos (\pi k/{{N}_{\text{tot}}})}{1-\cos (\pi k/{{N}_{\text{tot}}})+{{C}_{0}}/2{{C}_{A}}}},\qquad {{N}_{\text{tot}}}=M(N+1)
\label{eq:44}
\end{equation}

Here $\omega_{k}$ is the angular frequency of the $k^{\mathrm{th}}$ chain mode, ${{\omega}_{pA}}=1/\sqrt{{{L}_{JA}}{{C}_{A}}}$ the plasma frequency of a chain junction, $C_{A}$ its capacitance, $C_{0}$ the capacitance of each island to ground and $N_{\mathrm{tot}} = M(N + 1)$ the total number of junctions in the array. For long chains, $\pi^{2}/N_{\mathrm{tot}}^{2} \ll C_{0}/C_{A}$, the lowest mode is ${{\omega}_{1}}\approx{{\omega}_{pA}}(\pi /{{N}_{\text{tot}}})\sqrt{{{C}_{A}}/{{C}_{0}}}$; it decreases as $1/N_{\mathrm{tot}}$, which bounds the number of junctions, and therefore the dilution, that a structure can afford (Sec.~III E). This result has a direct consequence for the amplifier, which is the reason why it is needed. The single-mode description of Sec.~II A assumes that the phase divides uniformly among the cells and that every chain behaves as a lumped inductance. Both assumptions hold only if all internal modes of the chains lie above every frequency that is present in the circuit, and the highest of these is the pump at $\omega_{p} \approx 2\omega_{a} = 2\pi \times 14$ GHz. If the lowest chain mode $\omega_{1}$ falls below the pump, (i) the pump can excite this mode directly, so that pump power is absorbed and the array heats; (ii) the pump can drive parametric processes that involve the chain modes, which open spurious gain and loss channels; and (iii) the phase no longer divides uniformly, so that the coefficients of Eqs. \eqref{eq:6}--\eqref{eq:9} lose their meaning. If $\omega_{1}$ falls even below the signal frequency, the chain mode hybridizes with the amplifier mode and the device is no longer the single-mode amplifier analyzed here. The condition $\omega_{1} > \omega_{p} \approx 2\omega_{a}$ therefore bounds the total number of junctions: with Eq.~\eqref{eq:44}, $f_{\mathrm{pA}} = 25$ GHz and $C_{0}/C_{A} = 10^{-3}$ it requires $N_{\mathrm{tot}} \le 146$, i.e. $M \le 36$ for the SNAIL (4 junctions per cell), $M = 1$ for the fluxonium (101 junctions per cell) and no $M$ at all for the Blochnium (2,001 junctions per cell) \cite{ref44} [Sec.~III E, Fig.~\ref{fig:6}(g)].

\begin{figure*}[tb]
\centering
\includegraphics[width=\textwidth]{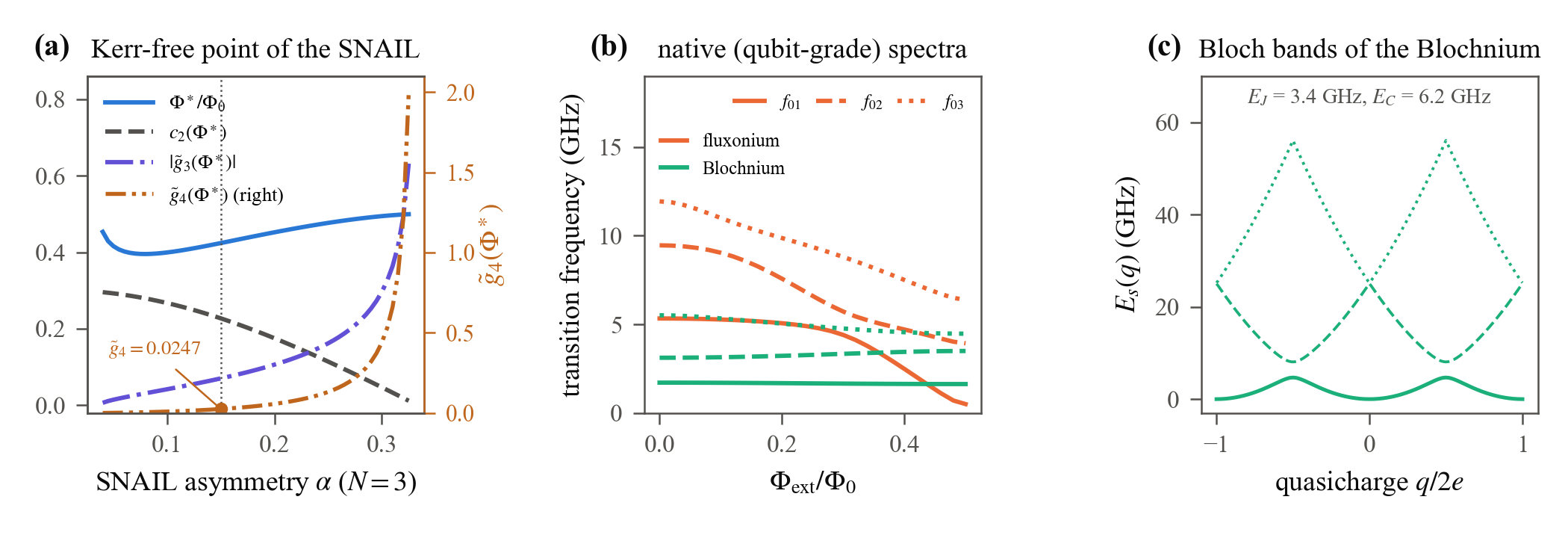}
\caption{(a) SNAIL with $N = 3$: Kerr-free flux $\Phi^{*}$, $c_{2}(\Phi^{*})$, $|{{\tilde{g}}_{3}}({{\Phi}^{*}})|$ and, on the right axis, the quartic factor, $g_{4} = \tilde{g}_{4}E_{C}/M^{2}$, $\tilde{g}_{4}(\Phi^{*})=5\tilde{g}_{3}^{2}(\Phi^{*})$ of Eq.~\eqref{eq:10} (dot: 0.0247 at the chosen $\alpha)$ versus $\alpha$; the dotted line marks the chosen $\alpha$. (b) Transition frequencies $f_{01}$, $f_{02}$, and $f_{03}$ of the native fluxonium $(E_{J}$, $E_{C}$, $E_{L} = 4.0$, 1.0, 0.9 GHz) and Blochnium (3.4, 6.2, 0.06 GHz) versus flux. (c) Lowest three Bloch bands of the Blochnium junction versus quasi-charge. Panel (a) supports the choice of $\alpha$ for the SNAIL (Sec.~II B), and panels (b) and (c) the native fluxonium and Blochnium parameters of Secs.~II C and II D (Appendix~F).}
\label{fig:3}
\end{figure*}

\begin{figure*}[tb]
\centering
\includegraphics[width=\textwidth]{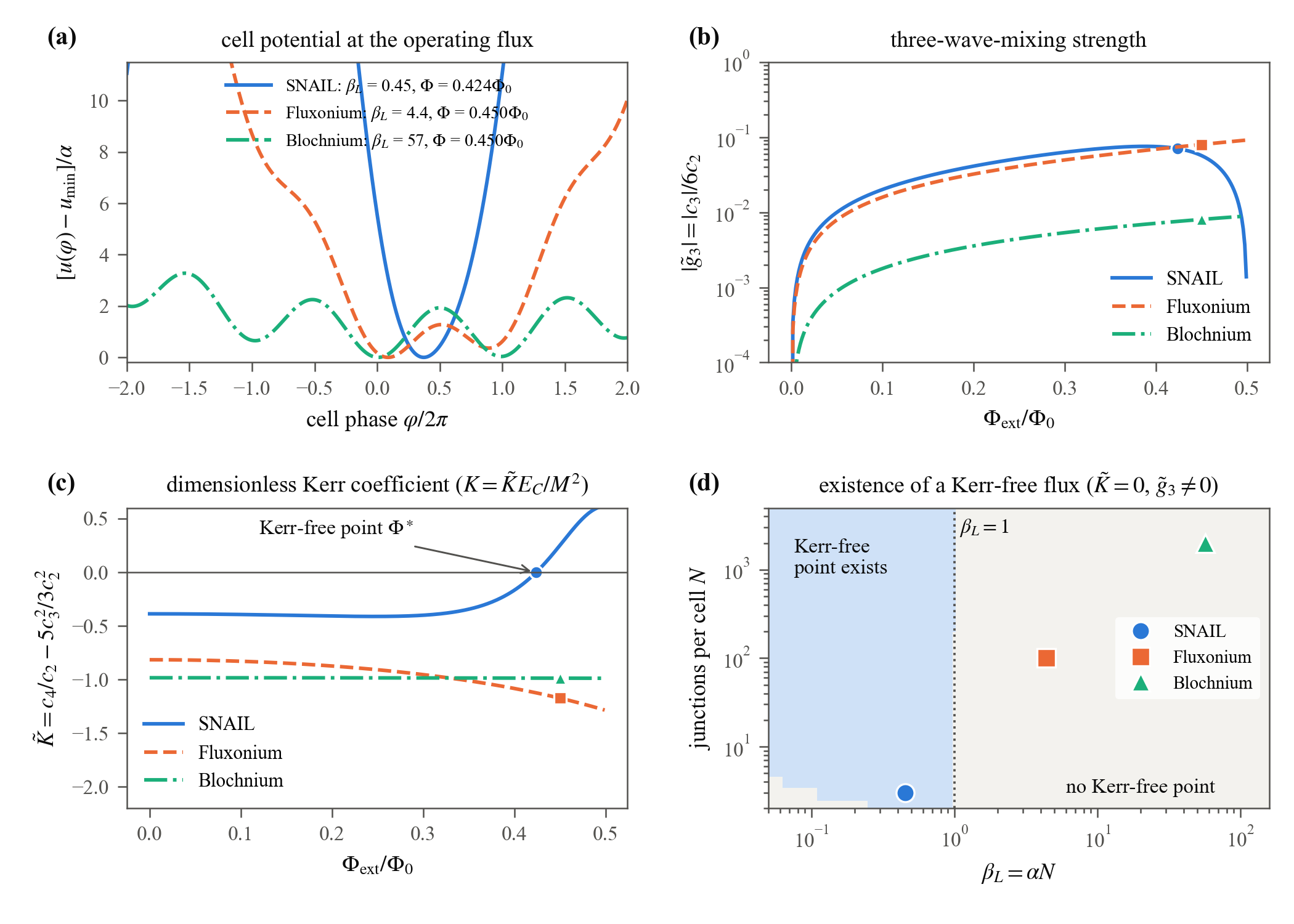}
\caption{Structure-resolved nonlinearity. (a) Cell potential, Eq.~\eqref{eq:1}, at the operating flux, in units of the small-junction energy. (b) 3WM factor $|{{\tilde{g}}_{3}}|$ and (c) Kerr factor $\tilde{K}$ of Eq.~\eqref{eq:9} versus flux on the ground-state branch; symbols mark the operating points. (d) Existence of a Kerr-free flux in the $(\beta_{L}$, N) plane from a numerical search $(\beta_{L}$ $<=3$, $N<=200)$ completed by the large-N criterion of Eq.~\eqref{eq:19}.}
\label{fig:4}
\end{figure*}

\section{Results and simulations}

All arrays are designed with the same rules: $\omega_{a}/2\pi = 7.0$ GHz, $E_{C}/h = 0.10$ GHz (C = 194 fF, $\varphi_{\mathrm{zpf}} = 0.239)$, M = 20 cells unless stated otherwise, $\kappa_{\mathrm{ext}}/2\pi = 100$ MHz, $Q_{i} = 2*10^{4}$ $(\kappa_{\mathrm{in}}/2\pi = 0.35$ MHz, $\eta = 0.9965)$ and a bath temperature of 20 mK. Exact mode spectra are obtained by diagonalizing Eq.~\eqref{eq:2} in a 70-state Fock basis with the potential kept to all orders. Pumped operation is computed with a harmonic-balance model that slaves the dc, pump and mixing harmonics to the signal envelope, uses the exact cell potential, and tracks the pump frequency onto the Stark-shifted resonance (Appendix~E). The squeezing spectra are computed from Eq.~\eqref{eq:35} and Eq.~\eqref{eq:36} with Fock truncations of 80--160 states, which reproduce Eq.~\eqref{eq:34} to better than 0.05 dB at K = 0 (Appendix~D).

\subsection{Structure-resolved nonlinearity}

Before the amplifier itself is evaluated, it is necessary to know what each cell contributes to it. Every figure of merit studied in the following sections is fixed, through Eqs. \eqref{eq:6}--\eqref{eq:9}, by only a few properties of the isolated cell: the shape of its potential, its three-wave-mixing factor ${{\tilde{g}}_{3}}$, its Kerr factor $\tilde{K}$ and its curvature $c_{2}$. Figure~\ref{fig:4} therefore characterizes the three cells alone, independently of the array size, the linewidth or the pump, and evaluates these quantities at every flux on the ground-state branch. This separation is the central idea of the comparison: a difference that already appears in Fig.~\ref{fig:4} is a property of the structure and cannot be removed by a different choice of the array design, whereas a difference that appears only later is a consequence of the design rules. Figure~\ref{fig:4} also justifies the operating fluxes used in the remainder of the paper, which are marked by symbols in its panels (b) and (c).

Fig.~\ref{fig:4}(a) shows the cell potentials at the operating flux. The SNAIL $(\beta_{L}$ =0.45) has a single, asymmetric well; the fluxonium cell $(\beta_{L}$ =4.4) has a few wells separated by barriers of order $E_{\mathrm{Js}}$; the Blochnium cell $(\beta_{L}$ =56.7) has a dense comb of nearly degenerate wells on a very shallow parabola. Fig.~\ref{fig:4}(b) and Fig.~\ref{fig:4}(c) give the structure factors of Eq.~\eqref{eq:9} on the ground-state branch. The SNAIL and the fluxonium reach similar 3WM factors, $|{{\tilde{g}}_{3}}|\approx 0.07-0.08$, whereas the Blochnium stays below 0.009 for all fluxes, as predicted by Eq.~\eqref{eq:22}. The Kerr factor separates the structures qualitatively: $\tilde{K}$ of the SNAIL crosses zero at $\Phi^{*}=$ 0.424 $\Phi_{0}$, while the fluxonium $(\tilde{K}=$ $-1.173$ at $0.450\Phi_{0})$ and the Blochnium $(\tilde{K}=$ $-0.987)$ remain negative everywhere. Fig.~\ref{fig:4}(d) generalizes the result. A numerical search over 600 combinations of $\beta_{L}$ and N confirms Eq.~\eqref{eq:19}: Kerr-free points exist only to the left of $\beta_{L}$ =1 (short chains also need a minimum asymmetry, $\alpha =>0.13$ for N = 2 and $\alpha =>0.04$ for N = 3), which contains the SNAIL but neither the fluxonium nor the Blochnium. The operating flux of the latter two is chosen at $0.45\Phi_{0}$, where $|{{\tilde{g}}_{3}}|/|\tilde{K}|$ is close to its maximum while the ground-state well remains separated from the degenerate configuration at $0.5\Phi_{0}$. Figure~\ref{fig:4} thus condenses the comparison of the three cells into four critical quantities. (i) The potential landscape [Fig.~\ref{fig:4}(a)] decides whether the operating point is unique. The single well of the SNAIL guarantees a unique, hysteresis-free equilibrium at every flux, whereas the multi-well potentials of the fluxonium and the Blochnium allow the phase to be trapped in metastable wells, which the pump-induced phase swing $\theta_{p}$ of Table~\ref{tab:2} can visit. (ii) The 3WM factor $|\tilde{g}_{3}|$ [Fig.~\ref{fig:4}(b)] sets the pump needed for a given gain, $|\alpha_{p}| = x\kappa /12|g_{3}|$ (Appendix~E). Because the pump power scales as $1/\tilde{g}_{3}^{2}$, the ratio $(0.0703/0.0080)^{2} \approx 77$ explains why the Blochnium array needs about 18 dB more pump than the SNAIL array (Sec.~III B) \cite{ref40,ref41}. (iii) The Kerr factor $\tilde{K}$ [Fig.~\ref{fig:4}(c)] sets the frequency shift per photon and therefore the compression point and the non-Gaussian distortion of the squeezed state (Secs.~III C and III D). (iv) The curvature $c_{2}$, i.e. the curvature of the potentials of Fig.~\ref{fig:4}(a) at their minimum, is the inverse inductance of one cell in units of the chain-junction inductance $L_{J}$: the cell inductance is $L_{J}/c_{2}$ and the array inductance $ML_{J}/c_{2}$. Because all arrays must resonate at the same 7 GHz with the same shunt capacitance, they must have the same total inductance, i.e. the same value of $ML_{J}/c_{2}$. A cell with a small curvature, i.e. a large inductance, must compensate it with a proportionally smaller $L_{J}$, i.e. with larger junctions. Equation~\eqref{eq:5} expresses this as $E_{J} = M(\hbar \omega_{a})^{2}/(8E_{C}c_{2}) \propto 1/c_{2}$ at fixed $\omega_{a}$, $E_{C}$ and $M$. The long chains of the fluxonium and Blochnium cells act as large inductances and give small curvatures, $c_{2} = 0.048$ and 0.029, against 0.227 for the SNAIL; their junctions must therefore be 0.227/0.048 $\approx$ 4.8 and 0.227/0.029 $\approx$ 7.9 times stronger $(E_{J}/h = 25,726$ and 42,511 GHz against 5,393 GHz, Table~\ref{tab:2}), with critical currents of 52 and 86 $\mu A$ instead of 11 $\mu A$. The curvature does not change the amplifier performance directly, but it sets the junction size, the total junction count and therefore the fabrication effort. The Stark factor $|\tilde{K}/\tilde{g}_{3}^{2}+57/2|$ of Table~\ref{tab:1} combines (ii) and (iii): it measures how far a structure detunes itself when it is pumped to a given gain [Eq.~\eqref{eq:27}] and equals 28.5, 155 and 15,252 for the three cells; the constant 57/2 is the structure-independent cubic part of the Stark shift [Eq.~\eqref{eq:24}]: the cubic term enters the Stark shift of a pump at $2\omega_{a}$ with the weight $-63g_{3}^{2}/\hbar \omega_{a}$ per pump photon instead of the weight $-120g_{3}^{2}/\hbar \omega_{a}$ with which it enters $2K$ [Eq.~\eqref{eq:8}], which leaves the remainder (120 $-$ $63)g_{3}^{2}/\hbar \omega_{a} = 57g_{3}^{2}/\hbar \omega_{a}$, and the factor 1/2 appears because, once both parts are written with the structure factors of Eq.~\eqref{eq:9}, the common factor 2 of the Kerr part $2K$ is taken out of the bracket [see the derivation after Eq.~\eqref{eq:27}] \cite{ref40,ref41}. For the SNAIL at its Kerr-free point $\tilde{K} = 0$, so that its Stark factor is this cubic constant alone, 57/2 = 28.5. Finally, Fig.~\ref{fig:4}(d) shows that the presence of a Kerr-free point is not a matter of fine tuning but of the class, $\beta_{L} < 1$ or $\beta_{L} > 1$: no choice of flux can make a fluxonium or Blochnium cell Kerr free.

\subsection{Amplification: gain, bandwidth, pump power and Stark shift}

\begin{figure*}[tb]
\centering
\includegraphics[width=\textwidth]{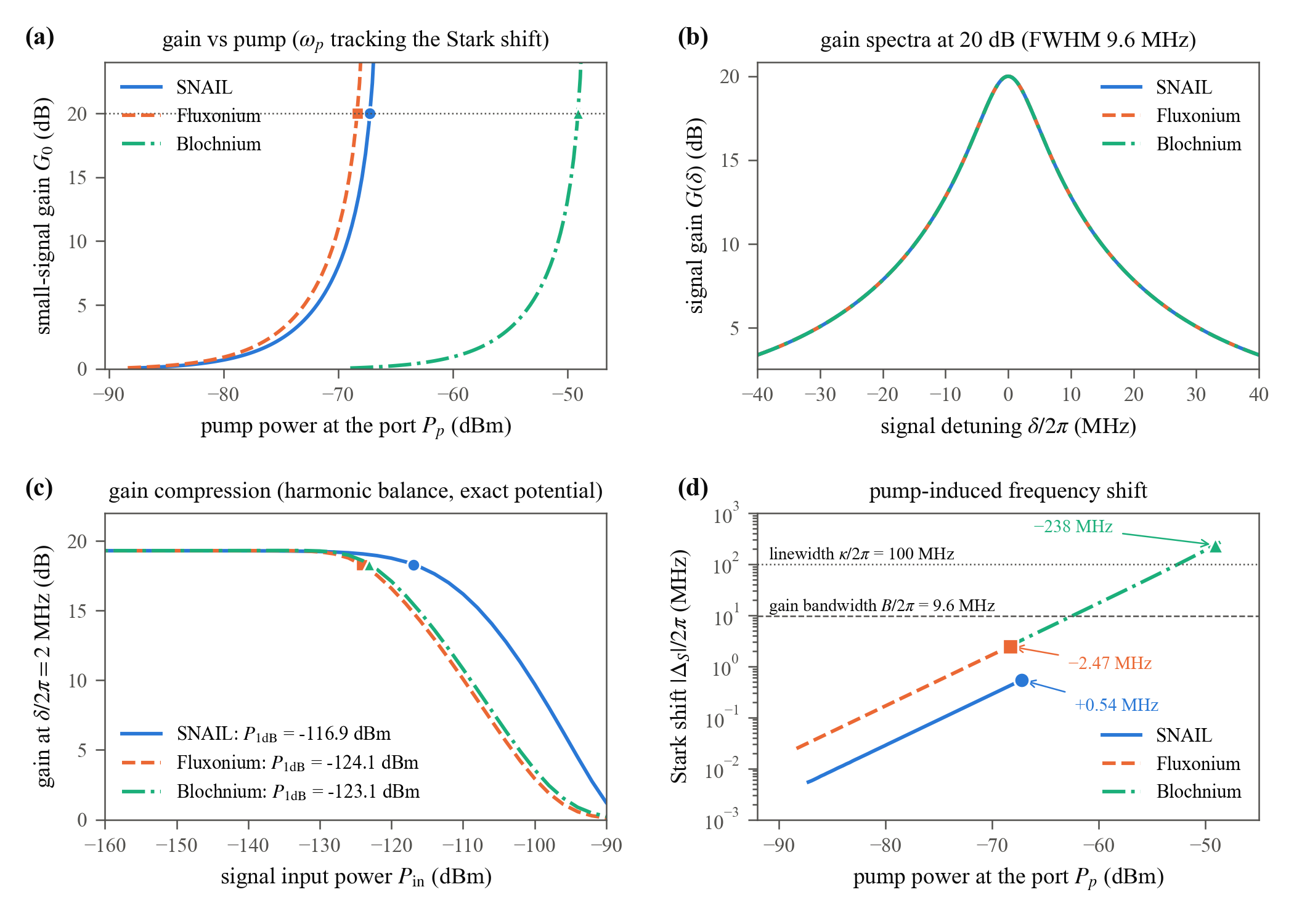}
\caption{Amplifier performance of the $M = 20$ arrays (harmonic-balance model with the exact potential). (a) Small-signal gain versus the pump power $P_{p}$ at the JPA port, with the pump frequency following the Stark-shifted resonance; symbols mark the 20 dB operating points. (b) Gain spectra at 20 dB. (c) Gain compression of a signal 2 MHz above $\omega_{p}/2$ versus its input power; symbols mark $P_{\mathrm{1dB}}$. (d) Magnitude of the pump-induced Stark shift versus pump power; the dotted line marks the linewidth $\kappa /2\pi$, the dashed line the gain bandwidth $B/2\pi$, and the labels give the shifts at the 20-dB operating points (symbols).}
\label{fig:5}
\end{figure*}

While the latter section compared the isolated cells, this section asks what happens when each cell is built into the 7-GHz array of Fig.~\ref{fig:1}(d) and pumped to the 20 dB of gain required for qubit readout. Four quantities are examined, because they are the first to be measured when a JPA is installed: the pump power needed for 20 dB, the gain spectrum and bandwidth, the gain compression and the pump-induced frequency shift. All three arrays are designed with identical rules (same frequency, charging energy, linewidth and internal loss), so that every difference that remains in Table~\ref{tab:2} and Fig.~\ref{fig:5} is a consequence of the structure factors of Sec.~III A. Table~\ref{tab:2} lists the three designs and their performance. To place the mode at 7 GHz with $M = 20$ cells, the SNAIL array needs chain junctions with $E_{J}/h = 5,393$ GHz $(I_{c} = 10.9$ $\mu A)$, whereas the fluxonium and Blochnium arrays need 25,726 and 42,511 GHz, because their long chains contribute only a small curvature $c_{2}$ [item (iv) of Sec.~III A]. The Kerr coefficients obtained from the exact spectra, $K/2\pi = -0.293$ MHz for the fluxonium array and $-0.247$ MHz for the Blochnium array, agree with the perturbative Eq.~\eqref{eq:8} to better than 1\%. The SNAIL array, biased at its exact Kerr-free flux $0.4239\Phi_{0}$, retains only the sixth-order term, $K_{6}/2\pi = 0.017$ kHz. Fig.~\ref{fig:5} characterizes the three $M = 20$ arrays of SNAIL, fluxonium, and Blochnium as amplifiers. Whereas Fig.~\ref{fig:4} describes the cells, Fig.~\ref{fig:5} shows how their properties appear in the four quantities that are measured first when a JPA is installed in a readout chain \cite{ref11,ref40}: Fig.~\ref{fig:5}(a) illustrates the gain versus pump power, which fixes the pump budget and the pump power that must be filtered away from the qubits; Fig.~\ref{fig:5}(b) shows the gain spectrum, which gives the instantaneous bandwidth and therefore how many readout resonators can be served and how fast; Fig.~\ref{fig:5}(c) illustrates the gain compression, which sets the dynamic range (Sec.~III C); and finally Fig.~\ref{fig:5}(d) demonstrates the pump-induced (Stark) frequency shift, which sets the stability of the operating point against pump-power drifts. All four are computed with the harmonic-balance model of Appendix~E, which keeps the exact cell potential, so that any difference between the curves is a structural effect. Fig.~\ref{fig:5}(a) shows the small-signal gain versus the pump power $P_{p}$. Here $P_{p}$ is the power of the pump tone incident on the JPA at its $50-\Omega$ port, i.e. at the reference plane of the coupling capacitor $C_{c}$, after all attenuators, filters and the circulator of Fig.~\ref{fig:2}. The power delivered by the room-temperature generator is larger by the attenuation of the line that carries the pump; for the 60 dB of the input line of Fig.~\ref{fig:2} it would be about $-7$ dBm for the SNAIL array. Because the pump frequency $\omega_{p} \approx 2\omega_{a}$ lies far outside the resonance, only a small part of this power builds up inside the mode: by the input--output relation of a mode driven at the detuning $\omega_{p} - \omega_{a} \approx \omega_{a}$, the intracavity pump amplitude is \cite{ref40,ref48}:

\begin{equation}
|\alpha_{p}|^{2}\simeq\frac{\kappa_{\mathrm{ext}}}{\left(\omega_{p}-\omega_{a}\right)^{2}}\,\frac{P_{p}}{\hbar\omega_{p}},\qquad\omega_{p}\simeq2\omega_{a}
\label{eq:45}
\end{equation}

This relation connects the two pump scales of Table~\ref{tab:2}: the intracavity amplitude $|\alpha_{p}|$, which is fixed by the required gain through $\varepsilon = 6g_{3}|\alpha_{p}|$ (Sec.~II E), and the port power $P_{p}$, which is what is measured. For the SNAIL array, $|\alpha_{p}| = 2.57$ corresponds to $P_{p} = -67.2$ dBm, and for all three arrays Eq.~\eqref{eq:45} agrees with the harmonic-balance result to within 0.5 dB. All three arrays reach 20 dB, the SNAIL at $-67.2$ dBm and the fluxonium at $-68.3$ dBm, whereas the Blochnium array needs $-49.1$ dBm because its 3WM coupling, $g_{3}/2\pi =$ $-0.34$ MHz, is ten times weaker than the latter ones. At equal parametric drive the three arrays are linear amplifiers with identical response: the gain spectra of Fig.~\ref{fig:5}(b) coincide, with a bandwidth of 9.60 MHz and an amplitude-gain--bandwidth product of 96 $\mathrm{MHz}\sim \kappa /2\pi$, as required by Eq.~\eqref{eq:30}. Fig.~\ref{fig:5}(c) will be discussed in details in the following section.

The structural difference appears in the pump-induced frequency shift, Fig.~\ref{fig:5}(d). The pump changes the resonance frequency of the array by $\Delta_{S}$ [Eqs.~\eqref{eq:24} and (27)]. Because the pump frequency is tuned so that $\omega_{p}/2$ follows the shifted resonance, $\Delta_{S}$ does not reduce the gain at the operating point, but it determines how strongly the operating point reacts when the pump power changes. Figure~\ref{fig:5}(d) shows $|\Delta_{S}|$ versus $P_{p}$ on logarithmic scales, together with two reference lines: the linewidth $\kappa /2\pi = 100$ MHz (dotted) and the gain bandwidth $B/2\pi = 9.6$ MHz (dashed). Two features can be read from it. First, all curves are straight lines of slope one, $|\Delta_{S}| \propto P_{p}$, as expected from Eq.~\eqref{eq:24}, $\Delta_{S} \propto |\alpha_{p}|^{2}$, with $|\alpha_{p}|^{2} \propto P_{p}$ [Eq.~\eqref{eq:45}]. Second, the curves are shifted vertically by the Kerr coefficient and horizontally by the pump power required for 20 dB, which is set by $g_{3}$. At 20 dB (symbols) the SNAIL array is shifted by only +0.54 MHz, because $K = 0$ removes the Kerr part of Eq.~\eqref{eq:24} and leaves only its structure-independent cubic part, $57g_{3}^{2}|\alpha_{p}|^{2}/\hbar \omega_{a} = 0.47$ MHz at 20 dB (the harmonic-balance model, which slightly overestimates this term, gives 0.54 MHz; Appendix~E); the fluxonium array by $-2.47$ MHz; and the Blochnium array by $-238$ MHz, more than twice its linewidth. The Blochnium and fluxonium arrays have similar Kerr coefficients (Table~\ref{tab:2}), so the 100-fold difference between their shifts comes entirely from the pump amplitude: the 3WM coupling of the Blochnium is ten times weaker $(g_{3}/2\pi = -0.34$ against $-3.34$ MHz), so that 20 dB requires a ten times larger intracavity pump amplitude, $|\alpha_{p}| = 22.25$ against 2.26, and $\Delta_{S} \propto |\alpha_{p}|^{2}$ grows by $(22.25/2.26)^{2} \approx 97$. The same numbers show how strongly each cell is driven: the pump makes the phase of every cell oscillate with the amplitude $\theta_{p} = 2\varphi_{\mathrm{zpf}}|\alpha_{p}|/M$ [Eq.~\eqref{eq:27}], 0.532 rad for the Blochnium against 0.054 and 0.062 rad for the fluxonium and the SNAIL, so that the Blochnium cells are driven far into the nonlinear part of their potential (cos 0.532 = 0.86). The Stark factor $|\tilde{K}/\tilde{g}_{3}^{2}+57/2|$ of Table~\ref{tab:1} (28.5, 155 and 15,252) condenses this argument into one number. The practical consequence is the sensitivity to pump-power fluctuations. Since $\Delta_{S} \propto P_{p}$, a relative change $\delta P_{p}/P_{p}$ of the pump power shifts the resonance by $\delta \Delta_{S} \approx \Delta_{S}$ $\delta P_{p}/P_{p}$, i.e. by 1\% of the Stark shift for a 1\% change of the pump power: 2.24 MHz for the Blochnium array, 0.025 MHz for the fluxonium array and 0.005 MHz for the SNAIL array (Table~\ref{tab:2}; these values are calculated with the harmonic-balance model at fixed pump frequency and agree with the 1\% estimate). Because the amplifier is degenerate, with signal and idler symmetric about $\omega_{p}/2$, such a detuning change the phase-preserving gain only to second order; a 1\% pump change alters the gain of all three arrays by the same $\pm 0.44$ dB through $x$, and the detuning of the Blochnium array adds only about 0.1 dB. It rotates, however, the amplified and squeezed quadratures to first order: a 1\% pump drift rotates them by 25 \textit{mrad} in the Blochnium array, against 0.27 and 0.06 \textit{mrad} in the fluxonium and SNAIL arrays [Fig.~\ref{fig:10}(d), Appendix~I], and a rotation of 25 \textit{mrad} is already enough to mix a large part of the anti-squeezed noise into the squeezed quadrature (Sec.~III D). The flux sensitivity of the mode, $\partial{{f}_{0}}/\partial{{\Phi}_{\text{ext}}}$, is a separate quantity and is not read from Fig.~\ref{fig:5}(d). It is calculated from the flux dependence of the curvature $c_{2}$ at fixed $E_{J}$, $E_{C}$ and $M$: since Eq.~\eqref{eq:5} gives $hf_{0} = \hbar \omega_{a} = (8E_{C}E_{J}c_{2}/M)^{1/2}$, i.e. $f_{0} \propto c_{2}^{1/2}$ at fixed $E_{J}$, $E_{C}$ and $M$, $\partial f_{0}/\partial \Phi_{\mathrm{ext}} = (f_{0}/2c_{2})$ $\partial c_{2}/\partial \Phi_{\mathrm{ext}}$. With $c_{2} = 0.227$ and $\partial c_{2}/\partial (\Phi_{\mathrm{ext}}/\Phi_{0}) = -0.954$ at $\Phi^{*}$, this gives $-14.70$ $\mathrm{GHz}/\Phi_{0}$ for the SNAIL array $(-2.21$ and $-0.018$ $\mathrm{GHz}/\Phi_{0}$ for the fluxonium and Blochnium arrays); a flux noise of 10 $\mu \Phi_{0}$ therefore detunes the SNAIL array by only 0.15 MHz, much less than its bandwidth [Fig.~\ref{fig:10}(e)].

\begin{table*}[tb]
\caption{Array JPA designs and performance at M = 20, $\omega_{a}/2\pi = 7.0$ GHz, $E_{C}/h = 0.1$ GHz, $\kappa_{\mathrm{ext}}/2\pi = 100$ MHz, $Q_{i} = 2*10^{4}$, $\kappa_{\mathrm{in}}/2\pi = 0.35$ MHz, $\eta = 0.9965$, T = 20 mK and 20 dB small-signal gain. Squeezing values are at the pump strength $x=$ 0.905 (master equation with optimized pump detuning, Appendix~D); SNR improvements are for the chain of Fig.~\ref{fig:2} relative to the HEMT-only chain.}
\label{tab:2}
\squeezetable
\setlength{\tabcolsep}{4pt}
\centering
\resizebox{\ifdim\width>\linewidth \linewidth\else \width\fi}{!}{%
\begin{tabular}{lccc}
\hline\hline
\textbf{Quantity} & \textbf{SNAIL} & \textbf{Fluxonium} & \textbf{Blochnium} \\ \hline
Chain junction $E_{J}/h$ (GHz) $/I_{c}$ $(\mu A)$ & 5,393 / 10.9 & 25,726 / 51.8 & 42,511 / 85.6 \\
Small junction $E_{\mathrm{Js}}/h$ (GHz) & 809 & 1,132 & 1,205 \\
$g_{3}/2\pi (\mathrm{MHz})$ & $-2.94$ & $-3.34$ & $-0.34$ \\
$K/2\pi$ (kHz) / $K/\kappa$ & 0.00 / 0.0000 & $-293.24$ / $-0.0029$ & $-246.63$ / $-0.0025$ \\
$K_{6}/2\pi$ (kHz) & 0.017 & $-0.035$ & $-0.051$ \\
Pump power at the port (dBm) & $-67.2$ & $-68.3$ & $-49.1$ \\
Pump amplitude $|\alpha_{p}|/$ cell swing $\theta_{p}$ (rad) & 2.57 / 0.062 & 2.26 / 0.054 & 22.25 / 0.532 \\
Stark shift $\Delta s/2\pi$ (MHz) & 0.54 & $-2.47$ & $-238$ \\
Stark shift per 1\% pump power (MHz) & 0.005 & 0.025 & 2.241 \\
Bandwidth $B/2\pi$ (MHz) $/\sqrt{G_{0}}B/2\pi$ (MHz) & 9.60 / 96 & 9.60 / 96 & 9.60 / 96 \\
$P_{\mathrm{1dB}}$ (dBm) & $-116.9$ & $-124.1$ & $-123.1$ \\
$n_{\mathrm{add}}$ (quanta) $/T_{N}$ (mK) & 0.499 / 168 & 0.499 / 168 & 0.499 / 168 \\
$\mathrm{NF}_{Q}$ phase-preserving / phase-sensitive (dB) & 3.01 / 0.017 & 3.01 / 0.017 & 3.01 / 0.017 \\
NF $(T_{0} = 290$ K) (dB) & 0.0025 & 0.0025 & 0.0025 \\
Output squeezing / anti-squeezing (dB) & $-22.2$ / +26.0 & $-17.6$ / +20.5 & $-18.0$ / +20.8 \\
$\Delta \mathrm{SNR}$ phase-preserving / phase-sensitive (dB) & 9.29 / 12.45 & 9.28 / 12.45 & 9.28 / 12.45 \\
Junctions $N_{\mathrm{tot}}/$ lowest chain mode (GHz) & 80 / 19.47 & 2,020 / 1.23 & 40,020 / 0.06 \\
\hline\hline
\end{tabular}}
\end{table*}

\subsection{Dynamic range}

In this section, the dynamic range of the circuits are discussed technically in detail. The upper end of the dynamic range of a JPA is set by its input 1-dB compression point $P_{\mathrm{1dB}}$, Eq.~\eqref{eq:41}, i.e. the input signal power at which the gain has dropped 1 dB below its small-signal value $G_{0}$ \cite{ref33,ref64,ref66}. Three mechanisms limit it in a pumped array. (i) \textit{Kerr detuning}: The amplified signal and its idler populate the mode with $n_{s} \approx n_{i} \approx G_{0}|\alpha_{\mathrm{in}}|^{2}/\kappa_{\mathrm{ext}}$ photons each; through the self- and cross-Kerr interactions they shift the resonance by about $K(n_{s} + 2n_{i}) \approx 3Kn_{s}$ \cite{ref41}, and the gain drops by 1 dB when this shift equals the detuning $\Delta_{\mathrm{1dB}}$ at which the linear gain of Eq.~\eqref{eq:30} has fallen by 1 dB $[\Delta 1\mathrm{dB} = 0.075\kappa$ at 20 dB; it follows from the gain of a detuned amplifier, Eq.~\eqref{eq:E5} (Appendix~E) \cite{ref8,ref66}: for large gain, $G(\Delta)$ $\approx$ G0[1 + $\Delta 2/(\kappa 2/4 - \varepsilon 2)]-2$, and the condition $G(\Delta 1\mathrm{dB})$ = G0 $-$ 1 dB gives , close to the exact root $0.0748\kappa$ of Eq. $(E5)]{{\Delta}_{1\text{dB}}}\simeq (\kappa /2)\sqrt{(1-{{x}^{2}})({{10}^{1/20}}-1)}=0.074\kappa$. This gives the quasi-static estimate derived in Appendix~E. Refs.~\cite{ref33,ref66} attribute the compression of Kerr-limited amplifiers to the same self- and cross-Kerr detuning but evaluate it numerically (Ref.~\cite{ref33} states the scaling $P_{\mathrm{1dB}} \propto \kappa /|K|)$; the closest closed form in the literature, Eq.~(4) of Ref.~\cite{ref40}, $P_{\mathrm{1dB}} \sim \hbar \omega_{a}\kappa^{2}/(|K|G_{0}^{5/4})$ up to a numerical factor, has the same scaling as Eq.~\eqref{eq:46}, because $\Delta_{\mathrm{1dB}} \approx 0.25\kappa G_{0}^{-1/4}$ for large gain. Eq.~\eqref{eq:46} is used only to identify the compression mechanism; all values of $P_{\mathrm{1dB}}$ below are obtained with the harmonic-balance model \cite{ref33,ref40,ref66} (Appendix~E):

\begin{equation}
P_{1\mathrm{dB}}^{(K)}\simeq\frac{\hbar\omega_{a}\kappa_{\mathrm{ext}}\Delta_{1\mathrm{dB}}}{3|K|G_{0}},\qquad n_{s}\simeq\frac{G_{0}|\alpha_{\mathrm{in}}|^{2}}{\kappa_{\mathrm{ext}}}
\label{eq:46}
\end{equation}

where $n_{s}$ is the intracavity signal photon number. Since $K \propto M^{-2}$ [Eq.~\eqref{eq:9}], the Kerr-limited compression point grows as $M^{2}$, i.e. by 6 dB per doubling of the number of cells. (ii) \textit{Pump depletion.} In three-wave mixing every signal photon and every idler photon is created by the conversion of one pump photon. As long as the signal is weak, the converted power is negligible, and the intracavity pump amplitude $|\alpha_{p}|$, and with it the parametric rate $\varepsilon = 6g_{3}|\alpha_{p}|$, stays at its set value. A strong signal, however, consumes a noticeable fraction of the pump photons: $|\alpha_{p}|$ and $\varepsilon$ decrease, the amplifier moves away from threshold and the gain drops. Because the gain depends very steeply on the pump strength near threshold, only a small depletion is needed: by Eq.~\eqref{eq:30}, $G_{0}$ falls from 20.0 to 19.0 dB when $x$ decreases by only 1.2\%, from 0.905 to 0.894. A cell that needs a large pump amplitude for the same gain (the Blochnium, $|\alpha_{p}| = 22.25)$ is depleted less by the same signal, because the converted photons are a smaller fraction of its pump \cite{ref40,ref67}. (iii) \textit{Higher-order nonlinearities.} The sixth-order term $K_{6}$ and the pump-dependent corrections of all orders remain when $K$ is tuned to zero. In the simulations all three mechanisms are contained in the harmonic-balance model. Gain compression is obtained by adding a signal tone 2 MHz above $\omega_{p}/2$ to the pumped harmonic-balance model and integrating the envelope equations to steady state; the model contains pump depletion, the self- and cross-Kerr shifts, the Stark shift and all higher orders of the potential. Fig.~\ref{fig:5}(c) shows that the SNAIL array compresses at $P_{\mathrm{1dB}} = -116.9$ dBm, while the fluxonium and Blochnium arrays compress at $-124.1$ and $-123.1$ dBm. For these two arrays Eq.~\eqref{eq:46} gives $-126.1$ and $-125.3$ dBm, about 2 dB below the full result and with the same $M^{2}$ scaling, which identifies the Kerr shift as their compression mechanism; for the SNAIL array at the Kerr-free point the estimate diverges. The corresponding output 1-dB compression points, $P_{\mathrm{1dB,out}} = P_{\mathrm{1dB}} + G_{s} - 1$ dB, where $G_{s} = 19.3$ dB is the small-signal gain at the 2-MHz offset of the test tone, are $-98.6$, $-105.8$ and $-104.8$ dBm; they mark the upper end of the dynamic range, i.e. the largest output power that the amplifier delivers without distortion, whose lower end is set by the amplified noise floor. Referred to the input, this floor is $P_{N} = -133.5$ dBm for all three arrays [Eq.~\eqref{eq:42} with $B/2\pi = 9.60$ MHz and $n_{\mathrm{add}} = 0.499]$, so that the compression-limited dynamic ranges, DR = $P_{\mathrm{1dB}} - P_{N}$, are 16.6, 9.4 and 10.4 dB for the SNAIL, fluxonium and Blochnium arrays. At the Kerr-free point the remaining compression mechanisms are pump depletion and the sixth-order term, which act at about five times higher signal power than the Kerr shift of the other two arrays. The Blochnium array compresses slightly later than the fluxonium array because its Kerr coefficient is 16\% smaller and its stiff pump is hardly depleted; its signal-dependent Stark shift produces only a 0.01 dB gain expansion before compression. The compression point scales as $M^{2}$ for all structures [Fig.~\ref{fig:6}(h)]: from $-128.9$ dBm at M = 5 to $-110.9$ dBm at M = 40 for the SNAIL, consistent with the measured dynamic range of SNAIL arrays and SQUID-array amplifiers \cite{ref33,ref34,ref40}.

\subsection{Squeezing generated by the three arrays}

Squeezing is quantified through the quadratures of the output field, ${{\hat{X}}_{\theta}}=\hat{a}{{e}^{-i\theta}}+{{\hat{a}}^{\dagger}}{{e}^{i\theta}}$, normalized such that vacuum has unit variance in every quadrature \cite{ref49,ref60}. The uncertainty relation $S_{\theta}S_{\theta+\pi/2} \ge 1$ allows the noise of one quadrature to fall below the vacuum level, $S_{+} < 1$ (a negative value of $10*\log_{10}S_{+}$ in dB), at the expense of the conjugate quadrature, $S_{-} > 1$ (anti-squeezing). The two-photon term of Eq.~\eqref{eq:25} generates the squeezing operator $\hat{S}(r)$, which transforms the quadratures as ${{\hat{X}}_{\pm}}\to{{e}^{\mp r}}{{\hat{X}}_{\pm}}$, so that an ideal squeezed vacuum has ${{S}_{\pm}}={{e}^{\mp 2r}}$. At the cavity output, the squeezing parameter is set by the parametric gain: at zero offset, Eq.~\eqref{eq:34} gives $S_{\pm}(0) = 1 \mp 4\eta x/(1 \pm x)^{2}$, and with the identity $4x/(1 \pm x)^{2} = \pm [1$ $-$ (1 $\mp$ $x)^{2}/(1 \pm x)^{2}]$ and $G_{\mathrm{ps}}$ = [(1 + $x)/(1 - x)]^{2}$ from Eq.~\eqref{eq:30} this becomes the inverse phase-sensitive gain diluted by the vacuum that enters through the internal loss \cite{ref49,ref60}:

\begin{equation}
S_{\pm}(0)=1-\eta+\eta\,G_{\mathrm{ps}}^{\mp1},\qquad G_{\mathrm{ps}}=\left(\frac{1+x}{1-x}\right)^{2}
\label{eq:47}
\end{equation}

Equation~\eqref{eq:47} shows that the output squeezing is the inverse of the phase-sensitive gain, diluted by the fraction $1 - \eta$ of vacuum that enters through the internal loss. A numerical example makes the two contributions explicit. At the 20-dB operating point, $x = 0.905$, the de-amplified quadrature has the power gain $1/G_{\mathrm{ps}}$ = [(1 $-$ $x)/(1 + x)]^{2} = 0.0025$, i.e. $-26.0$ dB. Without internal loss $(\eta = 1)$ the output noise in this quadrature would therefore be 0.25\% of the vacuum noise, i.e. $-26.0$ dB of squeezing. In our design, however, a fraction $1 - \eta$ = 0.35\% of the output field has not been processed by the amplifier: it is vacuum that entered through the internal loss channel and is not squeezed. The output variance is then $S_{+}(0) = 0.9965 \times 0.0025 + 0.0035 \approx 0.0060$, i.e. $-22.2$ dB; the un-squeezed 0.35\% is larger than the squeezed remainder, so that the loss, although small, dominates. Even infinite gain $(x \to 1$, $G_{\mathrm{ps}} \to \infty)$ cannot remove this contribution, which sets the loss limit $S_{+}(0) = 1 - \eta = 0.0035$, i.e. $-24.6$ dB. The Kerr and sixth-order terms add a second, structural limitation, which Eq.~\eqref{eq:34} does not contain. They make the frequency of the mode depend on the number of photons it contains: with the Kerr term of Eq.~\eqref{eq:25} the \textit{n}-photon state is shifted by $K*n(n$ $-$ 1)/2, so that each added photon detunes the next transition by $K$, and the $K_{6}$ term adds a shift that grows as $n^{2}$. In the Gaussian theory all photon-number components of the squeezed state rotate at the same frequency and the noise ellipse keeps its shape. With a Kerr term the components with more photons rotate faster than those with fewer, and three effects follow. (i) The ellipse is rotated with respect to the quadrature defined by the pump; this mean rotation can be compensated by detuning the pump, which is why the pump detuning is optimized in the simulations (Appendix~D). (ii) The ellipse is bent into a crescent, because its far ends, which contain the most photons, rotate more than its center; this deformation cannot be undone by any choice of quadrature or detuning, and it is a non-Gaussian property of the state. (iii) As a consequence, part of the anti-squeezed noise, which is very large near threshold $(S_{-} \approx 400$ at $x = 0.905)$, leaks into the squeezed quadrature. Because $S_{+}$ is so small near threshold, very little leakage is needed to spoil it: for a Gaussian ellipse rotated by an angle $\delta \theta$ the measured noise is $S_{+}\cos^{2}\delta \theta + S_{-}\sin^{2}\delta \theta$, so that at $x = 0.905$ a misalignment of only $(S_{+}/S_{-})^{1/2} \approx 4$ mrad doubles the noise in the squeezed quadrature, i.e. costs 3 dB of squeezing. The effect grows with the intracavity photon number $\bar{n} = x^{2}/[2(1 - x^{2})]$ (Appendix~D), which is 0.48 at $x = 0.7$ but 2.26 at $x = 0.905$, and with the ratio $|K|/\kappa$. It is therefore negligible at small pump strength and dominant near threshold \cite{ref31}. The exact output spectrum, including all three effects, is obtained by solving the master equation, Eqs.~\eqref{eq:35} and (36), which we now do for the three arrays.

\begin{figure*}[tb]
\centering
\includegraphics[width=\textwidth]{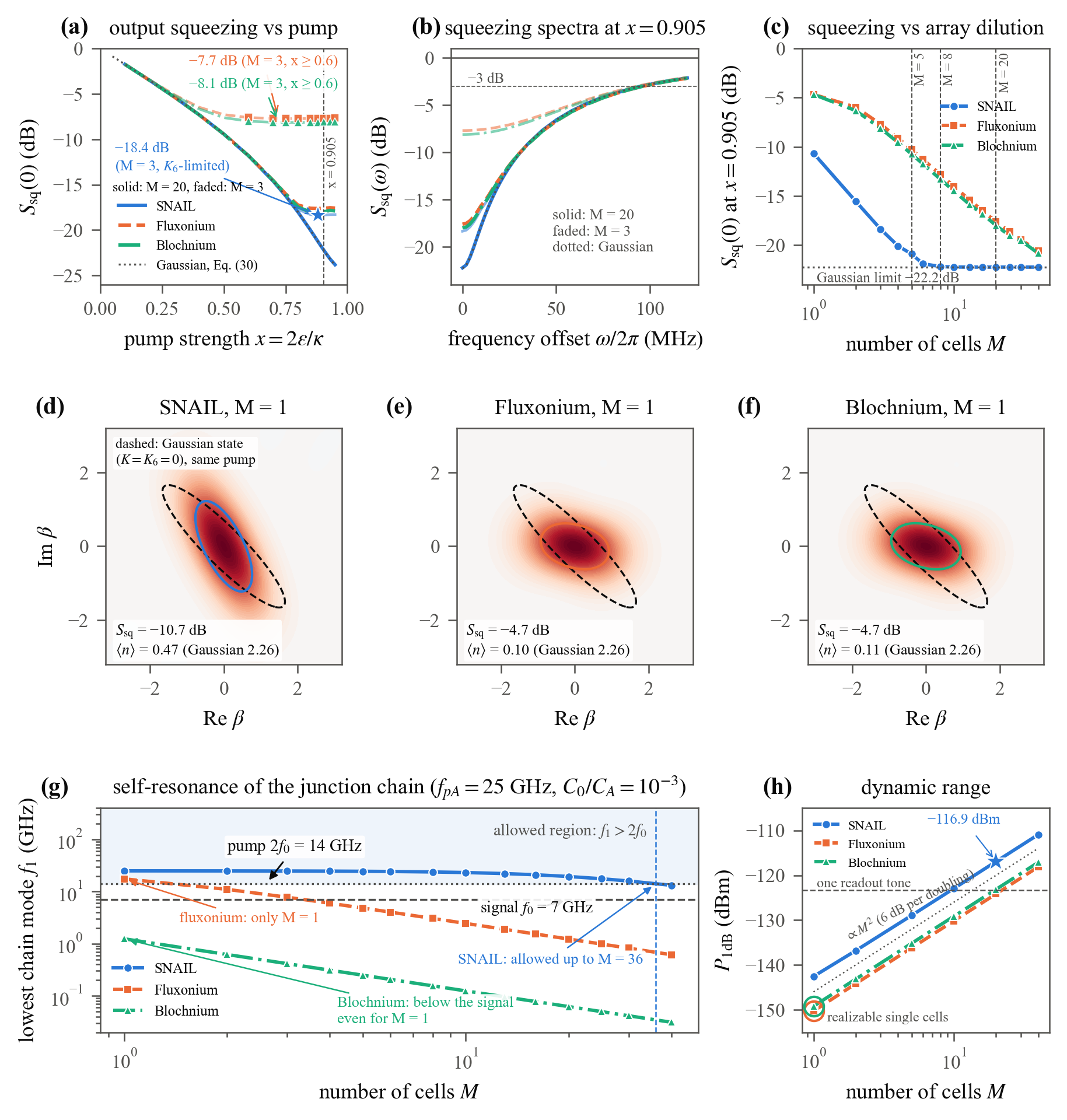}
\caption{Squeezing generated by the arrays. (a) Output squeezing $S_{+}(0)$ versus pump strength for $M = 20$ (solid) and $M = 3$ (faded), master equation with Kerr and $K_{6}$ terms and optimized pump detuning; the dotted line is the Gaussian result, Eq.~\eqref{eq:34}, the dashed line marks the 20-dB pump strength, the symbols mark the $M = 3$ plateaus of the fluxonium and Blochnium arrays and the star the maximum of the $M = 3$ SNAIL array. (b) Squeezing spectra at $x = 0.905$ (dotted: Gaussian). (c) Squeezing at $x = 0.905$ versus the number of cells; dotted: Gaussian (loss-limited) value; dashed vertical lines: $M = 5$, 8 and 20. (d)--(f) Intracavity Wigner functions for $M = 1$ at $x = 0.905$ (axes in units of the coherent-state amplitude $\beta)$; colored line: contour at $e^{-1/2}$ of the maximum; dashed line: the same contour of the Gaussian state $(K = K_{6} = 0$, $\langle n\rangle = 2.26)$. (g) Lowest self-resonance of the junction chain, Eq.~\eqref{eq:44}, versus $M$; arrows mark the pump frequency $2f_{0} = 14$ GHz (dotted) and the signal frequency $f_{0} = 7$ GHz (dashed), and the shaded area is the allowed region $f_{1} > 2f_{0}$. (h) Input 1-dB compression point versus $M$; dotted: $M^{2}$ scaling (6 dB per doubling of $M)$; dashed: power of one readout tone; star: SNAIL array with $M = 20$; circles: realizable single fluxonium and Blochnium cells.}
\label{fig:6}
\end{figure*}

Fig.~\ref{fig:6}(a) shows the output squeezing at zero frequency offset versus the pump strength $x = 2\varepsilon /\kappa$, with the pump detuning optimized at each point as in an experiment \cite{ref32}. For $M = 20$ all three arrays follow the Gaussian result of Eq.~\eqref{eq:34} up to $x \approx 0.7$, and beyond this point they separate. At the 20-dB pump strength $(x = 0.905)$ the SNAIL array gives $-22.2$ dB, the Gaussian value of Eq.~\eqref{eq:47}, and follows it up to $-23.8$ dB at $x = 0.95$, whereas the fluxonium and Blochnium arrays saturate at $-17.6$ and $-18.0$ dB. Although the Kerr coefficient of these diluted arrays is very small, only about 0.3\% of the linewidth $(|K|/\kappa = 2.9 \times 10^{-3}$ and $2.5 \times 10^{-3})$, it costs 4.6 and 4.2 dB of squeezing at the 20-dB operating point. The reason is the leakage mechanism described above: near threshold the squeezed quadrature carries only 0.6\% of the vacuum noise, whereas the anti-squeezed quadrature carries about 400 times the vacuum noise, so that even a slight photon-number-dependent rotation and bending of the ellipse is enough to fill the squeezed quadrature. This sensitivity to a small residual Kerr term near threshold agrees with the higher-order analysis of Ref.~\cite{ref31}. The anti-squeezed quadrature shows the other side of the same physics. For the SNAIL array the anti-squeezing, +26.0 dB, is larger in magnitude than the squeezing, $-22.2$ dB. Both follow from Eq.~\eqref{eq:47}. The anti-squeezed quadrature is amplified, $S_{-}(0) = \eta G_{\mathrm{ps}}$ + (1 $-$ $\eta) \approx 400$, and the 0.35\% of un-squeezed vacuum added by the internal loss is negligible compared with this large number, so that $S_{-} \approx G_{\mathrm{ps}} = +26.0$ dB is practically unaffected by the loss. The squeezed quadrature, $S_{+}(0) \approx 0.0060$, is by contrast dominated by the same 0.35\% (see above). The product $S_{+}S_{-} \approx 2.4$ is therefore larger than the value 1 of a pure, minimum-uncertainty squeezed vacuum: the 0.35\% internal loss turns the pure state into a mixed one, and the asymmetry between +26.0 and $-22.2$ dB is the signature of this mixing \cite{ref49,ref60}. For the Kerr-limited arrays the anti-squeezing is smaller, +20.5 and +20.8 dB, for a different reason. Their best squeezing is reached with the pump detuned from the shifted resonance $(\Delta \approx -0.19\kappa$, Appendix~D), because the detuning reduces the intracavity photon number, from 2.26 to 1.18 and 1.23, and with it the Kerr-induced deformation of the ellipse; a smaller photon number, however, also means a weaker effective parametric gain and hence less anti-squeezing. Figures~\ref{fig:6}(a) and \ref{fig:6}(b) answer two different questions. Figure~\ref{fig:6}(a) gives one number per operating point, the squeezing at the center of the band $(\omega = 0$, exactly at $\omega_{p}/2)$, as a function of the pump strength; it shows how much squeezing a structure can produce at best and where the Kerr term sets in. A readout signal, however, occupies a finite bandwidth, of the order of the readout-resonator linewidth $\kappa_{r}/2\pi = 4$ MHz, and squeezing is useful only if it covers this band. Figure~\ref{fig:6}(b) therefore shows the full squeezing spectrum $S_{+}(\omega)$ at the 20-dB operating point, $x = 0.905$, for $M = 20$ (solid) and $M = 3$ (faded), together with the Gaussian spectrum of Eq.~\eqref{eq:34} (dotted). For the SNAIL array the spectrum coincides with the Gaussian result: by Eq.~\eqref{eq:34}, the squeezed part of the noise, $S_{+}(\omega)$ $-$ (1 $-$ $\eta)$, doubles at the offset $\omega = \kappa (1 - x)/2$, so that the deep squeezing is concentrated in a band of full width $\kappa (1 - x) \approx 9.6$ MHz around $\omega_{p}/2$, the same as the gain bandwidth $B$ \cite{ref49}; the squeezing is $-22.2$ dB at the center, $-20.7$ dB at $\pm 4.8$ MHz, $-17.8$ dB at $\pm 10$ MHz and $-13.2$ dB at $\pm 20$ MHz, and it vanishes only far outside the band, where $S_{+} \to 1$ for $|\omega | \gg \kappa$. The Kerr-limited arrays lose squeezing mainly at the center of the band, where the squeezing is strongest and the photon number largest: at $M = 20$ their spectra start at $-17.6$ and $-18.0$ dB and join the Gaussian curve beyond about 20 MHz, and at $M = 3$ they stay near $-8$ dB over the whole readout band. Unfortunately, the center of the band is exactly where a readout resonator would be placed.

The structural effect becomes decisive when the dilution is limited. At $M = 3$ (faded curves) the squeezing of the fluxonium and Blochnium arrays saturates at $-7.7$ and $-8.2$ dB for $x \gtrsim 0.6$, independent of how hard the array is pumped, while the SNAIL array follows the Gaussian curve up to $x \approx 0.75$ and reaches $-18.4$ dB before its residual sixth-order term takes over near threshold [star in Fig.~\ref{fig:6}(a); see below]. Fig.~\ref{fig:6}(c) shows the squeezing at the 20-dB pump strength versus $M$. The SNAIL array remains within 0.1 dB of the Gaussian value down to $M = 8$ and still gives $-15.6$ and $-10.7$ dB at $M = 2$ and 1, where only its residual $K_{6}$ acts. The fluxonium array gives $-4.7$, $-6.0$ and $-7.7$ dB at $M = 1$, 2 and 3, improves only slowly with dilution $(-14.0$ dB at $M = 10$, $-17.6$ dB at $M = 20$ and $-20.6$ dB at $M = 40)$ and does not reach the Gaussian value, $-22.2$ dB [dotted line in Fig.~\ref{fig:6}(c)], within the range of M considered; the Blochnium array behaves almost identically $(-4.7$, $-6.3$, $-8.1$, $-14.5$, $-18.0$ and $-20.8$ dB). For $M \le 5$ the Kerr term thus costs the fluxonium and Blochnium arrays 11--18 dB of squeezing with respect to the Gaussian limit, and 6--11 dB with respect to a SNAIL array of the same size [the dashed vertical lines in Fig.~\ref{fig:6}(c) mark M = 5, 8 and 20]. The Wigner functions of the intracavity state for $M = 1$, Figs.~\ref{fig:6}(d)--\ref{fig:6}(f), make the mechanism visible. The SNAIL cell produces a squeezed ellipse with 0.47 photons, whereas the Kerr shift of the fluxonium and Blochnium cells $(K/\kappa = -1.262$ and $-1.017)$ blockades the mode (photon blockade, explained below): the photon number drops to 0.10 and 0.11, against 2.26 for the Gaussian state [dashed contours in Figs.~\ref{fig:6}(d)--\ref{fig:6}(f)], and the ellipse shrinks into a weakly squeezed, non-Gaussian distribution, in line with the higher-order analysis of Ref.~\cite{ref31}. The connection between the $-18.4$ dB of the $M = 3$ SNAIL array and its residual sixth-order term is the following. At the Kerr-free flux $K = 0$, so that the only remaining photon-number-dependent frequency shift is the $K_{6}$ term of Eq.~\eqref{eq:35}, which shifts the $n \to n + 1$ transition by $K_{6}n(n$ $-$ 1)/2. This shift is negligible for the low photon numbers reached at moderate pump strength $(\bar{n} = 0.64$ at $x = 0.75)$ but grows quickly near threshold $(\bar{n} = 2.26$ at $x = 0.905)$. Like all nonlinear coefficients, $K_{6}$ is diluted by the array, as $M^{-4}$, so that it is about 2,000 times larger at $M = 3$ $(K_{6}/2\pi = 33$ kHz, $K_{6}/\kappa = 3.3 \times 10^{-4})$ than at $M = 20$ (0.017 kHz). The $M = 3$ SNAIL curve therefore follows the Gaussian result up to $x \approx 0.75$, departs from it at $x \approx 0.8$ and saturates at $-18.4$ dB for $x \ge 0.88$ [star in Fig.~\ref{fig:6}(a)], whereas at $M = 20$ the same term is 2,000 times weaker and plays no role \cite{ref31,ref41}.

Photon blockade is the fundamental mechanism behind the behavior of the single fluxonium and Blochnium cells \cite{ref68,ref69,ref70,ref71}. In a harmonic oscillator all transitions $n \to n + 1$ have the same frequency, so that a drive that adds one photon can add any number of them. A Kerr term shifts the $n \to n + 1$ transition by $nK$; once $|K|$ exceeds the linewidth $\kappa$, the second transition is detuned from the first by more than its own width, a drive tuned to the first transition can no longer populate the second one, and the mode behaves like a few-level system (an artificial atom) instead of an oscillator. For the parametric pump the relevant processes are pair transitions, 0 $\to$ 2 $\to$ 4 $\to$ \ldots{}, and since the level energies contain $Kn(n$ $-$ 1)/2, the transition 2 $\to$ 4 is detuned from 0 $\to$ 2 by $4K$, i.e. by about $5\kappa$ for the single fluxonium and Blochnium cells $(|K|/\kappa = 1.26$ and 1.02). The pump therefore creates at most one photon pair, and the cascade of pairs that produces the large Gaussian photon number (2.26) and the deep squeezing is interrupted. Panels (d)--(f) of Fig.~\ref{fig:6} show this directly: the dashed contour is the Gaussian state that the same pump would produce without nonlinearity, $\langle n\rangle = 2.26$; the SNAIL cell, whose residual $K_{6}$ term is small but not negligible at $M = 1$, follows it partially $(\langle n\rangle = 0.47)$, whereas the blockaded fluxonium and Blochnium cells remain close to the vacuum $(\langle n\rangle = 0.10$ and 0.11). Photon blockade is a resource for single-photon sources and the generation of nonclassical light \cite{ref69,ref70}, but it is the opposite of what an amplifier needs, which must respond linearly to many photons.

\subsection{Array dilution and junction-chain self-resonances}

Squeezing and dynamic range both improve with M, but the number of cells is bounded by the self-resonances of the chain, Eq.~\eqref{eq:44}, which must stay above the pump. Fig.~\ref{fig:6}(g) evaluates them for $f_{\mathrm{pA}} = 25$ GHz and $C_{0}/C_{A} = 10^{-3}$, typical of super-inductance chains \cite{ref44}. The SNAIL array uses four junctions per cell; its lowest chain mode lies at 19.47 GHz for M = 20 and remains above $2f_{0} = 14$ GHz up to M = 36. A fluxonium cell already contains 101 junctions: the lowest mode is at 17.53 GHz for M = 1 and drops to 11.03 GHz, below the pump, for M = 2. The Blochnium chain of 2001 junctions resonate at 1.24 GHz even for a single cell, below the signal frequency, so that a lumped Blochnium array amplifier cannot be realized with these chain parameters. Realizable designs are therefore the SNAIL array with M = 20 and the single fluxonium cell; the single Blochnium cell, whose chain mode lies below the signal, is kept below as a best case in which this mode is ignored. For these single cells Fig.~\ref{fig:6}(c) gives only $-4.7$ dB of squeezing and Fig.~\ref{fig:6}(h) compression points of $-150.3$ and $-149.2$ dBm, compared with $-22.2$ dB and $-116.9$ dBm for the SNAIL array. Figure~\ref{fig:6}(h) shows how the dynamic range depends on the dilution. The compression point grows by 6 dB per doubling of $M$ for all three structures (dotted guide line), as predicted for a Kerr-limited compression point, $P_{\mathrm{1dB}} \propto |K|^{-1} \propto M^{2}$ [Eq.~\eqref{eq:46}], and as also found for the SNAIL array, whose compression is limited by higher-order terms that are diluted in the same way. At every $M$ the SNAIL curve lies 6--7 dB above the other two, so that the advantage of the Kerr-free cell does not depend on the array size. The dashed line marks the power of one readout tone, $-123.3$ dBm: only arrays whose $P_{\mathrm{1dB}}$ lies above this line can read even one qubit without compression. The SNAIL array crosses it at $M \approx 10$ and the fluxonium and Blochnium arrays only at $M \approx 20$, where they are not realizable, while their realizable single cells (circles) compress 26--27 dB below one readout tone.

\subsection{Noise figure and readout signal-to-noise ratio}

All three amplifiers are quantum limited at small signal: the input-referred added noise is 0.499 quanta $(T_{N} = 168$ mK), the quantum noise figure is 3.01 dB in phase-preserving \cite{ref7,ref8} and 0.017 dB in phase-sensitive operation \cite{ref7,ref8}, and the conventional (IEEE) noise figure referred to $T_{0} = 290$ K is 0.0025 dB \cite{ref64,ref65} (Table~\ref{tab:2}). The small excess above the Caves bound \cite{ref7,ref8}, 0.5(1 $-$ $1/G) = 0.495$, is caused by the internal loss and is identical for the three structures because they share $Q_{i}$; at small signal the noise figure is therefore not a structural discriminator. In general, the noise of a JPA is set mainly by factors that are external to the nonlinear cell: (i) dissipation in or before the amplifier, i.e. the internal loss of the mode $(Q_{i})$ and the insertion loss of the circulators, cables and connectors between the readout resonator and the JPA, which attenuate the signal before it is amplified and add noise at the temperature of the lossy element; (ii) thermal photons in the input and internal baths, set by the effective temperature of the mixing chamber and by pump-induced heating; (iii) a finite gain, through the term $n_{\mathrm{tail}}/G$ of Eq.~\eqref{eq:39}; and (iv) the operating point, since near compression, when the pump is depleted or the mode is detuned by the Kerr shift, the added noise rises above its small-signal value \cite{ref31,ref33}. The structure enters only through the last factor, i.e. through the dynamic range, which is analyzed below and in Sec.~III H.

\begin{figure*}[tb]
\centering
\includegraphics[width=\textwidth]{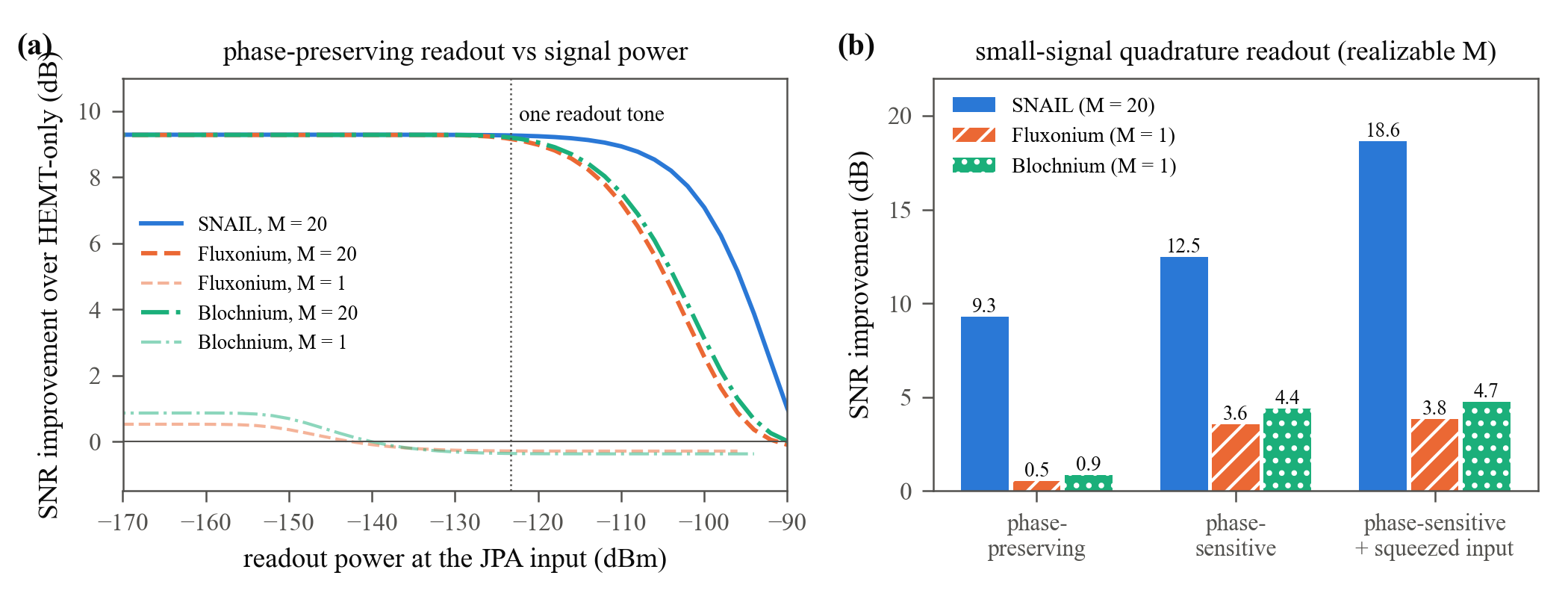}
\caption{Readout performance. (a) SNR improvement over the HEMT-only chain versus the readout power at the JPA input for the M = 20 arrays (solid) and the realizable single-cell fluxonium and Blochnium amplifiers (faded); the dotted line marks one readout tone. (b) Small-signal SNR improvement of the realizable designs (SNAIL M = 20, fluxonium and Blochnium M = 1) for phase-preserving, phase-sensitive and squeezing-enhanced quadrature readout, using the quantum small-signal gain of Eq.~\eqref{eq:D10} and the squeezing of the same operating point.}
\label{fig:7}
\end{figure*}

The SNR improvement follows from Eqs.~\eqref{eq:39} and (40) with the chain parameters $T_{\mathrm{HEMT}} = 2$ K, $\eta_{\mathrm{out}} = 0.7$ and $\eta_{\mathrm{in}} = 0.8$ (Appendix~G). The HEMT adds $n_{H} = k_{B}T_{\mathrm{HEMT}}/\hbar \omega = 5.95$ photons. Without a JPA, the noise referred to the input of the chain is the vacuum half photon plus the noise of the link and of the HEMT divided by the link transmission, $n_{\mathrm{sys}}^{(0)}$ = 1/2 + [(1 $-$ $\eta_{\mathrm{out}})/2 + n_{H}]/\eta_{\mathrm{out}} = 0.5$ + (0.15 + 5.95)/0.7 = 9.22 quanta. With a 20-dB JPA $(G = 100)$, the same link and HEMT noise, $n_{\mathrm{tail}} = 8.72$ quanta, is divided by the gain, $n_{\mathrm{tail}}/G = 0.087$, and the JPA adds its own 0.499 quanta, so that $n_{\mathrm{sys}} = 0.5 + 0.499 + 0.087 = 1.086$ quanta and $\Delta \mathrm{SNR} = 10$ $\log_{10}(9.22/1.086) = 9.29$ dB. In phase-sensitive operation only the measured quadrature counts: its input noise is the vacuum half photon plus 0.002 quanta of excess noise [Eq.~\eqref{eq:C6}, Appendix~C], and the tail noise is divided by the larger quadrature gain $G_{\mathrm{ps}} = 398$ (26 dB), so that $n_{\mathrm{sys}} = 0.502$ + 8.72/398 = 0.524 quanta and $\Delta \mathrm{SNR} = 10$ $\log_{10}(9.22/0.524) = 12.45$ dB (Fig.~\ref{fig:7}). The remaining half photon of vacuum noise can be reduced only by squeezing. In the squeezing-enhanced configuration, which is what ``injecting the squeezed vacuum of a second array'' means, a second JPA, identical to the first, is operated as a squeezer: it is pumped with vacuum at its input and produces the squeezed vacuum analyzed in Sec.~III D, which is sent through a circulator to the input of the readout resonator. The readout tone then reflects from the resonator together with squeezed instead of ordinary vacuum fluctuations, and the first JPA is operated phase-sensitively, with its amplified quadrature aligned with the squeezed quadrature that carries the qubit information \cite{ref28,ref30}. What matters is the delivered squeezing, i.e. the squeezing that actually arrives at the readout resonator, where the qubit information is imprinted on the field. On its way from the squeezer to the resonator the squeezed field passes circulators, cables and connectors with a total transmission $\eta_{\mathrm{in}} = 0.8$, and each of these losses replaces part of it by vacuum [Eq.~\eqref{eq:40}], so that $S_{\mathrm{eff}} = 0.8$ $S_{+}(0) + 0.2$. For the SNAIL squeezer, $S_{+}(0) = -22.2$ dB = 0.0060, this gives $S_{\mathrm{eff}} = 0.205$, i.e. $-6.89$ dB: the 20\% loss caps the delivered squeezing at $-7.0$ dB, whatever the quality of the squeezer. The input noise of the measured quadrature is then reduced from 0.5 to 0.5 $\times$ 0.205 = 0.102 quanta, so that $n_{\mathrm{sys}} = 0.102 + 0.002 + 0.022 = 0.126$ quanta and $\Delta \mathrm{SNR} = 10$ $\log_{10}(9.22/0.126) = 18.64$ dB for a quadrature measurement with the SNAIL array. With the fluxonium and Blochnium arrays the improvement is 18.47 and 18.49 dB: their weaker squeezing $(-17.6$ and $-18.0$ dB) matters little, because $\eta_{\mathrm{in}}$ caps the delivered squeezing at $-6.70$ and $-6.72$ dB. This upper bound applies to measurements in which the information is carried by the squeezed quadrature, such as longitudinal readout; for dispersive readout the benefit depends on the matching of the squeezing angle and the pointer-state separation \cite{ref28,ref29,ref30}.

The readout power that the chain can handle differs strongly between the structures. Fig.~\ref{fig:7}(a) shows the SNR improvement versus the signal power at the JPA input: it stays at its small-signal value of 9.3 dB as long as the JPA is linear and decreases when the JPA compresses. The improvement has dropped by 1 dB at $P_{\max} = -104.5$ dBm for the SNAIL array, but already at $-114.3$ and $-113.3$ dBm for the fluxonium and Blochnium arrays. One readout tone carries $P_{r} = \hbar \omega_{r}\kappa_{r}\bar{n}_{r} = -123.3$ dBm [resonator linewidth $\kappa r/2\pi = 4$ MHz, $\bar{n}r = 4$ photons, Eq.~\eqref{eq:G1}]. If $N_{q}$ qubits are read simultaneously with tones of equal power, the JPA receives the power $N_{q}P_{r}$, and the largest number of tones that keeps the SNR loss below 1 dB is $N_{q} = P_{\max}/P_{r}$ in linear units, i.e. $N_{q} = 10^{(P_{\max}-P_{r})/10}$ with the powers in dBm. For the SNAIL array this gives $10^{(-104.5+123.3)/10} = 10^{1.88} \approx 76$, and for the fluxonium and Blochnium arrays $10^{0.90} \approx 8$ and $10^{1.00} = 10$ \cite{ref10,ref40}. Note that the SNAIL array is already compressed by about 6 dB at 76 tones; its 1-dB compression point corresponds to only 4.4 tones [Fig.~\ref{fig:8}(c)]. The SNR is much less sensitive to compression than the gain, because the 20 dB of small-signal gain are more than is needed to overcome the HEMT noise: the SNR loss reaches 1 dB only when the tail noise $n_{\mathrm{tail}}/G$ has grown from 0.09 to 0.36 quanta. These numbers are a power budget: they assume that the added noise of the JPA is unchanged under compression and neglect the intermodulation between the tones, which is examined in Appendix~J.

For the designs that can actually be built (Sec.~III E), the SNAIL array with $M = 20$ and the single fluxonium and Blochnium cells, the gap between the structures becomes much larger than for the idealized $M = 20$ arrays [faded curves in Fig.~\ref{fig:7}(a), and Fig.~\ref{fig:7}(b)]. At the pump strength that gives 20 dB in the linearized theory, the Kubo linear response of the Kerr master equation (Appendix~D) yields a quantum small-signal gain of 20.00 dB for the SNAIL array but only 0.93 and 1.46 dB for the single fluxonium and Blochnium cells, and these cells add 0.65 and 0.84 quanta of noise instead of 0.50. The reason is that their Kerr shift exceeds the linewidth $(|K|/\kappa = 1.26$ and 1.02), so that the mode is photon-blockaded (Sec.~III D) \cite{ref68,ref70,ref71}. A photon-blockaded mode is a resonator whose nonlinearity is so strong that the presence of one photon, or one photon pair, shifts the next transition out of resonance. It is constructed, as here, by placing a strongly anharmonic element with $|K| > \kappa$ in a resonator. Its benefit lies in quantum optics, where it turns a classical drive into a stream of single photons or into non-Gaussian states \cite{ref69,ref70}; for an amplifier it is detrimental, because the pump cannot build up the cascade of photon pairs that produces parametric gain. These cells also compress at $-150.3$ and $-149.2$ dBm, more than 25 dB below the power of a single readout tone, and deliver only $-4.7$ dB of squeezing; at the power of one readout tone they even degrade the SNR by 0.3--0.4 dB with respect to the HEMT-only chain [faded curves below zero in Fig.~\ref{fig:7}(a)].

Figure~\ref{fig:7}(b) summarizes the small-signal SNR improvement of the realizable designs for three detection schemes; every bar is the ratio, in dB, of the input-referred noise of the HEMT-only chain to that of the chain with the JPA [Eq.~\eqref{eq:40}]. (i) Phase-preserving detection (left group): both quadratures are amplified and the JPA adds at least half a photon; the SNAIL array gives 9.3 dB, the single fluxonium and Blochnium cells only 0.5 and 0.9 dB, because their gain of about 1 dB is far too small to suppress the HEMT noise. (ii) Phase-sensitive detection (middle group): only the quadrature that carries the information is amplified, without added noise; this removes the added half photon and divides the HEMT noise by the larger quadrature gain, which raises the improvement to 12.5 dB for the SNAIL array (+3.2 dB) and to 3.6 and 4.4 dB for the single cells, whose quadrature gain (6.0 and 7.1 dB) is larger than their phase-preserving gain. (iii) Phase-sensitive detection with squeezed input (right group): in addition, the vacuum noise of the measured quadrature is reduced to $S_{\mathrm{eff}}$ by the squeezed vacuum of a second, identical amplifier. For the SNAIL array this adds another 6.2 dB and gives 18.6 dB, because its noise is dominated by the vacuum half photon, which is exactly what squeezing reduces (delivered squeezing $-6.89$ dB). For the single cells it adds only 0.3 dB (3.8 and 4.7 dB), for two reasons: their own squeezing is weak $(-4.7$ dB, delivered $-3.25$ dB), and their noise is dominated by the HEMT, which squeezing cannot reduce. The difference between the middle and the right group therefore shows the effect of the squeezed input: squeezing helps only when the amplifier has already removed all other noise sources, i.e. when the chain is limited by vacuum fluctuations. Only the SNAIL array reaches this regime, and for it squeezing-enhanced readout improves the SNR by 6.2 dB beyond the best phase-sensitive amplification. Every readout figure of merit thus favors the SNAIL array (Sec.~III H).

\subsection{Which structure is suitable for squeezing-enhanced readout?}

Squeezing-enhanced readout addresses the last noise source that remains in a readout chain with a quantum-limited amplifier. Once the JPA gain suppresses the HEMT noise and phase-sensitive amplification removes the added noise, the SNR of a quadrature measurement is limited only by the vacuum fluctuations that accompany the readout signal (Sec.~III F). The number of readout photons, which would otherwise increase the signal, cannot be raised arbitrarily, because strong readout tones induce unwanted qubit transitions \cite{ref1}. The only remaining way to measure faster or with a lower error is then to reduce the vacuum fluctuations in the measured quadrature, i.e. to illuminate the readout resonator with squeezed vacuum \cite{ref28,ref29,ref30}. A design that aims at the fastest possible readout, for which every nanosecond of measurement costs coherence, therefore needs an amplifier that can also serve as a high-quality squeezer, and the question of this section is which of the three structures can do both.

The simulations lead to a clear ranking. In a fully diluted, idealized array the three structures have the same gain and bandwidth and add the same quantum-limited noise, because these are set by the linear response and by the internal loss; the squeezing, which probes the mode near threshold, already differs by 4 dB at $M = 20$. What the structure controls is how far this ideal regime extends. The SNAIL is the only cell with a Kerr-free operating point $(\beta_{L}<1)$; it reaches the loss-limited squeezing from $M = 8$ on, compresses 6--7 dB later than the alternatives, needs a moderate pump with a negligible Stark shift, and fits the chain-mode constraint with M$\sim$20--35 cells. The fluxonium cell offers a comparable 3WM coupling but carries an unavoidable Kerr term and a chain too long to be arrayed. The Blochnium cell combines the drawbacks: its quasi-charge physics, ideal for protected qubits, implies a phase-pinned junction with a 3WM coupling ten times weaker, an 18-dB larger pump, a Stark shift of several linewidths and chain modes below the signal frequency. These conclusions rely on the single-mode, uniform-phase model and on identical internal loss; disorder among cells, pump heating and the participation of a geometric inductance would shift the absolute numbers but not the structural ordering, which follows from Eq.~\eqref{eq:9}, Eq.~\eqref{eq:19} and Eq.~\eqref{eq:27}.

\subsection{Readout-oriented comparison: which option suits a quantum-computing readout circuit?}

\begin{figure*}[tb]
\centering
\includegraphics[width=\textwidth]{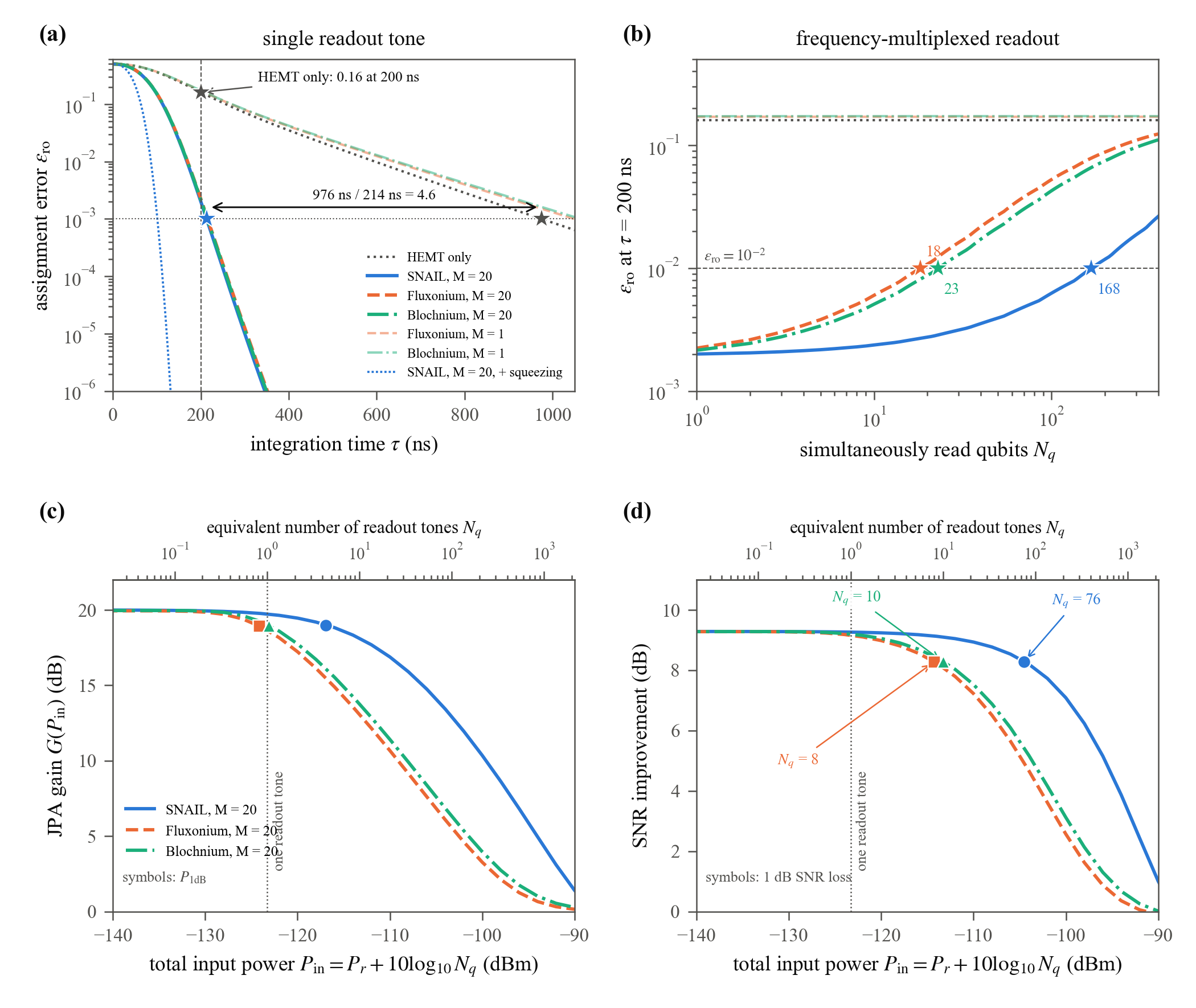}
\caption{Readout-oriented comparison (dispersive readout through the chain of Fig.~\ref{fig:2} with a matched filter, $\kappa_{r}/2\pi = 4$ MHz, $\chi = \kappa_{r}/2$, $\bar{n}_{r} = 4$; Appendix~H). (a) Assignment error versus integration time for one readout tone and phase-preserving detection; the dotted blue line adds phase-sensitive detection and squeezed vacuum from a second SNAIL array, and the dotted gray line is the HEMT-only chain. Stars mark the HEMT-only error at $\tau = 200$ ns (0.16) and the integration times needed for $\varepsilon_{\mathrm{ro}} = 10^{-3}$ without (976 ns) and with (214 ns) the SNAIL array. (b) Assignment error at $\tau = 200$ ns versus the number $N_{q}$ of simultaneously read qubits whose tones share the amplifier (total input power $N_{q}P_{r})$; dotted line: HEMT only; stars: largest $N_{q}$ with $\varepsilon_{\mathrm{ro}} < 10^{-2}$. Faded curves are the single-cell fluxonium and Blochnium amplifiers. (c) Gain and (d) SNR improvement of the $M = 20$ arrays versus the total input power $P_{\mathrm{in}} = P_{r} + 10$ $\log_{10}N_{q}$ (top axes: equivalent number of readout tones); symbols mark $P_{\mathrm{1dB}}$ in (c) and the 1-dB SNR loss in (d).}
\label{fig:8}
\end{figure*}

Sections~III B--III G evaluated the three structures with the figures of merit of an amplifier. For a quantum processor the relevant question is different: which amplifier allows the fastest and most accurate measurement of many qubits at once, without disturbing them? We answer it by simulating the dispersive readout of a superconducting qubit through the chain of Fig.~\ref{fig:2} with each amplifier as the first stage (Appendix~H). It is assumed, as typical of current processors \cite{ref1,ref9,ref72}, that each qubit is read through its own resonator, whose linewidth is a compromise between measurement speed and Purcell-limited qubit decay \cite{ref73}, with the linewidth $\kappa_{r}/2\pi = 4$ MHz, that the dispersive shift is $\chi = \kappa_{r}/2$, which maximizes the distinguishability of the two pointer states because it makes them leave the resonator with opposite phases (Appendix~I), and that the resonator is driven with $\bar{n}_{r} = 4$ photons, so that one readout tone carries $P_{r} = -123.3$ dBm at the JPA input. The integrated homodyne signal is processed with a matched filter, which weights the record with the expected difference of the two pointer responses. The result of one measurement is a single number; for many repetitions these numbers form two Gaussian histograms, one for each qubit state, whose centers are separated by the signal and whose width is set by the noise of the chain (Appendix~I). The assignment error per state, $\varepsilon_{\mathrm{ro}}$, is the probability that a measurement falls on the wrong side of the threshold between the two histograms, ${{\varepsilon}_{\text{ro}}}=0.5\times \text{erfc}\left[ \sqrt{\text{SNR}}/(2\sqrt{2}) \right]$, where SNR is the squared separation of the histograms divided by their variance [Eq.~\eqref{eq:H2}]; the compression of the JPA by the readout tones is included. Five amplifier configurations are compared. The first three are the $M = 20$ arrays of Table~\ref{tab:2}; of these only the SNAIL array satisfies the chain-mode condition of Sec.~III E, and the idealized fluxonium and Blochnium arrays are kept as a reference for what these structures would achieve if their chain modes could be ignored. The last two are the realizable single-cell fluxonium and Blochnium amplifiers of Sec.~III E. The results are summarized in Fig.~\ref{fig:8} and Table~\ref{tab:3}.

Fig.~\ref{fig:8}(a) shows the assignment error versus the integration time $\tau$ for a single readout tone. Without a JPA the HEMT limits the error to 0.16 at $\tau = 200$ ns [gray star in Fig.~\ref{fig:8}(a)], and an error of $10^{-3}$ requires 976 ns (gray star at $10^{-3})$. The SNAIL array reduces the error at 200 ns to $2.0\times 10^{-3}$ and reaches $10^{-3}$ after 214 ns (blue star), i.e. for the same error of $10^{-3}$ the chain with the SNAIL JPA needs 4.6 times less integration time than the HEMT-only chain [976 ns/214 ns = 4.6, double arrow in Fig.~\ref{fig:8}(a)]; phase-sensitive detection and the injection of squeezed vacuum from a second SNAIL array shorten it further to 158 and 102 ns. The idealized $M = 20$ fluxonium and Blochnium arrays perform almost identically at this power $(2.2\times 10^{-3}$ at 200 ns), because one readout tone still lies near their compression point. The single cells, in contrast, are unsuited as readout amplifiers: with 0.9--1.5 dB of quantum gain and 0.65--0.84 added quanta, and driven 26--27 dB beyond their 1-dB compression point by one readout tone, they make the readout slightly worse than the HEMT alone $(\varepsilon_{\mathrm{ro}} = 0.17$ at 200 ns, and 1.05 $\mu s$ for an error of $10^{-3})$. A signal-level description of this measurement, from the response of the readout resonator to the histograms of the integrated signal, and the differences between the structures that are visible on a network analyzer are given in Appendix~I (Figs.~\ref{fig:9} and 10).

The decisive difference appears in frequency-multiplexed readout, Fig.~\ref{fig:8}(b), where $N_{q}$ tones share the amplifier and its input power is $N_{q}P_{r}$ \cite{ref10,ref40}. The error of the SNAIL array at $\tau = 200$ ns stays below $10^{-2}$ for up to 168 simultaneously read qubits [stars in Fig.~\ref{fig:8}(b)], and its SNR improvement drops by less than 1 dB for up to 76 qubits. These numbers are obtained in three steps. First, $N_{q}$ tones of power $P_{r}$ load the JPA with the total input power $P_{\mathrm{in}} = P_{r} + 10$ $\log_{10}N_{q}$ (in dBm), so that $N_{q}$ is equivalent to a power axis [top axes of Figs.~\ref{fig:8}(c) and \ref{fig:8}(d)]. Second, at this power the compressed gain $G(P_{\mathrm{in}})$ of the JPA [Fig.~\ref{fig:8}(c)] fixes the input-referred noise of the chain, Eq.~\eqref{eq:H1}, and hence the SNR improvement [Fig.~\ref{fig:8}(d)] and the assignment error at $\tau = 200$ ns [Fig.~\ref{fig:8}(b)]. Third, the largest $N_{q}$ that keeps the SNR loss below 1 dB, $N_{q} = 10^{(P_{\max}-P_{r})/10}$ with $P_{\max} = -104.5$ dBm, gives 76, and the largest $N_{q}$ that keeps $\varepsilon_{\mathrm{ro}}$ below $10^{-2}$ gives 168. Figure~\ref{fig:8}(c) also shows that the gain itself is compressed by 1 dB much earlier, at 4.4 tones for the SNAIL array and at about one tone for the fluxonium and Blochnium arrays: a readout chain tolerates a compressed JPA as long as the remaining gain still suppresses the HEMT noise (Sec.~III F). The fluxonium and Blochnium arrays, compressed already by 8--10 tones, cross $10^{-2}$ at 18 and 23 qubits, so that a feedline that one SNAIL array can serve would require seven to nine of them. A single SNAIL cell $(M = 1)$ would not be sufficient either: its residual $K_{6}$ limits the quantum gain to 15.2 dB and its compression point, $-142.5$ dBm, lies 19 dB below one readout tone, which shows that both the Kerr-free cell and the array dilution are needed. These capacities are power budgets; the intermodulation between the tones and the bandwidth that the tones require are discussed for the SNAIL array, with and without squeezing, in Appendix~J (Fig.~\ref{fig:11}).

Table~\ref{tab:3} collects, for the five configurations, all quantities that a designer of a readout circuit needs to choose the amplifier; (Fig.~\ref{fig:8} shows the most important of them graphically. Unless stated otherwise the rows refer to one readout tone, $P_{r} = -123.3$ dBm, and they are obtained as follows.) (i) \textit{Junctions and lowest chain mode}: $N_{\mathrm{tot}} = M(N + 1)$ and $f_{1}$ from Eq.~\eqref{eq:44} (Sec.~III E). This row decides whether a design can be built: the SNAIL array (80 junctions, $f_{1} = 19.47$ GHz) and the single fluxonium cell (101 junctions, 17.53 GHz) satisfy $f_{1} > 2f_{0} = 14$ GHz, the other three do not. (ii) \textit{Pump power and Stark shift}: from the harmonic-balance model at 20 dB (Sec.~III B). The pump power sets how much pump must be filtered before it reaches the qubits; the SNAIL needs a moderate $-67.2$ dBm, whose leakage is easily filtered, the Blochnium 18 dB more. (iii) \textit{Stark shift per 1\%} $of$ \textit{pump power}: the change of the resonance frequency when the pump power is multiplied by 1.01 at fixed pump frequency, calculated by repeating the harmonic-balance solution at the new pump power. Since $\Delta_{S} \propto P_{p}$ to leading order, it is about 1\% of the Stark shift: 0.54 MHz $\times$ 0.01 = 5.4 kHz for the SNAIL array, 25 kHz for the fluxonium array and 2.24 MHz, a quarter of the gain bandwidth, for the Blochnium array. It measures the stability of the operating point: in the Blochnium array a 1\% pump drift rotates the amplified and squeezed quadratures by 25 mrad (Sec.~III B, Appendix~I), which would require continuous recalibration in phase-sensitive or squeezing-enhanced operation. (iv) \textit{Flux slope} $\partial f_{0}/\partial \Phi$: from the flux dependence of $c_{2}$ at fixed design (Sec.~III B). It is the price of the Kerr-free SNAIL: $-14.7$ $\mathrm{GHz}/\Phi_{0}$ against $-2.21$ $\mathrm{GHz}/\Phi_{0}$ for the fluxonium array, because $\Phi^{*}$ lies on the steep part of $c_{2}(\Phi_{\mathrm{ext}})$; for a typical flux noise of 10 $\mu \Phi_{0}$ this corresponds to 0.15 MHz, still 60 times smaller than the bandwidth. (v) \textit{Quantum gain} $G_{q}$: the small-signal gain from the Kubo linear response of the master equation, Eq.~\eqref{eq:D10}, at the pump strength that gives 20 dB in the linearized theory. It separates the linear arrays $(\approx$ 20 dB) from the photon-blockaded single cells (0.9 and 1.5 dB). (vi) \textit{Added noise and quantum noise figure}: from the output noise of the master equation, Eqs.~\eqref{eq:37} and (38); the arrays are quantum limited, the single cells add 0.65 and 0.84 quanta. (vii) \textit{Phase-sensitive noise figure}: the input-referred noise of the amplified quadrature relative to vacuum, 0.017 dB for the $M = 20$ arrays and 1.3--1.5 dB for the single cells. (viii) \textit{Squeezing and anti-squeezing}: from the master equation with optimized pump detuning (Sec.~III D). (ix) $\Delta SNR$ $at$ \textit{one tone}: Eq.~\eqref{eq:40} with the compressed gain at $P_{r}$, for phase-preserving (pp), phase-sensitive (ps) and squeezing-enhanced (sq) detection (Sec.~III F). (x) \textit{Assignment error} $at$ \textit{200} $ns$ \textit{and time for} $\varepsilon_{\mathrm{ro}} = 10^{-3}$: from Eq.~\eqref{eq:H2} with the variances of Eq.~\eqref{eq:H1} (Appendix~H). The SNAIL array needs 214, 158 and 102 ns in the three detection modes, the HEMT-only chain 976 ns. (xi) $P_{\mathrm{1dB}}$ \textit{and margin over one tone}: the margin $P_{\mathrm{1dB}} - P_{r}$ is the headroom of the amplifier for a single tone: +6.4 dB for the SNAIL array, $-0.8$ and +0.2 dB for the idealized fluxonium and Blochnium arrays, which are therefore already at their compression point with one tone, and $-26$ to $-27$ dB for the single cells. (xii) \textit{Qubits read with less than 1} $dB$ $SNR$ \textit{loss and with} $\varepsilon_{\mathrm{ro}}(200$ ns) $<$ $10^{-2}$: the power-budget numbers of Secs.~III F and III H, $N_{q} = 10^{(P_{\max}-P_{r})/10}$ and the crossing points of Fig.~\ref{fig:8}(b). (xiii) \textit{Verdict}: only the SNAIL array is both realizable and linear. Taken together, the table shows that the SNAIL array is the only option that combines a moderate pump, a stable operating point, quantum-limited noise and a large power headroom; its only disadvantage, the larger flux sensitivity, is harmless at realistic flux-noise levels. Finally, the SNAIL array needs 80 junctions in total, compared with 2,020 and 40,020 for the fluxonium and Blochnium arrays.

\begin{table*}[tb]
\caption{Readout-oriented comparison of the five configurations (dispersive readout with $\kappa_{r}/2\pi = 4$ MHz, $\chi = \kappa_{r}/2$, $n_{r} = 4$ and a matched filter; chain of Fig.~\ref{fig:2}; one readout tone, $P_{r} = -123.3$ dBm, unless stated otherwise). Gain, added noise and squeezing from the master equation (Appendix~D), $\varepsilon_{\mathrm{ro}}$ = assignment error per state (Appendix~H). The HEMT-only chain gives $\varepsilon_{\mathrm{ro}} = 0.16$ at 200 ns and needs 976 ns for $10^{-3}$. Configurations marked $\dagger$ violate the chain-mode condition of Sec.~III E and are shown for reference; pp = phase preserving, ps = phase sensitive, sq = phase sensitive with squeezed input.}
\label{tab:3}
\squeezetable
\setlength{\tabcolsep}{4pt}
\centering
\resizebox{\ifdim\width>\linewidth \linewidth\else \width\fi}{!}{%
\begin{tabular}{lccccc}
\hline\hline
\textbf{Quantity} & \textbf{SNAIL,} $M = 20$ & \textbf{Fluxonium,} $M = 20\dagger$ & \textbf{Blochnium,} $M = 20\dagger$ & \textbf{Fluxonium,} $M = 1$ & \textbf{Blochnium,} $M = 1\dagger$ \\ \hline
Junctions $N_{\mathrm{tot}}$ / lowest chain mode (GHz) & 80 / 19.47 & 2,020 / 1.23 & 40,020 / 0.06 & 101 / 17.53 & 2,001 / 1.24 \\
Pump power (dBm) / Stark shift (MHz) & $-67.2$ / 0.54 & $-68.3$ / $-2.47$ & $-49.1$ / $-238$ & $-94.6$ / $-2.48$ & $-75.3$ / $-238$ \\
Stark shift per 1\% pump power (MHz) & 0.005 & 0.025 & 2.24 & 0.025 & 2.24 \\
Flux slope $\partial f_{0}/\partial \Phi$ $(\mathrm{GHz}/\Phi_{0})$ & $-14.7$ & $-2.21$ & $-0.018$ & $-2.21$ & $-0.018$ \\
Quantum gain $G_{q}$ (dB) & 20.00 & 19.94 & 19.96 & 0.93 & 1.46 \\
$n_{\mathrm{add}}$ (quanta) / $\mathrm{NF}_{Q}$ (dB) & 0.499 / 3.01 & 0.500 / 3.01 & 0.499 / 3.01 & 0.646 / 3.60 & 0.838 / 4.28 \\
Phase-sensitive noise figure (dB) & 0.017 & 0.018 & 0.017 & 1.26 & 1.50 \\
Squeezing / anti-squeezing (dB) & $-22.2$ / +26.0 & $-17.6$ / +20.5 & $-18.0$ / +20.8 & $-4.7$ / +6.8 & $-4.7$ / +6.9 \\
$\Delta \mathrm{SNR}$ at one tone, pp / ps / sq (dB) & 9.27 / 12.44 / 18.59 & 9.16 / 12.39 / 18.22 & 9.20 / 12.41 / 18.31 & $-0.28$ / 0.21 / 0.34 & $-0.36$ / 0.34 / 0.48 \\
$\varepsilon_{\mathrm{ro}}$ at $\tau = 200$ ns, pp & $2.0\times 10^{-3}$ & $2.2\times 10^{-3}$ & $2.2\times 10^{-3}$ & 0.17 & 0.17 \\
$\tau$ for $\varepsilon_{\mathrm{ro}} = 10^{-3}$, pp / ps / sq (ns) & 214 / 158 / 102 & 216 / 160 / 104 & 215 / 159 / 103 & 1050 / 948 / 923 & 1064 / 920 / 895 \\
$P_{\mathrm{1dB}}$ (dBm) / margin over one tone (dB) & $-116.9$ / +6.4 & $-124.1$ / $-0.8$ & $-123.1$ / +0.2 & $-150.3$ / $-26.9$ & $-149.2$ / $-25.8$ \\
Qubits read with $<$ 1 dB SNR loss & 76 & 8 & 10 & 0 & 0 \\
Qubits read with $\varepsilon_{\mathrm{ro}}(200$ ns) $<$ $10^{-2}$ & 168 & 18 & 23 & 0 & 0 \\
Verdict for readout & recommended & not realizable & not realizable & photon-blockaded & blockaded, not realizable \\
\hline\hline
\end{tabular}}
\end{table*}

From the point of view of a quantum-computing readout circuit the answer is therefore unambiguous. The Kerr-free SNAIL array is the only option that simultaneously (i) amplifies near the quantum limit with 20 dB of gain, (ii) keeps a margin of 6.4 dB between its compression point and one readout tone and serves about 76 multiplexed qubits, (iii) delivers loss-limited squeezing for squeezing-enhanced readout, (iv) is stable against pump drifts and (v) can actually be built as a lumped array. The fluxonium array would be the second choice: its 3WM coupling is comparable and its Stark shift moderate, but it has a 7 dB lower dynamic range, 4 dB less squeezing and chain modes below the pump. It would become competitive only if its super-inductance were replaced by a compact element with a high self-resonance, such as granular aluminum or a nanowire \cite{ref74,ref75}, and even then, its Kerr term would remain. The Blochnium is unsuited to amplification: its phase-pinned junction implies a weak 3WM coupling, a strong pump, a large Stark shift and chain modes below the signal. The natural place of the fluxonium and the Blochnium in a quantum processor is therefore that of the protected qubits being read, not that of the amplifier that reads them.

\section{Conclusions}

We compared the SNAIL, the fluxonium and the Blochnium as nonlinear cells of a Josephson-array parametric amplifier by treating them as three regimes of one loop, a small junction shunted by a chain of $N$ junctions. The screening ratio $\beta_{L} = \alpha N$ is the key structural parameter: a Kerr-free three-wave-mixing point exists only for $\beta_{L}<1$, which the SNAIL satisfies and the fluxonium and Blochnium, by definition, do not. Identical 7 GHz arrays of 20 cells all reach 20 dB of gain over 9.60 MHz with 0.499 added quanta and a quantum noise figure of 3.01 dB (phase-preserving) or 0.017 dB (phase-sensitive); only the SNAIL array, however, reaches the loss-limited squeezing of $-22.2$ dB, whereas the residual Kerr term limits the fluxonium and Blochnium arrays to $-17.6$ and $-18.0$ dB. The structure governs robustness. The SNAIL array compresses at $-116.9$ dBm, 6--7 dB above the other two, and tolerates about 76 instead of 8 simultaneous readout tones; the Blochnium needs 18 dB more pump and shifts by more than two linewidths; at small dilution $(M \le 5)$ the Kerr term removes 11--18 dB of squeezing from the fluxonium and Blochnium arrays, whereas the SNAIL array reaches the loss limit from $M = 8$ on; and the long super-inductance chains resonate below the pump, so only the SNAIL can be arrayed. In a readout-oriented comparison the SNAIL array reaches an assignment error of $10^{-3}$ after 214 ns (102 ns with squeezed input), 4.6 times faster than the HEMT-only chain, and keeps the error below $10^{-2}$ for up to 168 multiplexed qubits, against 18--23 for the idealized fluxonium and Blochnium arrays, while the realizable single fluxonium and Blochnium cells are photon-blockaded and do not improve the readout. The Kerr-free SNAIL array is therefore the best structure for a JPA that amplifies near the quantum limit, generates high-quality squeezing and serves as the first stage of a multiplexed readout circuit, while fluxonium and Blochnium remain the elements of choice for protected qubits.

\section*{Data availability}

\section*{Conflicts of interest}

The author declares no conflict of interest.

\section*{AI use disclosure}

Generative AI (Anthropic Claude) was used to assist with writing and editing the Python simulation, analysis and figure-generation code, with drafting and language editing of the manuscript text, and with assembling and formatting the reference list. The physical models, the derivations, the numerical results and the conclusions were defined, verified and approved by the author, who takes full responsibility for the content of this article.

\appendix

\section{Array Hamiltonian, zero-point fluctuation, Kerr coefficient and structure factors}

For M cells in series with node phases $\varphi_{m}$ across cell $m$ and total phase $\varphi$ across the shunt capacitor, the Lagrangian \cite{ref40,ref55} is introduced as:

\begin{equation}
\mathcal{L}=\frac{C}{2}{{\left( \frac{{{\Phi }_{0}}}{2\pi } \right)}^{2}}{{\dot{\varphi }}^{2}}-\sum\limits_{m=1}^{M}{{{E}_{J}}}u({{\varphi }_{m}}),\qquad \sum\limits_{m=1}^{M}{{{\varphi }_{m}}}=\varphi
\label{eq:A1}
\end{equation}

The first term is the electrostatic energy of the shunt capacitor and the second the Josephson energy of the cells. The momentum conjugate to $\varphi$ is $\hbar$ times the number of Cooper pairs on the capacitor, $\hbar\hat{n}=\partial\mathcal{L}/\partial\dot{\varphi}$, and the Legendre transform gives the Hamiltonian \cite{ref40,ref55} as:

\begin{equation}
\hat{H}=\hbar\hat{n}\dot{\varphi}-\mathcal{L}=4E_{C}\hat{n}^{2}+\sum_{m=1}^{M}E_{J}u(\varphi_{m}),\qquad E_{C}=\frac{e^{2}}{2C}
\label{eq:A2}
\end{equation}

If the capacitances of the internal islands are negligible, the internal phases follow the slow mode adiabatically and minimize the potential under the constraint, which for identical cells on the same branch gives the uniform division used in Eq.~\eqref{eq:2} \cite{ref40,ref42}:

\begin{equation}
\frac{\partial }{\partial {{\varphi }_{m}}}\left[ \sum\limits_{m}{u}({{\varphi }_{m}})-\lambda \left( \sum\limits_{m}{{{\varphi }_{m}}}-\varphi  \right) \right]=0\ \Rightarrow \ {u}'({{\varphi }_{m}})=\lambda \ \Rightarrow \ {{\varphi }_{m}}=\frac{\varphi }{M}
\label{eq:A3}
\end{equation}

The internal degrees of freedom form the chain modes of Eq.~\eqref{eq:44}, which are treated in Sec.~III E. With $\varphi_{m} = \varphi /M$ the potential becomes $ME_{J}u(\varphi /M)$, Eq.~\eqref{eq:2}, and writing $\varphi = M\varphi_{\min} + \Theta$ and expanding with Eq.~\eqref{eq:3} gives Eq.~\eqref{eq:4}. Its quadratic part, $\hat{H}_{2}=4E_{C}\hat{n}^{2}+E_{J}c_{2}\hat{\Theta}^{2}/2M$, becomes, with $\hat{\Theta}=\varphi_{\mathrm{zpf}}(\hat{a}+\hat{a}^{\dagger})$ and $\hat{n}=-i(\hat{a}-\hat{a}^{\dagger})/2\varphi_{\mathrm{zpf}}$ \cite{ref55,ref60},

\begin{equation}
\hat{H}_{2}=\frac{E_{C}}{\varphi_{\mathrm{zpf}}^{2}}\left(2\hat{a}^{\dagger}\hat{a}+1-\hat{a}^{2}-\hat{a}^{\dagger2}\right)+\frac{E_{J}c_{2}\varphi_{\mathrm{zpf}}^{2}}{2M}\left(2\hat{a}^{\dagger}\hat{a}+1+\hat{a}^{2}+\hat{a}^{\dagger2}\right)
\label{eq:A4}
\end{equation}

The terms $\hat{a}^{2}$ and $\hat{a}^{\dagger2}$ cancel if $E_{C}/\varphi_{\mathrm{zpf}}^{2}=E_{J}c_{2}\varphi_{\mathrm{zpf}}^{2}/2M$, i.e. for $\varphi_{\mathrm{zpf}}^{4}=2E_{C}M/E_{J}c_{2}$; then $\hat{H}_{2}=(4E_{C}/\varphi_{\mathrm{zpf}}^{2})(\hat{a}^{\dagger}\hat{a}+1/2)$, so that $\hbar\omega_{a}=4E_{C}/\varphi_{\mathrm{zpf}}^{2}=\sqrt{8E_{C}E_{J}c_{2}/M}$, which is Eq.~\eqref{eq:5}. In the ground state $\langle\hat{\Theta}^{2}\rangle=\varphi_{\mathrm{zpf}}^{2}$, which identifies $\varphi_{\mathrm{zpf}}$ as the zero-point fluctuation of the array phase. Expressed with circuit quantities \cite{ref55},

\begin{equation}
\varphi_{\mathrm{zpf}}^{2}=\frac{4E_{C}}{\hbar\omega_{a}}=\frac{2e^{2}}{\hbar\omega_{a}C}=\frac{\pi Z_{a}}{R_{Q}},\qquad Z_{a}=\frac{1}{\omega_{a}C},\qquad R_{Q}=\frac{h}{4e^{2}}
\label{eq:A5}
\end{equation}

so that a low-impedance mode has small phase fluctuations. Substituting $\hat{\Theta}=\varphi_{\mathrm{zpf}}(\hat{a}+\hat{a}^{\dagger})$ into the terms $k \ge 3$ of Eq.~\eqref{eq:4} gives the couplings $g_{k}$ of Eq.~\eqref{eq:6}. For the Kerr coefficient, the quartic term is normal ordered \cite{ref40,ref60},

\begin{equation}
\left(\hat{a}+\hat{a}^{\dagger}\right)^{4}=6\hat{a}^{\dagger2}\hat{a}^{2}+12\hat{a}^{\dagger}\hat{a}+3+\left(\hat{a}^{4}+4\hat{a}^{\dagger}\hat{a}^{3}+6\hat{a}^{2}+\mathrm{h.c.}\right)
\label{eq:A6}
\end{equation}

whose number-conserving part gives the first-order shift $6g_{4}(n^{2} + n) + 3g_{4}$ of the Fock state $|n\rangle$. The cubic term has no diagonal matrix elements; it couples $|n\rangle$ to $|n\pm1\rangle$ and $|n\pm3\rangle$, with $\langle n+1|(\hat{a}+\hat{a}^{\dagger})^{3}|n\rangle=3(n+1)^{3/2}$ and $\langle n+3|(\hat{a}+\hat{a}^{\dagger})^{3}|n\rangle=\sqrt{(n+1)(n+2)(n+3)}$, and second-order perturbation theory gives \cite{ref40,ref41}:

\begin{equation}
E_{n}^{(2)}=\sum_{m\neq n}\frac{|\langle m|g_{3}(\hat{a}+\hat{a}^{\dagger})^{3}|n\rangle|^{2}}{\hbar\omega_{a}(n-m)}=\frac{g_{3}^{2}}{\hbar\omega_{a}}\left[\frac{n(n-1)(n-2)-(n+1)(n+2)(n+3)}{3}+9n^{3}-9(n+1)^{3}\right]
\label{eq:A7}
\end{equation}

The bracket in Eq.~\eqref{eq:A7} equals $-(30n^{2} + 30n + 11)$. Adding the harmonic and first-order energies gives the level energies \cite{ref40,ref41}

\begin{equation}
{{E}_{n}}\simeq \hbar {{\omega }_{a}}n+6{{g}_{4}}\left( {{n}^{2}}+n \right)-\frac{g_{3}^{2}}{\hbar {{\omega }_{a}}}\left( 30{{n}^{2}}+30n+11 \right)
\label{eq:A8}
\end{equation}

where $E_{n}$ is the energy of the \textit{n}-photon state up to a constant. Its first and second differences give the renormalized frequency and the Kerr coefficient of Eq.~\eqref{eq:8} \cite{ref40,ref41}:

\begin{equation}
\hbar\omega_{a}'=E_{1}-E_{0}=\hbar\omega_{a}+12g_{4}-\frac{60g_{3}^{2}}{\hbar\omega_{a}},\qquad K=E_{2}-2E_{1}+E_{0}=12g_{4}-\frac{60g_{3}^{2}}{\hbar\omega_{a}}
\label{eq:A9}
\end{equation}

The cubic contribution follows from the second difference of $30n^{2} + 30n + 11$, which is 60, and the quartic one from that of $6(n^{2} + n)$, which is 12. To obtain the structure factors of Eq.~\eqref{eq:9}, Eq.~\eqref{eq:5} is used in the form $E_{J}c_{2}\varphi_{\mathrm{zpf}}^{2}=M\hbar\omega_{a}/2$ together with $\varphi_{\mathrm{zpf}}=2\sqrt{E_{C}/\hbar\omega_{a}}$, so that the couplings of Eq.~\eqref{eq:6} become \cite{ref40}

\begin{equation}
g_{3}=\frac{E_{J}c_{2}\varphi_{\mathrm{zpf}}^{2}}{M}\,\frac{c_{3}\varphi_{\mathrm{zpf}}}{6c_{2}M}=\frac{c_{3}}{6c_{2}}\frac{\sqrt{E_{C}\hbar\omega_{a}}}{M},\qquad g_{4}=\frac{E_{J}c_{2}\varphi_{\mathrm{zpf}}^{2}}{M}\,\frac{c_{4}\varphi_{\mathrm{zpf}}^{2}}{24c_{2}M^{2}}=\frac{c_{4}}{12c_{2}}\frac{E_{C}}{M^{2}}
\label{eq:A10}
\end{equation}

Inserting them into Eq.~\eqref{eq:A9} gives $K=(c_{4}/c_{2}-5c_{3}^{2}/3c_{2}^{2})E_{C}/M^{2}$, i.e. Eq.~\eqref{eq:9}. The cubic and quartic parts scale with the same power $M^{-2}$, so that their ratio, and hence the existence of a Kerr-free point, is a property of the cell alone.

In the simulations K and the sixth-order coefficient $K_{6}$ are taken from the exact spectrum of Eq.~\eqref{eq:2} \cite{ref40,ref41}:

\begin{equation}
K={{E}_{2}}-2{{E}_{1}}+{{E}_{0}},\qquad {{K}_{6}}={{E}_{3}}-3{{E}_{2}}+3{{E}_{1}}-{{E}_{0}}
\label{eq:A11}
\end{equation}

For the SNAIL arrays the flux is tuned to the root of the exact $K$, which differs from the perturbative $\Phi^{*}$ by less than $10^{-3}\Phi_{0}$ for $M>3$.

\section{Equilibrium, single-well condition and Kerr-free condition}

For the generic cell, Eq.~\eqref{eq:1}, the derivatives of $u$ are, with $\theta (\varphi) = (\varphi - \varphi_{\mathrm{ext}})/N$ \cite{ref17,ref40}:

\begin{equation}
u^{\prime}=\alpha\sin\varphi+\sin\theta,\quad u^{\prime\prime}=\alpha\cos\varphi+\frac{\cos\theta}{N},\quad u^{\prime\prime\prime}=-\alpha\sin\varphi-\frac{\sin\theta}{N^{2}},\quad u^{\prime\prime\prime\prime}=-\alpha\cos\varphi-\frac{\cos\theta}{N^{3}}
\label{eq:B1}
\end{equation}

since every derivative of the chain term $-N \cos \theta$ brings a factor $1/N$. Setting $u' = 0$ gives Eq.~\eqref{eq:12}, and evaluating the higher derivatives at $\varphi_{\min}$ gives Eq.~\eqref{eq:13}. The equilibrium phase is a single-valued function of the flux when $u'' > 0$ on the whole branch. In the large-\textit{N} limit, $|\theta |$ $\le$ arcsin $\alpha \ll 1$, so that $\sin \theta \approx \theta = -\alpha \sin \varphi_{\min}$ and $\cos \theta \approx 1$, and the equilibrium condition becomes $\varphi_{\mathrm{ext}} = \varphi_{\min} + \beta_{L} \sin \varphi_{\min}$ \cite{ref36,ref56}. Its derivative are introduced as:

\begin{equation}
\frac{d\varphi_{\mathrm{ext}}}{d\varphi_{\min}}=1+\beta_{L}\cos\varphi_{\min}=Nc_{2}
\label{eq:B2}
\end{equation}

is positive for every $\varphi_{\min}$ if and only if $\beta_{L} < 1$. For $\beta_{L} > 1$ the relation folds back, several minima coexist at the same flux and the potential has multiple wells, as in an rf SQUID with screening parameter $\beta_{L}$ \cite{ref56}. The coefficients of Eq.~\eqref{eq:18} follow from Eq.~\eqref{eq:B1} with $\cos \theta \approx 1$ and with the chain contributions $\sin \theta /N^{2}$ and $1/N^{3}$ neglected. Inserting the large-N coefficients of Eq.~\eqref{eq:18} into Eq.~\eqref{eq:14} \cite{ref41} and dividing by $\alpha^{2}$ gives:

\begin{equation}
-x\left( x+\frac{1}{{{\beta }_{L}}} \right)=\frac{5}{3}\left( 1-{{x}^{2}} \right),\qquad x=\cos {{\varphi }_{\min }}
\label{eq:B3}
\end{equation}

which is equivalent to Eq.~\eqref{eq:19}. The physically admissible root must satisfy $-1<=x<=1$ and lie on a stable branch, $c_{2}>0$, i.e. $x>-1/\beta_{L}$. The root equals -1 exactly at $\beta_{L}$ =1 and decreases below $-1$ for $\beta_{L}>1$, so a Kerr-free point requires $\beta_{L}$ $<=1$; $\mathrm{for}\beta_{L}$ $<1$ the stability condition is automatically met. Finite $N$ adds the chain nonlinearity, which shifts the boundary slightly [Fig.~\ref{fig:4}(d)]. For the SNAIL with N = 3, Fig.~\ref{fig:3}(a) shows the Kerr-free flux, $c_{2}$ and $|{{\tilde{g}}_{3}}|$ versus $\alpha$ \cite{ref40,ref41}: a Kerr-free point exists for $\alpha =>0.04$, moves from about $0.40\Phi_{0}$ to $0.5\Phi_{0}$ as $\alpha 1/3$, and the choice $\alpha =>0.15$ balances a sizeable
\begin{equation*}
|{{\tilde{g}}_{3}}|
\end{equation*}
against a large $c_{2}$ and a moderate flux slope.

For the Blochnium, $\beta_{L} \gg 1$, the same large-\textit{N} coefficients give the structure factors \cite{ref36,ref38}

\begin{equation}
\tilde{g}_{3}=\frac{c_{3}}{6c_{2}}=-\frac{\beta_{L}\sin\varphi_{\min}}{6(1+\beta_{L}\cos\varphi_{\min})}\approx-\frac{\tan\varphi_{\min}}{6},\qquad\tilde{K}=-\frac{\beta_{L}\cos\varphi_{\min}}{1+\beta_{L}\cos\varphi_{\min}}-60\tilde{g}_{3}^{2}\approx-1
\label{eq:B4}
\end{equation}

On the ground-state branch, $\varphi_{\mathrm{ext}} \le \pi$ and $\varphi_{\mathrm{ext}} = \varphi_{\min} + \beta_{L} \sin \varphi_{\min}$ $\approx$ (1 + $\beta_{L})\varphi_{\min}$ limit the equilibrium phase to $|\varphi_{\min}| \lesssim \pi /(1 + \beta_{L}) = 0.054$ rad for $\beta_{L} = 56.7$, which gives Eq.~\eqref{eq:22} and $|\tilde{g}_{3}| \le 0.009$. At $0.45\Phi_{0}$ the exact values are $\tilde{g}_{3}=-0.0080$ and $\tilde{K}=-0.987$ (Table~\ref{tab:1}).

\section{Input--output theory and noise}

Written out, the Langevin equation, Eq.~\eqref{eq:28}, with the Hamiltonian of Eq.~\eqref{eq:25} at K = 0 reads \cite{ref8,ref48} as:

\begin{equation}
\frac{d\hat{a}}{dt}=-\left( i\Delta +\frac{\kappa }{2} \right)\hat{a}-i\varepsilon {{\hat{a}}^{\dagger }}+\sqrt{{{\kappa }_{\text{ext}}}}{{\hat{a}}_{\text{in}}}+\sqrt{{{\kappa }_{\text{int}}}}{{\hat{b}}_{\text{in}}}
\label{eq:C1}
\end{equation}

In the frequency domain the output couples the signal at $+\omega$ and the idler at $-\omega$ of both ports \cite{ref7,ref8}:

\begin{equation}
{{\hat{a}}_{\text{out}}}[\omega ]={{S}_{11}}{{\hat{a}}_{\text{in}}}[\omega ]+{{S}_{12}}\hat{a}_{\text{in}}^{\dagger }[-\omega ]+{{T}_{11}}{{\hat{b}}_{\text{in}}}[\omega ]+{{T}_{12}}\hat{b}_{\text{in}}^{\dagger }[-\omega ]
\label{eq:C2}
\end{equation}

Solving Eq.~\eqref{eq:C1} together with its Hermitian conjugate, as in Sec.~II E but for an arbitrary detuning $\Delta$, gives the signal and idler coefficients \cite{ref8,ref48} as:

\begin{equation}
S_{11}(\omega)=1-\frac{\kappa_{\mathrm{ext}}\left[\kappa/2-i(\omega+\Delta)\right]}{\left(\kappa/2-i\omega\right)^{2}+\Delta^{2}-\varepsilon^{2}},\qquad S_{12}(\omega)=\frac{i\varepsilon\kappa_{\mathrm{ext}}}{\left(\kappa/2-i\omega\right)^{2}+\Delta^{2}-\varepsilon^{2}}
\label{eq:C3}
\end{equation}

and the internal-port coefficients $T_{11}$ and $T_{12}$ follow from $S_{11} - 1$ and $S_{12}$ by replacing $\kappa_{\mathrm{ext}}$ with $(\kappa_{\mathrm{ext}}\kappa_{\mathrm{int}})^{1/2}$. For $\Delta = 0$ they reduce to Eq.~\eqref{eq:29} of the main text and at $\omega = 0$ to Eq.~\eqref{eq:E5}. The common denominator vanishes at $\varepsilon^{2} = \kappa^{2}/4 + \Delta^{2} - \omega^{2}$, which identifies the parametric threshold $\varepsilon = \kappa /2$ $(x = 1)$ at $\Delta = \omega = 0$. At $\omega = 0$ and $\Delta = 0$, $S_{11} = -(\kappa_{\mathrm{ext}}\kappa /2 - \kappa^{2}/4 + \varepsilon^{2})/(\kappa^{2}/4 - \varepsilon^{2})$ and $|S_{12}|^{2} = |S_{11}|^{2} - 1$ for $\eta = 1$, which gives the gains of Eq.~\eqref{eq:30}. From Eqs.~\eqref{eq:C2} and (C3) the input-referred added noise of phase-preserving operation follows in three steps \cite{ref7,ref8}. (i) Because the four inputs of Eq.~\eqref{eq:C2} are independent, the symmetrized output noise, $0.5\langle \{\Delta{{\hat{a}}_{\text{out}}},\Delta \hat{a}_{\text{out}}^{\dagger}\}\rangle$ in quanta per unit bandwidth, is the sum of their noises weighted with the squared moduli of their coefficients, and an input mode with the thermal occupation $\bar{n}$ contributes $\bar{n} + \tfrac{1}{2}$: $N_{\mathrm{out}} = (|S_{11}|^{2} + |S_{12}|^{2})(\bar{n}_{e} + \tfrac{1}{2}) + (|T_{11}|^{2} + |T_{12}|^{2})(\bar{n}_{i} + \tfrac{1}{2})$. (ii) Dividing by the signal power gain $G = |S_{11}|^{2}$ refers this noise to the input. (iii) Subtracting the noise $\bar{n}_{e} + \tfrac{1}{2}$ that the input field carries itself leaves the noise added by the amplifier \cite{ref7,ref8}:

\begin{equation}
{{n}_{\text{add}}}=\frac{\left( |{{S}_{11}}{{|}^{2}}+|{{S}_{12}}{{|}^{2}} \right)\left( {{{\bar{n}}}_{e}}+\frac{1}{2} \right)+\left( |{{T}_{11}}{{|}^{2}}+|{{T}_{12}}{{|}^{2}} \right)\left( {{{\bar{n}}}_{i}}+\frac{1}{2} \right)}{|{{S}_{11}}{{|}^{2}}}-\left( {{{\bar{n}}}_{e}}+\frac{1}{2} \right)
\label{eq:C4}
\end{equation}

For $\eta = 1$ and $\bar{n}_{e} = 0$ the coefficients of Eq.~\eqref{eq:C3} satisfy $|S_{11}|^{2} - |S_{12}|^{2} = 1$ at every $\omega$, so that Eq.~\eqref{eq:C4} becomes $n_{\mathrm{add}} = (2G - 1)/2G$ $-$ 1/2 = (1 $-$ $1/G)/2$: the amplifier reaches the Caves bound of Eq.~\eqref{eq:37} with equality, 0.495 at $G = 100$ \cite{ref7,ref8}. The internal port adds $(|T_{11}|^{2} + |T_{12}|^{2})(\bar{n}_{i} + \tfrac{1}{2})/G$, which raises $n_{\mathrm{add}}$ to 0.499 for the design of Table~\ref{tab:2} $(\eta = 0.9965)$. For phase-sensitive operation at $\omega = 0$ the output quadrature ${{\hat{X}}_{\theta}}$ is a combination ${{s}_{j}}={{e}^{-i\theta}}{{S}_{1j}}+{{e}^{i\theta}}{{S}_{2j}}$ of the input operators (and $t_{j}$ of the internal port), and its symmetrized spectrum, vacuum = 1, is \cite{ref8,ref49}

\begin{equation}
{{S}_{\theta }}(\omega )=\frac{1}{2}\left[ \left( |{{s}_{1}}{{|}^{2}}+|{{s}_{2}}{{|}^{2}} \right)\left( 2{{{\bar{n}}}_{e}}+1 \right)+\left( |{{t}_{1}}{{|}^{2}}+|{{t}_{2}}{{|}^{2}} \right)\left( 2{{{\bar{n}}}_{i}}+1 \right) \right]
\label{eq:C5}
\end{equation}

The quadrature gain is ${{G}_{\text{ps}}}={{(|{{s}_{1}}|+|{{s}_{2}}|)}^{2}}/4$ for the optimal $\theta$, and the phase-sensitive noise figure of Table~\ref{tab:2} is $10{{\log}_{10}}({{S}_{\theta}}/{{G}_{\text{ps}}})$. The linearized coefficients $\Delta$ and $\varepsilon$ used in these expressions are extracted from the pumped harmonic-balance solution, including the response of all slaved harmonics. The input-referred added noise of phase-sensitive operation follows in the same way. The amplified quadrature carries the signal with the power gain $G_{\mathrm{ps}}$, so that its output noise $S_{\theta}(0)$, referred to the input, is $S_{\theta}(0)/G_{\mathrm{ps}}$; subtracting the input noise of the quadrature, $2\bar{n}_{e} + 1$ in vacuum units, and dividing by 2 to express the result in quanta gives \cite{ref7,ref8,ref49}:

\begin{equation}
n_{\mathrm{add}}^{(\mathrm{ps})}=\frac{1}{2}\left[\frac{S_{\theta}(0)}{G_{\mathrm{ps}}}-\left(2\bar{n}_{e}+1\right)\right]=\frac{2\eta(1-\eta)}{(2\eta-1+x)^{2}}\qquad\left(\bar{n}_{e}=\bar{n}_{i}=0\right)
\label{eq:C6}
\end{equation}

where the second form follows from Eq.~\eqref{eq:32} for the amplified quadrature $\hat{X}_{-}$, whose transmission and internal-port factors have the magnitudes $(2\eta - 1 + x)/(1 - x)$ and $2[\eta (1 - \eta)]^{1/2}/(1 - x)$. For $\eta = 1$ a phase-sensitive amplifier adds no noise, as Caves' theorem allows \cite{ref7}; for the design of Table~\ref{tab:2} $(\eta = 0.9965$, $x = 0.905)$, $n_{\mathrm{add}}^{(\mathrm{ps})} = 1.9 \times 10^{-3}$ quanta, which gives the phase-sensitive noise figure 10 $\log_{10}(1$ + 2nadd(ps)) = 0.017 dB of Table~\ref{tab:2} and the 0.002 quanta of excess noise used in Sec.~III F.

\section{Master-equation squeezing and quantum regression}

\subsection{Quadratic Hamiltonian: squeezing spectra derived from Eq.~\eqref{eq:35}}

The master equation, Eq.~\eqref{eq:35}, determines the output squeezing completely. We first evaluate it analytically for the quadratic Hamiltonian $(K = K_{6} = 0$, $\Delta = 0$, zero temperature), which yields Eq.~\eqref{eq:34}, and then numerically for the full Hamiltonian. For any operator $O$, Eq.~\eqref{eq:35} gives the equation of motion of its expectation value \cite{ref51,ref60}:

\begin{equation}
\frac{d\langle\hat{O}\rangle}{dt}=\frac{i}{\hbar}\left\langle\left[\hat{H},\hat{O}\right]\right\rangle+\kappa\left\langle\hat{a}^{\dagger}\hat{O}\hat{a}-\frac{1}{2}\left[\hat{a}^{\dagger}\hat{a},\hat{O}\right]_{+}\right\rangle
\label{eq:D1}
\end{equation}

where [ , $]_{+}$ is the anticommutator. With $\hat{H}/\hbar=(\varepsilon/2)(\hat{a}^{\dagger2}+\hat{a}^{2})$ and the commutators $[\hat{a}^{\dagger}\hat{a},\hat{a}^{2}]=-2\hat{a}^{2}$ and $[\hat{a}^{\dagger2},\hat{a}^{2}]=-(4\hat{a}^{\dagger}\hat{a}+2)$, the photon number and the anomalous moment $\langle\hat{a}^{2}\rangle$ obey a closed set of equations \cite{ref49,ref60}, while $\langle\hat{a}\rangle$ decays to zero:

\begin{equation}
\frac{d\langle\hat{a}^{\dagger}\hat{a}\rangle}{dt}=-\kappa\langle\hat{a}^{\dagger}\hat{a}\rangle+i\varepsilon\left(\langle\hat{a}^{2}\rangle-\langle\hat{a}^{\dagger2}\rangle\right),\qquad\frac{d\langle\hat{a}^{2}\rangle}{dt}=-\kappa\langle\hat{a}^{2}\rangle-i\varepsilon\left(2\langle\hat{a}^{\dagger}\hat{a}\rangle+1\right)
\label{eq:D2}
\end{equation}

Their stationary solution gives the intracavity photon number and the anomalous moment \cite{ref49}

\begin{equation}
\langle\hat{a}^{2}\rangle=-\frac{i\varepsilon}{\kappa}\left(2\bar{n}+1\right),\qquad\bar{n}=\langle\hat{a}^{\dagger}\hat{a}\rangle=\frac{2\varepsilon^{2}}{\kappa^{2}-4\varepsilon^{2}}=\frac{x^{2}}{2\left(1-x^{2}\right)}
\label{eq:D3}
\end{equation}

i.e. $\bar{n} = 2.26$ at $x = 0.905$, diverging at the threshold $x = 1$. The normally ordered variances of the quadratures $\hat{X}_{\pm}=\hat{a}e^{\mp i\pi/4}+\hat{a}^{\dagger}e^{\pm i\pi/4}$ follow by expanding the square, bringing each product into normal order and inserting Eq.~\eqref{eq:D3} \cite{ref49,ref60}:
\begin{equation}
\langle:\hat{X}_{\pm}^{2}:\rangle=e^{\mp i\pi/2}\langle\hat{a}^{2}\rangle+e^{\pm i\pi/2}\langle\hat{a}^{\dagger2}\rangle+2\langle\hat{a}^{\dagger}\hat{a}\rangle=2\bar{n}\mp\frac{2\varepsilon}{\kappa}\left(2\bar{n}+1\right)=\frac{x^{2}\mp x}{1-x^{2}}=\mp\frac{x}{1\pm x}
\label{eq:D4}
\end{equation}

The vacuum adds 1 to the symmetrically ordered variance, $\langle\hat{X}_{\pm}^{2}\rangle=1+\langle:\hat{X}_{\pm}^{2}:\rangle$, so that the intracavity field is squeezed by at most a factor 1/2 $(-3$ dB), $1+\langle:\hat{X}_{+}^{2}:\rangle=1/(1+x)$. The 1 is the commutator $[\hat{a}$, $\hat{a}^{\dagger}] = 1$ \cite{ref49,ref60}. Expanding the square of $\hat{X}_{\pm} = \hat{a}e^{\mp i\pi /4} + \hat{a}^{\dagger}e^{\pm i\pi /4}$ gives $\hat{X}_{\pm}^{2} = e^{\mp i\pi /2}\hat{a}^{2} + e^{\pm i\pi /2}\hat{a}^{\dagger 2} + \hat{a}\hat{a}^{\dagger} + \hat{a}^{\dagger}\hat{a}$; normal ordering, which places every $\hat{a}^{\dagger}$ to the left of every $\hat{a}$, writes $\hat{a}\hat{a}^{\dagger}$ as $\hat{a}^{\dagger}\hat{a}$, and $\hat{a}\hat{a}^{\dagger} = \hat{a}^{\dagger}\hat{a} + 1$ restores the difference, $\hat{X}_{\pm}^{2} = :\hat{X}_{\pm}^{2}$: + 1. Because $\hat{a}|0\rangle = 0$, every normally ordered moment vanishes in the vacuum, so that the vacuum variance of each quadrature is exactly 1: it is the zero-point fluctuation of the mode and the reference level (0 dB) of all squeezing spectra of this work [Eq.~\eqref{eq:34} and Eq.~\eqref{eq:C5}]. The same 1 is the minimum allowed by the uncertainty relation: $[\hat{X}_{+}$, $\hat{X}_{-}] = -2i$ gives $\langle \hat{X}_{+}^{2}\rangle \langle \hat{X}_{-}^{2}\rangle \ge 1$ \cite{ref60}, and the intracavity state of Eq.~\eqref{eq:D4} satisfies it with $\langle \hat{X}_{+}^{2}\rangle \langle \hat{X}_{-}^{2}\rangle$ = 1/(1 $-$ $x^{2})$. The normally ordered variance of Eq.~\eqref{eq:D4} therefore measures the fluctuations relative to the vacuum, negative for the squeezed quadrature; because it cannot fall below $-1/2$ $(x \to 1)$, the intracavity squeezing is limited to $-3$ dB \cite{ref49}. The output squeezing is much stronger because the output spectrum weights the intracavity fluctuations with their correlation time. By the quantum regression theorem the two-time correlation function obeys, for $\tau > 0$, the same equation as the one-time average \cite{ref52,ref53}, $d\langle\hat{X}_{\pm}(\tau)\hat{X}_{\pm}(0)\rangle/d\tau=-(\kappa/2\pm\varepsilon)\langle\hat{X}_{\pm}(\tau)\hat{X}_{\pm}(0)\rangle$, so that the normally ordered correlation decays exponentially from its equal-time value, Eq.~\eqref{eq:D4}, with the same rate for $\tau < 0$ by stationarity \cite{ref48,ref49}. Inserting this exponential into Eq.~\eqref{eq:36} and using $\int e^{i\omega \tau}e^{-\gamma |\tau |}d\tau = 2\gamma /(\gamma^{2} + \omega^{2})$ gives \cite{ref48,ref49}:

\begin{equation}
S_{\pm}(\omega)=1+\kappa_{\mathrm{ext}}\left(\mp\frac{x}{1\pm x}\right)\int_{-\infty}^{\infty}d\tau\,e^{i\omega\tau}e^{-\gamma_{\pm}|\tau|}=1\mp\frac{\kappa_{\mathrm{ext}}x}{1\pm x}\,\frac{2\gamma_{\pm}}{\gamma_{\pm}^{2}+\omega^{2}},\qquad\gamma_{\pm}=\frac{\kappa}{2}\pm\varepsilon=\frac{\kappa}{2}(1\pm x)
\label{eq:D5}
\end{equation}

Since $2\gamma_{\pm}x/(1 \pm x) = \kappa x = 2\varepsilon$, the numerator equals $2\kappa_{\mathrm{ext}}\varepsilon$, which is the first form of Eq.~\eqref{eq:D6}; dividing numerator and denominator by $\kappa^{2}/4$ gives the second \cite{ref48,ref49}:

\begin{equation}
\langle:\hat{X}_{\pm}(\tau)\hat{X}_{\pm}(0):\rangle=\mp\frac{x}{1\pm x}e^{-(\kappa/2\pm\varepsilon)|\tau|}\quad\Rightarrow\quad S_{\pm}(\omega)=1\mp\frac{2\kappa_{\mathrm{ext}}\varepsilon}{\left(\kappa/2\pm\varepsilon\right)^{2}+\omega^{2}}=1\mp\frac{4\eta x}{(1\pm x)^{2}+(2\omega/\kappa)^{2}}
\label{eq:D6}
\end{equation}

which is Eq.~\eqref{eq:34}. Thus Eq.~\eqref{eq:34} is the exact output spectrum of the quadratic Hamiltonian, and at $\omega = 0$ it reduces to Eq.~\eqref{eq:47}. The Lorentzian width $\kappa /2 \pm \varepsilon$ of the two quadratures is the damping rate found in Sec.~II E: the squeezed quadrature relaxes faster and the anti-squeezed one more slowly than the unpumped mode.

\subsection{Full Hamiltonian: Kerr and sixth-order terms}

With the Kerr and sixth-order terms the equations of motion no longer close. The commutator of $(K/2){{\hat{a}}^{\dagger 2}}{{\hat{a}}^{2}}$ with $\hat{a}$ gives $K\hat{a}^{\dagger}\hat{a}^{2}$, so that the equation for the first moment contains a third-order moment \cite{ref31,ref60},

\begin{equation}
\frac{d\langle\hat{a}\rangle}{dt}=-\left(i\Delta+\frac{\kappa}{2}\right)\langle\hat{a}\rangle-i\varepsilon\langle\hat{a}^{\dagger}\rangle-iK\langle\hat{a}^{\dagger}\hat{a}^{2}\rangle-\frac{iK_{6}}{2}\langle\hat{a}^{\dagger2}\hat{a}^{3}\rangle
\label{eq:D7}
\end{equation}

whose own equation contains fifth-order moments, and so on. This open hierarchy is the formal expression of the non-Gaussian character of the state discussed in Sec.~III D. It is closed exactly by representing Eq.~\eqref{eq:35} in a Fock basis of $N_{f}$ states, where it becomes a linear equation for the $N_{f}^{2}$ elements of the density matrix. The numerical procedure has four steps: (1) the Liouvillian of Eq.~\eqref{eq:35} is built as a sparse matrix; (2) its stationary state is found; (3) the one-sided Fourier transforms of the two-time correlations are obtained from the resolvent of the Liouvillian, Eq.~\eqref{eq:D8}; and (4) the output spectrum, Eq.~\eqref{eq:36}, is assembled from Eq.~\eqref{eq:D9} and minimized over the quadrature angle. For $K = K_{6} = 0$ this procedure reproduces Eq.~\eqref{eq:D6} to 0.03 dB, which validates the Fock truncation. The stationary state ${{\hat{\rho}}_{\text{ss}}}$ of Eq.~\eqref{eq:35} is obtained from the sparse Liouvillian $\mathcal{L}$ with the trace condition. The one-sided transforms entering Eq.~\eqref{eq:36} follow from the quantum regression theorem \cite{ref48}

\begin{equation}
\int_{0}^{\infty }{d}\tau {{e}^{i\omega \tau }}\langle \hat{A}(\tau )\hat{B}(0)\rangle =-\text{Tr}\left[ \hat{A}{{\left( \mathcal{L}+i\omega  \right)}^{-1}}\left( \hat{B}{{{\hat{\rho }}}_{\text{ss}}} \right) \right]
\label{eq:D8}
\end{equation}

where the inverse acts on the traceless subspace (for $\omega=0$ the Liouvillian is regularized by the projector onto $\hat{\rho}_{\mathrm{ss}})$. The time-normal-ordered quadrature correlation decomposes as \cite{ref48,ref49}

\begin{equation}
\langle :{{\hat{X}}_{\theta }}(\tau ){{\hat{X}}_{\theta }}(0):\rangle ={{e}^{-2i\theta }}\langle \hat{a}(\tau )\hat{a}(0)\rangle +{{e}^{2i\theta }}\langle {{\hat{a}}^{\dagger }}(0){{\hat{a}}^{\dagger }}(\tau )\rangle +\langle {{\hat{a}}^{\dagger }}(0)\hat{a}(\tau )\rangle +\langle {{\hat{a}}^{\dagger }}(\tau )\hat{a}(0)\rangle
\label{eq:D9}
\end{equation}

so that two linear solves per frequency give the full spectrum, and the squeezing angle $\theta$ is optimized afterwards. The small-signal gain of a strongly nonlinear mode is obtained in the same way from the Kubo susceptibility. A weak coherent probe $\alpha_{\mathrm{in}}e^{-i\omega t}$ enters Eq.~\eqref{eq:28} as the drive term $\sqrt{\kappa_{\mathrm{ext}}}\alpha_{\mathrm{in}}e^{-i\omega t}$, i.e. as the Hamiltonian $i\hbar \sqrt{\kappa_{\mathrm{ext}}}(\alpha_{\mathrm{in}}e^{-i\omega t\hat{a}^{\dagger}}$ $-$ h.c.); by the Kubo formula of linear-response theory \cite{ref8} the mode responds with $\delta \langle \hat{a}\rangle = \sqrt{\kappa_{\mathrm{ext}}}\chi (\omega)\alpha_{\mathrm{in}}e^{-i\omega t}$, where $\chi$ is the retarded susceptibility below, and the input--output relation $\hat{a}_{\mathrm{out}}=\hat{a}_{\mathrm{in}}-\sqrt{\kappa_{\mathrm{ext}}}\hat{a}$ \cite{ref48} gives the reflected amplitude [1 $-$ $\kappa_{\mathrm{ext}}\chi (\omega)]\alpha_{\mathrm{in}}$. The two references provide the two ingredients; the combined expression, evaluated with the stationary state of Eq.~\eqref{eq:35} through Eq.~\eqref{eq:D8}, is \cite{ref8,ref48}:

\begin{equation}
G={{\left| 1-{{\kappa }_{\text{ext}}}\chi (\omega ) \right|}^{2}},\qquad \chi (\omega )=\int_{0}^{\infty }{d}\tau {{e}^{i\omega \tau }}\left\langle \left[ \hat{a}(\tau ),{{{\hat{a}}}^{\dagger }}(0) \right] \right\rangle
\label{eq:D10}
\end{equation}

which reduces to Eq.~\eqref{eq:30} for K = 0 (checked to $10^{-4}$ dB) and is used for the realizable single-cell amplifiers of Sec.~III F. Without Kerr terms the intracavity photon number is ${{x}^{2}}/[2(1-{{x}^{2}})]$, the stationary solution of Eq.~\eqref{eq:D2} given in Eq.~\eqref{eq:D3}: setting $d\langle \hat{a}^{2}\rangle /dt = 0$ gives $\langle \hat{a}^{2}\rangle = -i\varepsilon (2\bar{n} + 1)/\kappa$, and inserting this into $d\langle \hat{a}^{\dagger}\hat{a}\rangle /dt = 0$ gives $\kappa^{2}\bar{n} = 2\varepsilon^{2}(2\bar{n} + 1)$, i.e. $\bar{n} = 2\varepsilon^{2}/(\kappa^{2} - 4\varepsilon^{2}) = x^{2}/[2(1 - x^{2})]$ for $\varepsilon = x\kappa /2$ \cite{ref49,ref60}, i.e. 2.26 at the 20-dB pump strength; the Fock truncation (80 states for $x<=0.905$, 130 for $x<=0.93$, 160 above) reproduces the Gaussian result of Eq.~\eqref{eq:34} to 0.03 dB at x = 0.905 and 0.01 dB at x = 0.95. The pump detuning $\Delta$ is optimized on a 25-point grid over $|\Delta | \le 0.8\kappa$ followed by a bounded one-dimensional search, as in an experiment \cite{ref32}. The wide window is necessary because in the non-Gaussian regime the squeezing landscape is bimodal and its optimum lies far from the mean Kerr shift $(\Delta \approx -0.19\kappa$ for the $M = 20$ fluxonium and Blochnium arrays and $-0.21\kappa$ to $-0.40\kappa$ for $M \le 3)$ \cite{ref31,ref32}. In Eqs.~\eqref{eq:25} and (35), $K$ and $K_{6}$ are expressed in angular-frequency units, i.e. as $2\pi$ times the values in GHz obtained from the level energies of Eq.~\eqref{eq:A11}.

\section{Harmonic-balance model of the pumped array}

The classical mode amplitude is expanded in harmonics of $\omega_{p}/2$ \cite{ref40,ref41}:

\begin{equation}
a(t)=\sum\limits_{m=0}^{6}{{{A}_{m}}}(t){{e}^{-im{{\omega }_{p}}t/2}},\qquad {{\dot{A}}_{m}}=-\left[ i\left( {{\omega }_{a}}-\frac{m{{\omega }_{p}}}{2} \right)+\frac{\kappa }{2} \right]{{A}_{m}}-i{{F}_{m}}+\sqrt{{{\kappa }_{\text{ext}}}}{{\alpha }_{\text{in},m}}
\label{eq:E1}
\end{equation}

where $F_{m}$ is the $m^{\mathrm{th}}$ Fourier component, over one period of $\omega_{p}/2$, of the nonlinear force computed from the exact array potential of Eq.~\eqref{eq:2} \cite{ref40,ref55}

\begin{equation}
F(x)={{\varphi }_{\text{zpf}}}\left[ \frac{\partial U}{\partial \varphi }\left( {{\varphi }_{\text{zpf}}}x \right)-{{U}_{2}}{{\varphi }_{\text{zpf}}}x \right],\qquad x=a+{{a}^{*}},\qquad {{F}_{m}}=\frac{1}{2\pi }\int_{0}^{2\pi }{d}\tau {{e}^{im\tau }}F\left( x(\tau ) \right)
\label{eq:E2}
\end{equation}

Harmonic 1 carries the signal and idler; the others (dc rectification, pump, $3\omega_{p}/2$ and $2\omega_{p}$ mixing products) are slaved to it. The pump state is solved self-consistently, the pump frequency is iterated until $\Delta = 0$, and the small-signal coefficients are obtained by finite differences that include the response of the slaved harmonics; envelope and linearized gains agree to 0.01 dB, and doubling the number of harmonics changes the gain by less than $10^{-6}$ dB. The Stark shift of Eq.~\eqref{eq:24} is obtained from the classical equation of motion of $\xi = \langle \hat{a}+\hat{a}^{\dagger}\rangle$, which for the Hamiltonian of Eq.~\eqref{eq:6} $(g_{3}$ and $g_{4}$ in angular-frequency units) reads $\ddot{\xi}=-\omega_{a}^{2}\xi-6\omega_{a}g_{3}\xi^{2}-8\omega_{a}g_{4}\xi^{3}$ \cite{ref41,ref55}. The pump, $\xi_{p}(t) = 2|\alpha_{p}|\cos$ $\omega_{p}t$, is rectified by the cubic term into the static displacement $\xi_{\mathrm{dc}} = -12g_{3}|\alpha_{p}|^{2}/\omega_{a}$, and a weak signal $\xi_{s}$ obeys the linearized equation \cite{ref41}:

\begin{equation}
\ddot{\xi}_{s}+\left[\omega_{a}^{2}+12\omega_{a}g_{3}\left(\xi_{\mathrm{dc}}+2|\alpha_{p}|\cos\omega_{p}t\right)+24\omega_{a}g_{4}\,\xi_{p}^{2}(t)\right]\xi_{s}=0,\qquad\xi_{\mathrm{dc}}=-\frac{12g_{3}|\alpha_{p}|^{2}}{\omega_{a}}
\label{eq:E3}
\end{equation}

The time average of the bracket shifts $\omega_{a}^{2}$ by $12\omega_{a}g_{3}\xi_{\mathrm{dc}} + 48\omega_{a}g_{4}|\alpha_{p}|^{2}$, i.e. the mode frequency by $24g_{4}|\alpha_{p}|^{2} - 72g_{3}^{2}|\alpha_{p}|^{2}/\omega_{a}$. The modulation $24\omega_{a}g_{3}|\alpha_{p}|\cos$ $\omega_{p}t$ couples the signal at $\omega_{a}$ to its idler at $\omega_{p} - \omega_{a} \approx \omega_{a}$, which is the parametric gain of Eq.~\eqref{eq:25}, and to the far-detuned sum frequency $\omega_{p} + \omega_{a} \approx 3\omega_{a}$; eliminating the latter in second order raises the frequency by $(12\omega_{a}g_{3}|\alpha_{p}|)^{2}/(16\omega_{a}^{3}) = 9g_{3}^{2}|\alpha_{p}|^{2}/\omega_{a}$. Altogether \cite{ref41}:

\begin{equation}
\Delta_{S}=24g_{4}|\alpha_{p}|^{2}-\frac{72g_{3}^{2}|\alpha_{p}|^{2}}{\omega_{a}}+\frac{9g_{3}^{2}|\alpha_{p}|^{2}}{\omega_{a}}=2K|\alpha_{p}|^{2}+\frac{57g_{3}^{2}|\alpha_{p}|^{2}}{\omega_{a}},\qquad|\alpha_{p}|=\frac{x\kappa}{12|g_{3}|}
\label{eq:E4}
\end{equation}

This is Eq.~\eqref{eq:24}. For a drive close to the resonance the same calculation gives the familiar $2K|\alpha_{p}|^{2}$, because the rectified and the off-resonant terms then add up to $-120g_{3}^{2}|\alpha_{p}|^{2}/\omega_{a}$; for the pump at $\omega_{p} \approx 2\omega_{a}$ they give only $-63g_{3}^{2}|\alpha_{p}|^{2}/\omega_{a}$. The result agrees with Eq.~(3) of Sivak et al. \cite{ref41}, $\Delta_{b}(n_{p}) \approx \Delta - (32g_{4}/3 - 28g_{3}^{2}/\omega_{a})n_{p}$, once their pump photon number is converted with $n_{p} = 9|\alpha_{p}|^{2}/4$; the same conversion maps their parametric coupling $2g_{3}\sqrt{n_{p}}$ onto $\varepsilon /2 = 3g_{3}|\alpha_{p}|$ (for a pump at $2\omega_{a}$ the counter-rotating component of the pump response reduces the phase swing per pump photon by the factor 2/3). At 20 dB, Eq.~\eqref{eq:E4} gives +0.47, $-2.54$ and $-243.8$ MHz for the SNAIL, fluxonium and Blochnium arrays. The harmonic-balance model of Eq.~\eqref{eq:E1} keeps only the co-rotating component of every harmonic $(m \ge 0)$, which doubles the far-detuned sum-frequency term; its leading-order coefficient is therefore $24g_{4} - 54g_{3}^{2}/\omega_{a}$, which the model reproduces to better than 1\% at low pump power and which accounts for its slightly larger shifts at 20 dB, +0.54 and $-2.47$ MHz for the SNAIL and fluxonium arrays (Table~\ref{tab:2}). For the Blochnium array, pumped to $|\alpha_{p}| = 22.25$, higher orders reduce the shift to $-238$ MHz. These differences do not affect the comparison of the three structures \cite{ref40,ref41}.

The Kerr estimate of the compression point, Eq.~\eqref{eq:46}, follows from the linear gain at a finite detuning. Solving Eq.~\eqref{eq:C1} at $\omega = 0$ with a detuning $\Delta$ gives \cite{ref8,ref66}:

\begin{equation}
\sqrt{G(\Delta)}=\left|1-\frac{\kappa_{\mathrm{ext}}\left(\kappa/2-i\Delta\right)}{\kappa^{2}/4+\Delta^{2}-\varepsilon^{2}}\right|
\label{eq:E5}
\end{equation}

which reduces to Eq.~\eqref{eq:30} for $\Delta = 0$. At 20 dB of gain, $G(\Delta_{\mathrm{1dB}}) = G_{0} - 1$ dB for $\Delta_{\mathrm{1dB}} = 0.0748\kappa$. A signal of photon flux $|\alpha_{\mathrm{in}}|^{2}$ produces inside the mode signal and idler populations $|A_{s}|^{2}\simeq|A_{i}|^{2}\simeq G_{0}|\alpha_{\mathrm{in}}|^{2}/\kappa_{\mathrm{ext}}$, since $\hat{a}_{\mathrm{out}}=\hat{a}_{\mathrm{in}}-\sqrt{\kappa_{\mathrm{ext}}}\hat{a}$; the self-Kerr shift $Kn_{s}$ and the cross-Kerr shift $2Kn_{i}$ detune the mode by $3Kn_{s}$, and equating this detuning with $\Delta_{\mathrm{1dB}}$ gives Eq.~\eqref{eq:46}. The estimate neglects pump depletion and higher orders, and lies about 2 dB below the full harmonic-balance result for the fluxonium and Blochnium arrays at every $M$ \cite{ref33,ref40}.

The same envelope model is used for the signal-level analyses of Appendices~I and J \cite{ref40,ref66}. For the network-analyzer traces a single signal tone is swept in frequency at fixed power and its steady-state gain is recorded. For the intermodulation test two tones are applied simultaneously, the envelope equations are integrated for 2.6 $\mu s$, and the output is Fourier analyzed over the last 2 $\mu s$, which resolves the carriers, their idlers and the intermodulation products on a 0.5-MHz grid. The pump-drift traces repeat the linearization of Eq.~\eqref{eq:E1} with the pump power multiplied by 1 $\pm$ 0.01 and the pump frequency held fixed.

\section{Native fluxonium and Blochnium elements, phase slips and Bloch bands}

The native qubit-grade circuits are described by Eq.~\eqref{eq:16}, diagonalized on a phase grid $(-5\pi$ to $7\pi$ with 2401 points for the fluxonium and $-30\pi$ to $32\pi$ with 9001 points for the Blochnium), and the Bloch bands of the Blochnium junction by Eq.~\eqref{eq:20} in a charge basis \cite{ref36,ref38,ref46}. Figure~\ref{fig:3}(b) shows the first three transition frequencies versus flux. The fluxonium transition $f_{01}$ drops from 5.330 GHz at zero flux to 0.500 GHz at half flux with a Kerr coefficient of 2,930 MHz; the Blochnium transition stays between 1.631 and 1.710 GHz with +235 MHz. With the amplifier linewidth $\kappa /2\pi = 100.35$ MHz these values correspond to $K/\kappa$ $\sim$29 and 2: a parametrically pumped native element is photon-blockaded at the single-photon level and cannot generate Gaussian squeezing, which is the M = 1 limit of Fig.~\ref{fig:6}(c) carried to its extreme.

The phase-slip amplitude of Eq.~\eqref{eq:17} and the band width of Eq.~\eqref{eq:21} are two forms of the same tunneling problem. For a junction with the Hamiltonian $4E_{C}\hat{n}^{2}-E_{J}\cos\hat{\varphi}$ the Bloch theorem requires $\psi_{s,q}(\varphi+2\pi)=e^{i\pi q/e}\psi_{s,q}(\varphi)$, and the Schr\"odinger equation becomes a Mathieu equation whose characteristic values give the bands $E_{s}(q)$ \cite{ref46,ref59}. In the tight-binding limit $E_{J} \gg E_{C}$ the states of the lowest band are superpositions of oscillator ground states localized in the wells $\varphi = 2\pi j$, coupled by tunneling through the barriers of height $2E_{J}$. The tunneling exponent is the WKB action under one barrier \cite{ref57,ref59}. It equals the instanton action $S_{0} = (8E_{J}/E_{C})^{1/2}$ of a $2\pi$ phase slip given by Matveev et al. \cite{ref57} (written there as $8(\mathrm{EJ}/\mathrm{EC}')1/2$ with their charging energy $\mathrm{EC}'$ = (2e)2/C = 8EC), which is also the exponent of the asymptotic charge dispersion of Koch et al. \cite{ref59}, who obtain it by semiclassical (WKB) methods. The integral form below is the elementary WKB evaluation of this action, with the under-barrier momentum $\hbar [E_{J}(1$ $- \cos \varphi)/4E_{C}]^{1/2}$ \cite{ref57,ref59}:

\begin{equation}
\frac{S}{\hbar}=\int_{0}^{2\pi}d\varphi\,\sqrt{\frac{E_{J}(1-\cos\varphi)}{4E_{C}}}=\sqrt{\frac{E_{J}}{2E_{C}}}\int_{0}^{2\pi}d\varphi\,\left|\sin\frac{\varphi}{2}\right|=\sqrt{\frac{8E_{J}}{E_{C}}}
\label{eq:F1}
\end{equation}

and the tunneling amplitude $\nu$ between neighboring wells produces the tight-binding band \cite{ref46,ref59}

\begin{equation}
E_{0}(q)\simeq-\frac{\epsilon_{0}}{2}\cos\frac{\pi q}{e},\qquad\epsilon_{0}=4\nu=2^{5}E_{C}\sqrt{\frac{2}{\pi}}\left(\frac{E_{J}}{2E_{C}}\right)^{3/4}e^{-\sqrt{8E_{J}/E_{C}}}
\label{eq:F2}
\end{equation}

where the prefactor follows from matching the WKB solution to the harmonic wavefunctions in the wells, or equivalently from the asymptotic expansion of the Mathieu characteristic values \cite{ref59}. With $E_{J} \to E_{\mathrm{JA}}$ and $E_{C} \to E_{\mathrm{CA}}$, the amplitude $\nu = \varepsilon_{0}/4$ is the phase-slip amplitude of a chain junction, Eq.~\eqref{eq:17}. For the Blochnium junction, $E_{J}/E_{C} \approx 0.55$, the tight-binding form fails [Eq.~\eqref{eq:21} gives 7.4 GHz instead of the exact 4.67 GHz], and the bands of Fig.~\ref{fig:3}(c) are obtained by diagonalizing $\hat{H}_{J}$ of Eq.~\eqref{eq:20} in the charge basis $|n\rangle$, $n = -30$, \ldots{}, 30.

\section{Readout-chain parameters}

The readout tone of one qubit carries the photon flux ${{\kappa}_{r}}{{\bar{n}}_{r}}$ emitted by its resonator, so that the power at the JPA input is \cite{ref1,ref9,ref10}

\begin{equation}
{{P}_{r}}=\hbar {{\omega }_{r}}{{\kappa }_{r}}{{\bar{n}}_{r}},\qquad {{N}_{q}}\simeq {{10}^{\left( {{P}_{\text{SNR}}}-{{P}_{r}} \right)/10}}
\label{eq:G1}
\end{equation}

Here $P_{r}$ is the power of one readout tone at the JPA input; $\omega_{r}$, $\kappa_{r}$ and $\bar{n}_{r}$ are the frequency, linewidth and mean photon number of the readout resonator; and $N_{q}$ is the number of qubits, each read through its own resonator with a tone of power $P_{r}$ at a different frequency (frequency multiplexing), that one JPA can serve while its SNR improvement drops by less than 1 dB. The JPA then receives the total power $N_{q}P_{r}$, which may not exceed $P_{\mathrm{SNR}}$ (denoted $P_{\max}$ in Secs.~III F and III H). For $\kappa_{r}/2\pi = 4$ MHz and ${{\bar{n}}_{r}}=4$, one tone carries $P_{r} = -123.3$ dBm; $P_{\mathrm{SNR}}$ is the input power at which the SNR improvement of Fig.~\ref{fig:7}(a) has dropped by 1 dB, obtained from the compression curves with the noise of Eq.~\eqref{eq:39}. The chain parameters are $T_{\mathrm{HEMT}} = 2$ K, a HEMT gain of 40 dB, $\eta_{\mathrm{out}} = 0.7$ between the JPA and the HEMT and $\eta_{\mathrm{in}} = 0.8$ between a squeezing JPA and the readout resonator; room-temperature stages contribute negligibly after the HEMT gain \cite{ref64,ref65}.

\section{Dispersive-readout error and multiplexing capacity}

The readout comparison of Sec.~III H uses the following model. Behind the JPA, the link of efficiency $\eta_{\mathrm{out}}$ and the HEMT add the input-referred noise $n_{\mathrm{tail}}/G$, with $n_{\mathrm{tail}}$ = [(1 $-$ $\eta_{\mathrm{out}})/2 + n_{H}]/\eta_{\mathrm{out}} = 8.72$ quanta [Eq.~\eqref{eq:39}]. For homodyne detection of one quadrature, the noise variances of the chain referred to its input (vacuum = 1) are, without JPA, with a phase-preserving JPA, with a phase-sensitive JPA, and with a phase-sensitive JPA and squeezed vacuum at the resonator \cite{ref8,ref29,ref30}

\begin{equation}
V_{0}=1+2n_{\mathrm{tail}},\quad V_{\mathrm{pp}}=1+2n_{\mathrm{add}}+\frac{2n_{\mathrm{tail}}}{G},\quad V_{\mathrm{ps}}=V_{\mathrm{in}}+\frac{2n_{\mathrm{tail}}}{G_{\mathrm{ps}}},\quad V_{\mathrm{sq}}=S_{\mathrm{eff}}+V_{\mathrm{in}}-1+\frac{2n_{\mathrm{tail}}}{G_{\mathrm{ps}}}
\label{eq:H1}
\end{equation}

where $G$ and $G_{\mathrm{ps}}$ are the quantum (Kubo) gains of Eq.~\eqref{eq:D10}, $n_{\mathrm{add}}$ the added noise from the master equation, $V_{\mathrm{in}}$ the input-referred variance of the amplified quadrature of a phase-sensitive JPA and $S_{\mathrm{eff}}$ the delivered squeezing of Eq.~\eqref{eq:40}. Under compression the excess gain follows the classical compression curve $G_{c}(P)$, $G(P) = 1 + (G_{q} - 1)[G_{c}(P) - 1]/[G_{c}(0) - 1]$. The qubit is read through a resonator of linewidth $\kappa_{r}$ with dispersive shift $\chi = \kappa_{r}/2$, driven at its bare frequency such that the steady-state pointer amplitudes satisfy $|{{\alpha}_{e,g}}(\infty){{|}^{2}}={{\bar{n}}_{r}}$. With a matched filter, the signal-to-noise ratio after the integration time $\tau$ and the assignment error per state are given below. The first relation follows from the output-field difference $\sqrt{\kappa_{r}}[\alpha_{e}(t) - \alpha_{g}(t)]$ of the two pointer states: measured in the optimal quadrature it gives the signal $2\sqrt{\kappa_{r}}|\alpha_{e} - \alpha_{g}|$, and the matched filter, which weights the record with this difference, gives SNR = $\int (\mathrm{signal})^{2}dt/V$ for white noise of spectral density $V$ (vacuum = 1) \cite{ref1,ref72}. The second relation is the overlap error of two Gaussian histograms with the threshold midway between them; it is identical to Eq.~(D1) of Walter et al. \cite{ref9}, whose overlap error $\mathrm{erfc}[(\mathrm{SNR}/8)^{1/2}]$ counts both states, and to the fidelity $F = 1 - 2\varepsilon_{\mathrm{ro}}$ of Eq. 2.6 of Gambetta et al. \cite{ref72}, where the SNR is defined per unit integration time \cite{ref1,ref9,ref72}:

\begin{equation}
\mathrm{SNR}(\tau)=\frac{4\kappa_{r}}{V}\int_{0}^{\tau}dt\,|\alpha_{e}(t)-\alpha_{g}(t)|^{2},\qquad\alpha_{e,g}(t)=\frac{-i\epsilon_{r}\left[1-e^{-(\kappa_{r}/2\pm i\chi)t}\right]}{\kappa_{r}/2\pm i\chi},\qquad\varepsilon_{\mathrm{ro}}=\frac{1}{2}\mathrm{erfc}\frac{\sqrt{\mathrm{SNR}}}{2\sqrt{2}}
\label{eq:H2}
\end{equation}

where $V$ is one of the variances of Eq.~\eqref{eq:H1}, $\varepsilon_{r}$ the drive amplitude of the resonator, $\alpha_{e}$ and $\alpha_{g}$ the coherent pointer amplitudes for the excited and ground states, and SNR the squared separation of the two integrated pointer distributions divided by their variance. The model contains only the separation error; qubit relaxation during the measurement, measurement-induced transitions and the finite bandwidth of the JPA (9.6 MHz, larger than $\kappa_{r}/2\pi = 4$ MHz) are not included, so that the absolute errors are lower bounds while the comparison between the amplifiers is not affected. For multiplexed readout, $N_{q}$ resonators at different frequencies within the JPA band are read simultaneously; the amplifier then receives the total power $N_{q}P_{r}$, i.e. $P_{\mathrm{in}} = P_{r} + 10$ $\log_{10}N_{q}$ in dBm, and the error of each qubit is evaluated with the variance at this power, neglecting intermodulation \cite{ref10,ref40}. With $\kappa_{r}/2\pi = 4$ MHz, $\bar{n}_{r} = 4$ $(P_{r} = -123.3$ dBm), $T_{\mathrm{HEMT}} = 2$ K and $\eta_{\mathrm{out}} = 0.7$, the HEMT-only chain $(V_{0} = 18.4)$ gives $\varepsilon_{\mathrm{ro}} = 0.16$ at $\tau = 200$ ns.

\section{Single-tone dispersive readout seen as a signal}

\begin{figure*}[tb]
\centering
\includegraphics[width=\textwidth]{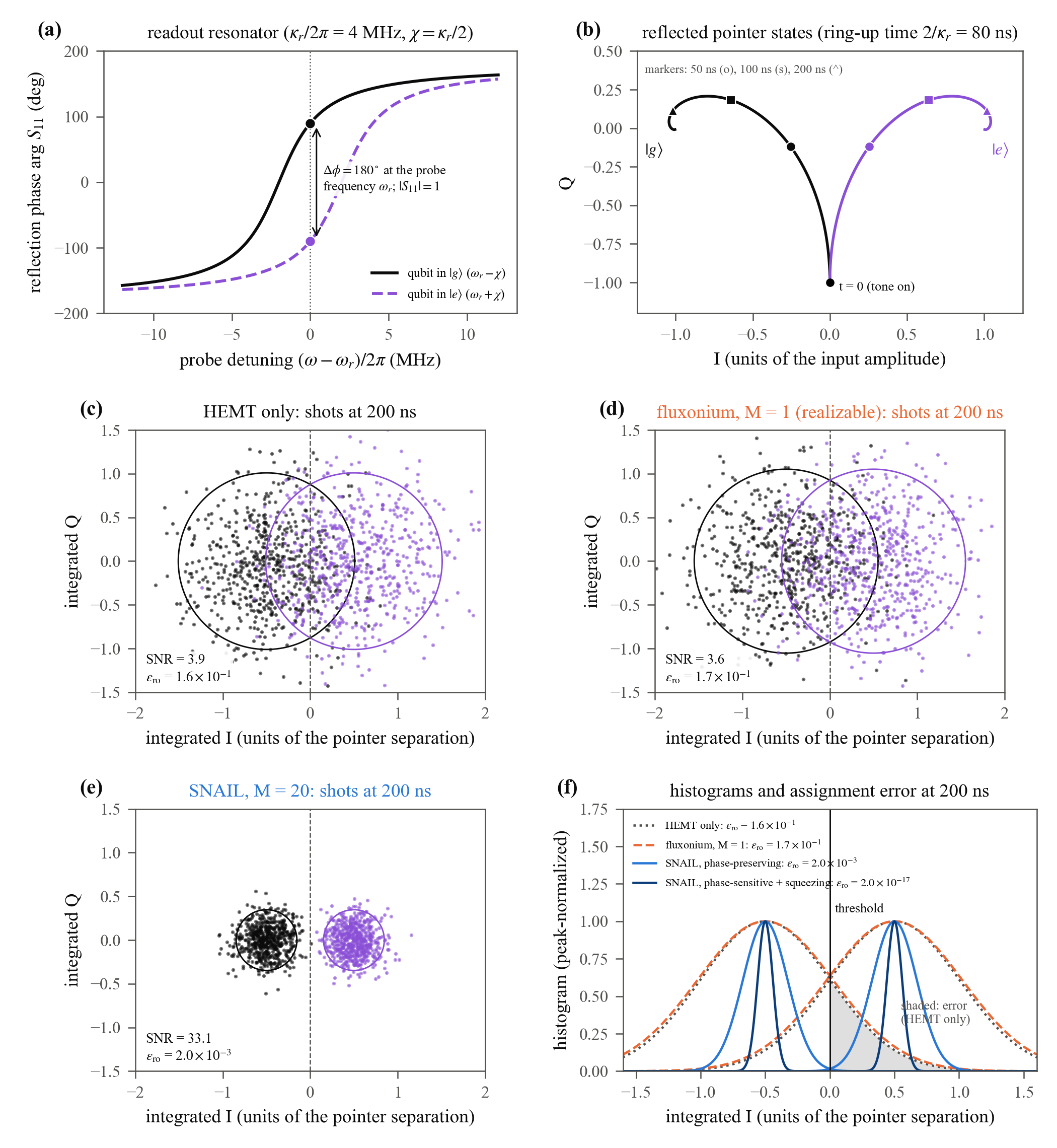}
\caption{Single-tone dispersive readout seen as a signal (chain of Fig.~\ref{fig:2}, one readout tone, $\tau = 200$ ns). (a) Reflection phase of the readout resonator for the qubit in $|g\rangle$ and $|e\rangle$, Eq.~\eqref{eq:I1}; at the probe frequency $\omega_{r}$ the two responses differ by 180\textdegree{}, while $|S_{11}| = 1$ for both. (b) Reflected pointer states in the IQ plane during the ring-up after the tone is switched on (markers at 50, 100 and 200 ns). (c)--(e) Simulated single shots after the matched filter (600 per state; separation normalized to 1; circles: $2\sigma)$ for the HEMT-only chain, the realizable single-cell fluxonium amplifier and the SNAIL array $(M = 20)$. (f) Histograms along the separation axis with the threshold; the shaded area is the assignment error of the HEMT-only chain.}
\label{fig:9}
\end{figure*}

This appendix follows one readout tone through the chain of Fig.~\ref{fig:2} and translates the quantities of Sec.~III H into the language of signal processing: amplitude, phase, bandwidth, shape and linearity of the signal and of the noise that accompanies it (Fig.~\ref{fig:9}). It then lists the differences between the three structures that a signal-processing engineer would observe on a vector network analyzer (VNA) (Fig.~\ref{fig:10}).

\textit{(1) Generation and attenuation.} The readout tone is a continuous microwave sinusoid at the bare resonator frequency $\omega_{r}$, switched on at $t = 0$ and attenuated by 60 dB on its way to the mixing chamber, so that it arrives at the resonator with $P_{r} = -123.3$ dBm, i.e. about $10^{8}$ photons per second [Eq.~\eqref{eq:G1}]. \textit{(2) Encoding} $in$ \textit{the resonator.} The resonator is coupled to the line so strongly that, without internal loss, the tone is reflected completely for both qubit states, $|S_{11}| = 1$ [Fig.~\ref{fig:9}(a)]; the qubit state is therefore encoded only in the phase of the reflected tone. The dispersive interaction shifts the resonator frequency to $\omega_{r} - \chi$ for $|g\rangle$ and to $\omega_{r} + \chi$ for $|e\rangle$, and the reflection coefficient of each follows from the input--output relation $\hat{a}_{\mathrm{out}}=\hat{a}_{\mathrm{in}}-\sqrt{\kappa_{r}}\hat{a}$ for the resonator, whose steady-state field is $\hat{a}=\sqrt{\kappa_{r}}\hat{a}_{\mathrm{in}}/[\kappa_{r}/2-i(\omega-\omega_{r}\pm\chi)]$ \cite{ref1,ref48}:

\begin{equation}
S_{11}(\omega)=1-\frac{\kappa_{r}}{\kappa_{r}/2-i\left(\omega-\omega_{r}\pm\chi\right)},\qquad\left|S_{11}(\omega)\right|=1
\label{eq:I1}
\end{equation}

with the upper sign for $|g\rangle$. Its phase changes by 360\textdegree{} across each resonance, most steeply at the resonance itself. For $\chi = \kappa_{r}/2$ the probe at $\omega_{r}$ lies on the steep part of both phase curves, at +90\textdegree{} for $|g\rangle$ and $-90\circ$ for $|e\rangle$: the two pointer states leave the resonator with opposite phases, which is the largest possible separation for a given amplitude. This is why $\chi = \kappa_{r}/2$ is the optimal choice \cite{ref1,ref72}. \textit{(3) Time response.} The resonator does not respond instantaneously: the reflected field rings up toward its steady state with the time constant $2/\kappa_{r} = 80$ ns, along the trajectories of Fig.~\ref{fig:9}(b) [Eq.~\eqref{eq:H2}]. Both trajectories start at the same point, because at $t = 0$ the tone is reflected before it enters the resonator, and separate gradually; the small loops at their ends are the beating at the frequency $\chi$ between the drive and the shifted resonance. The information available after a time $\tau$ is the accumulated separation, which is why the SNR of Eq.~\eqref{eq:H2} is an integral over time and why very short measurements are penalized: during the first 100 ns the pointer states are still close together.

\textit{(4) Amplification.} The JPA multiplies the amplitude of the reflected tone by $\sqrt{G} = 10$ (20 dB) without changing its phase (phase-preserving operation), or it amplifies only the quadrature that contains the phase difference (phase-sensitive operation, $G_{\mathrm{ps}} = 26$ dB). Its bandwidth, $B/2\pi = 9.6$ MHz, is larger than $\kappa_{r}/2\pi = 4$ MHz, so that the shape of the pointer responses is preserved. The JPA also amplifies the vacuum noise that accompanies the signal and adds its own 0.5 quanta (phase-preserving), so that at its output signal and quantum noise are both about 20 dB larger, and the HEMT noise added afterwards (5.95 quanta) becomes small in comparison. In signal-processing terms this is the whole function of the JPA: it raises the signal and its quantum noise above the noise floor of the following stages while degrading their ratio by no more than the quantum limit. \textit{(5) Down-conversion and matched filtering.} The IQ mixer converts the tone to baseband, $I(t)$ and $Q(t)$; the matched filter multiplies the record by the expected difference of the two pointer responses, $\alpha_{e}(t) - \alpha_{g}(t)$, and integrates it over $\tau$, which is the optimal linear estimator for a signal of known shape in white Gaussian noise \cite{ref72}. The result of one measurement is one point in the IQ plane [Figs.~\ref{fig:9}(c)--\ref{fig:9}(e)]; repeated measurements form two clouds whose centers are separated by the integrated signal and whose radius is the integrated noise. \textit{(6) Decision.} The digitizer assigns the state by comparing the projection of the point on the separation axis with a threshold midway between the centers [Fig.~\ref{fig:9}(f)]; the assignment error is the area of each Gaussian beyond the threshold, ${{\varepsilon}_{\text{ro}}}=0.5\times \text{erfc}\left[ \sqrt{\text{SNR}}/(2\sqrt{2}) \right]$. In units of the pointer separation the cloud radius is $1/\sqrt{S}\mathrm{NR}$: 0.51 for the HEMT-only chain (SNR = 3.9 at 200 ns, $\varepsilon_{\mathrm{ro}} = 0.16)$, 0.17 for the SNAIL array (SNR = 33.1, $\varepsilon_{\mathrm{ro}} = 2.0 \times 10^{-3})$ and only about 0.06 with phase-sensitive detection and squeezed input.

\textit{Differences between the structures.} At one readout tone and small signal the three $M = 20$ arrays produce indistinguishable clouds, because they have the same gain, bandwidth and added noise; Fig.~\ref{fig:9}(e) therefore represents all of them. The realizable single fluxonium and Blochnium cells, in contrast, amplify by only about 1 dB, so that the HEMT noise is not suppressed and their clouds [Fig.~\ref{fig:9}(d)] are as large as those of the HEMT-only chain. The other differences appear when the signal power or the operating conditions change, and they are directly visible on a VNA connected to the JPA through the circulator of Fig.~\ref{fig:2}, with the pump on (Fig.~\ref{fig:10}). (a) \textit{Gain trace versus probe power} [Figs.~\ref{fig:10}(a)--\ref{fig:10}(c)]. At $-140$ dBm all three arrays show the same Lorentzian gain trace, 20 dB high and 9.6 MHz wide, centered at $\omega_{p}/2$. As the probe power increases, the SNAIL trace compresses symmetrically and stays centered: its maximum is 19.7, 18.8 and 16.6 dB at $-124$, $-117$ and $-110$ dBm. The fluxonium and Blochnium traces compress earlier and become asymmetric: at $-117$ dBm their maximum has dropped to 14.9 and 15.5 dB and moved by 1--1.5 MHz away from $\omega_{p}/2$, and at $-110$ dBm to 10--11 dB, shifted by 3.5--4 MHz, with a 1-dB difference between the gains at $\pm 2$ MHz. This tilt is the signature of the Kerr shift: the signal photons detune the mode, so that the response depends on the signal frequency and power in the same way as for a Duffing resonator \cite{ref33,ref66}. An engineer recognizes a Kerr-limited amplifier by its tilted, power-dependent trace; the Kerr-free amplifier compresses without tilting. (b) \textit{Phase-sensitive trace versus pump power} [Fig.~\ref{fig:10}(d)]. With the probe locked to $\omega_{p}/2$ and its phase swept relative to the pump, the VNA displays the gain of each quadrature, $G_{\theta}$, which reaches $1/G_{\mathrm{ps}} \approx -26$ dB at the de-amplified (squeezed) angle $\theta_{\mathrm{sq}}$. A 1\% change of the pump power changes the phase-preserving gain of all three arrays by the same $\pm 0.44$ dB (through $x)$, but it moves the de-amplified angle by 25 mrad in the Blochnium array, against 0.27 and 0.06 mrad in the fluxonium and SNAIL arrays: the Stark shift of 2.24 MHz per 1\% detunes the Blochnium mode from $\omega_{p}/2$ and rotates its quadratures. For phase-sensitive readout and for squeezing the Blochnium therefore requires a pump stabilized far better than 1\%, or a continuous re-locking of the phase. (c) \textit{Flux tuning} [Fig.~\ref{fig:10}(e)]. With the pump off, the resonance moves with the flux bias by $-14.7$, $-2.21$ and $-0.018$ $\mathrm{GHz}/\Phi_{0}$. The SNAIL is the most flux-sensitive, but a flux noise of $\pm 10$ $\mu \Phi_{0}$ (vertical band) moves it by only $\pm 0.15$ MHz, well inside half the gain bandwidth (horizontal band). (d) \textit{Realizable designs} [Fig.~\ref{fig:10}(f)]. The quantum (master-equation) gain trace of the SNAIL array is the expected 20-dB Lorentzian, whereas the single fluxonium and Blochnium cells show a nearly flat gain of only about 1--2 dB over the whole span: a VNA would show practically no amplification, which is the bench signature of photon blockade. In signal-processing terms the three structures therefore differ not in the small-signal gain, bandwidth or noise of their $M = 20$ arrays, but in linearity (compression and intermodulation, Appendix~J), in the stability of the quadrature angle against pump drifts, in flux sensitivity and in realizability, and all four properties are visible on a VNA before any qubit is measured.

\section{Frequency-multiplexed readout with the SNAIL array, with and without squeezing}

In frequency-multiplexed readout, $N_{q}$ readout resonators with different frequencies are coupled to one feedline and probed simultaneously by a comb of $N_{q}$ tones; one amplifier amplifies all of them, and the tones are separated after down-conversion by digital filters \cite{ref10,ref34}. Three signal-level effects distinguish this situation from single-tone readout: (i) the amplifier receives the total power of all tones, $P_{\mathrm{in}} = P_{r} + 10$ $\log_{10}N_{q}$; (ii) the tones mix in the nonlinear amplifier and produce intermodulation products at new frequencies, which can fall on other readout channels; and (iii) all tones must fit within the gain bandwidth of the amplifier and, for squeezing-enhanced readout, within the squeezing bandwidth. This appendix analyzes the three effects for the SNAIL array, with and without squeezing (Fig.~\ref{fig:11}).

$(i)$ \textit{Power.} Figure~\ref{fig:8}(c) shows how the gain of the $M = 20$ arrays decreases with the total input power. For the SNAIL array the gain has fallen by 1 dB at 4.4 tones and by about 6 dB at 76 tones, yet the SNR is much more robust than the gain [Fig.~\ref{fig:8}(d)], because only the term $n_{\mathrm{tail}}/G$ of Eq.~\eqref{eq:39} depends on $G$. Figure~\ref{fig:11}(c) shows the resulting assignment error at $\tau = 200$ ns for the three detection schemes of the SNAIL array. Phase-preserving detection keeps $\varepsilon_{\mathrm{ro}} < 10^{-2}$ up to 168 tones (5.1 $\times$ $10^{-3}$ at 76 tones). Phase-sensitive detection lowers the error by two orders of magnitude (5.0 $\times$ $10^{-5}$ at 76 tones) and keeps $\varepsilon_{\mathrm{ro}} < 10^{-2}$ up to about 1,100 tones. With squeezed input the separation error becomes negligible (7.8 $\times$ $10^{-12}$ at 76 tones), so that other error mechanisms, such as qubit relaxation during the measurement, dominate. Figure~\ref{fig:11}(d) expresses the same result as a readout time: the integration time needed for $\varepsilon_{\mathrm{ro}} = 10^{-3}$ grows from 214 ns (one tone) to 238 and 264 ns at 76 and 168 tones for phase-preserving detection, from 158 to 166 and 174 ns for phase-sensitive detection, and from 102 to 116 and 128 ns with squeezing; all three remain far below the 976 ns of the HEMT-only chain. Squeezing therefore shortens the multiplexed readout of the SNAIL array by a factor of about two with respect to phase-preserving amplification at the same $N_{q}$.

$(ii)$ \textit{Intermodulation.} When two tones at $\omega_{p}/2 + \delta_{1}$ and $\omega_{p}/2 + \delta_{2}$ pass a nonlinear amplifier, third-order mixing creates products at $\omega_{p}/2 + 2\delta_{1} - \delta_{2}$ and $\omega_{p}/2 + 2\delta_{2} - \delta_{1}$ (IM3), whose power grows as the cube of the input power; in a degenerate amplifier each tone and each product also has an idler mirrored about $\omega_{p}/2$. Figure~\ref{fig:11}(a) shows the output spectrum that a spectrum analyzer would display for two tones of $-125$ dBm at offsets of 1.0 and 1.5 MHz, calculated with the two-tone harmonic-balance model of Appendix~E. The carriers and their idlers (about $-106$ dBm) are nearly the same for both arrays, but the IM3 products of the fluxonium array, $-127$ dBm, are 12 dB stronger than those of the SNAIL array, $-139$ dBm: the carrier-to-IM3 ratio is 33.0 dB for the SNAIL array and 18.7 dB for the fluxonium array (19.6 dB for the Blochnium array). Figure~\ref{fig:11}(b) shows the carrier and IM3 output powers versus the input power per tone. Extrapolating the low-power lines of slopes 1 and 3 to their intersection gives the input third-order intercept point, IIP3 = $-109.6$ dBm for the SNAIL array against $-116.4$ and $-115.4$ dBm for the fluxonium and Blochnium arrays; as for $P_{\mathrm{1dB}}$, the Kerr-free cell gains 6--7 dB \cite{ref64,ref66}. The intermodulation of the SNAIL array is not zero at the Kerr-free point, because the Kerr-free condition cancels only the leading-order Kerr term, while higher-order and pump-mediated mixing processes remain; it is, however, 14 dB weaker at low power than in the Kerr-limited arrays. For multiplexed readout the IM3 products of many tones, which fall between and on the other readout channels, are weaker by the same margin; they are not included in the power-budget estimates of Sec.~III H.

\begin{figure*}[tb]
\centering
\includegraphics[width=\textwidth]{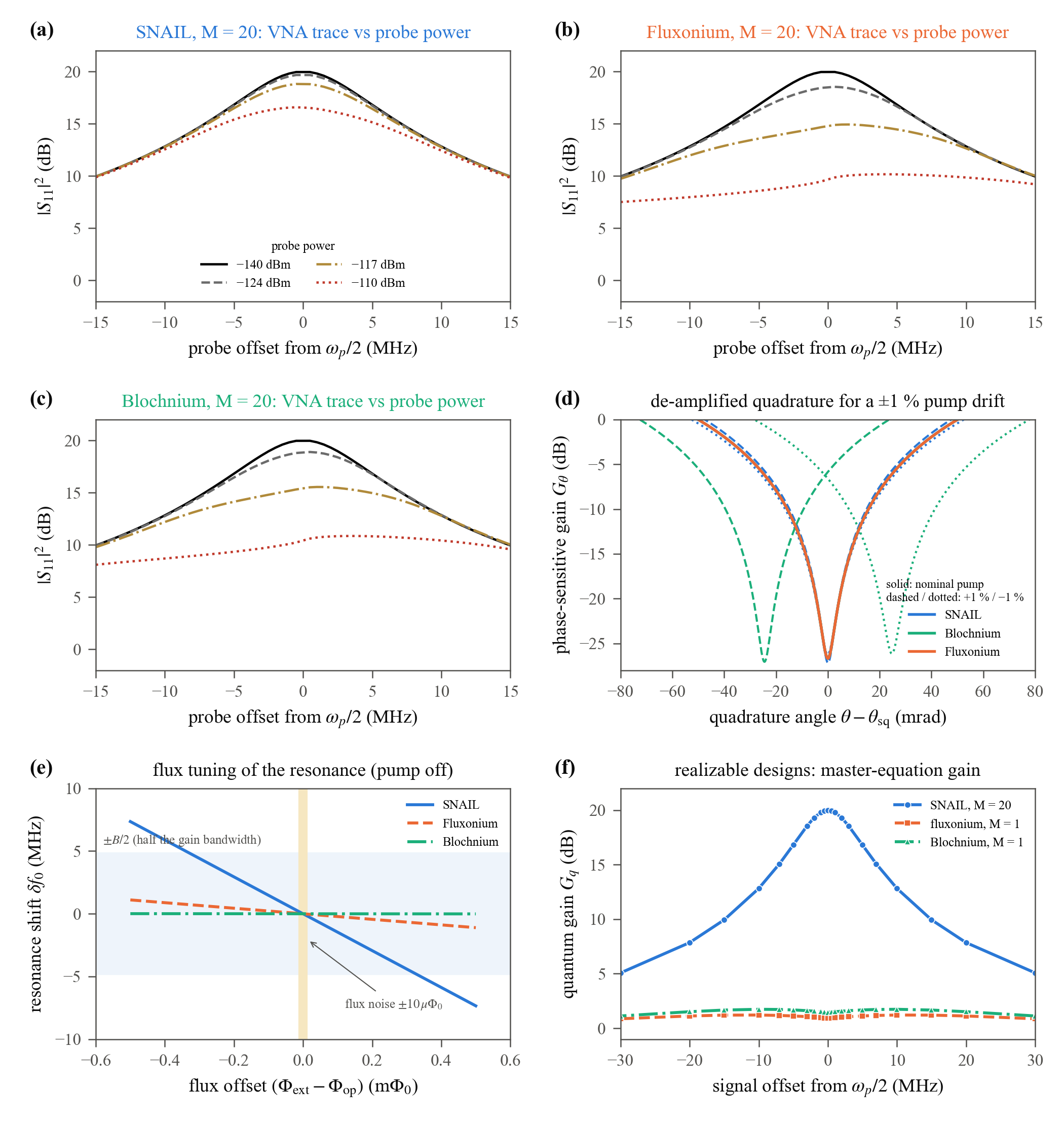}
\caption{Network-analyzer view of the three $M = 20$ arrays at 20 dB (harmonic-balance model with the exact potential). (a)--(c) Reflection gain $|S_{11}|^{2}$ versus probe frequency for probe powers of $-140$, $-124$, $-117$ and $-110$ dBm. (d) Phase-sensitive gain of the quadrature near the de-amplified angle $\theta_{\mathrm{sq}}$ for the nominal pump power and for $\pm 1\%$ pump power at fixed pump frequency. (e) Shift of the resonance frequency versus flux bias with the pump off; shaded: $\pm B/2$ and a flux noise of $\pm 10$ $\mu \Phi_{0}$. (f) Quantum small-signal gain (master equation, Kubo response) of the realizable designs versus the signal offset.}
\label{fig:10}
\end{figure*}

$(iii)$ \textit{Bandwidth.} The numbers $N_{q} = 76$ and 168 are a power budget: they state how many tones of power $P_{r}$ the SNAIL array can amplify, not how many resonators fit into its band. A single-mode array with $B/2\pi = 9.6$ MHz can accommodate only one or two resonators of linewidth $\kappa_{r}/2\pi = 4$ MHz with sufficient spacing to avoid crosstalk. To use the full power headroom in multiplexed readout, Kerr-free SNAIL cells must therefore be embedded in a broadband architecture, such as an impedance-matched array amplifier or a traveling-wave amplifier, whose gain covers hundreds of MHz \cite{ref11,ref14,ref21}; the dynamic-range advantage of the Kerr-free cell, which is a property of the cell, carries over to these architectures. The same applies to squeezing-enhanced multiplexed readout: the squeezing must cover all readout channels, which requires a broadband squeezer such as a traveling-wave parametric amplifier \cite{ref25,ref26}, or one squeezer per channel.

\textit{What} $a$ \textit{signal-processing engineer observes.} On a VNA the SNAIL array shows the symmetric gain trace of Fig.~\ref{fig:10}(a) up to about $-117$ dBm, i.e. up to about four tones; beyond this its gain decreases without tilting, so that all channels within the band are attenuated alike and keep their relative calibration. On a spectrum analyzer the comb of tones is accompanied by IM3 products 33 dB below the carriers at $-125$ dBm per tone [Fig.~\ref{fig:11}(a)], against 19 dB for the Kerr-limited arrays. With the pump switched on and no tones applied, the noise floor at the digitizer rises by $Gn_{\mathrm{sys}}/n_{\mathrm{sys}}^{(0)} \approx 10.7$ dB (the noise-visibility ratio), the bench signature that the amplified quantum noise of the JPA dominates the HEMT noise \cite{ref11}; the signal rises by 20 dB, so that the difference, 9.3 dB, is the SNR improvement of Sec.~III F. With the squeezer switched on, the noise of the measured quadrature, observed with a phase-sensitive detector or as the variance of the $I$ quadrature in the digitizer, drops by a further 6.2 dB, the difference between the phase-sensitive and the squeezing-enhanced SNR improvements, while the noise of the conjugate quadrature rises. On a scalar spectrum analyzer, which averages over both quadratures, the squeezing is invisible, and the noise even increases. This is why squeezing must be characterized with a phase-sensitive (homodyne) measurement, and why the readout must be phase-sensitive to benefit from it. In summary, for multiplexed readout the SNAIL array offers the largest power headroom, the weakest intermodulation and a stable, symmetric gain trace, and squeezing adds a factor of about two in readout speed at every $N_{q}$, provided that the squeezing is broadband and phase-stable; the latter again favors the SNAIL, whose quadrature angle is about 400 times less sensitive to pump drifts than that of the Blochnium.

\begin{figure*}[tb]
\centering
\includegraphics[width=\textwidth]{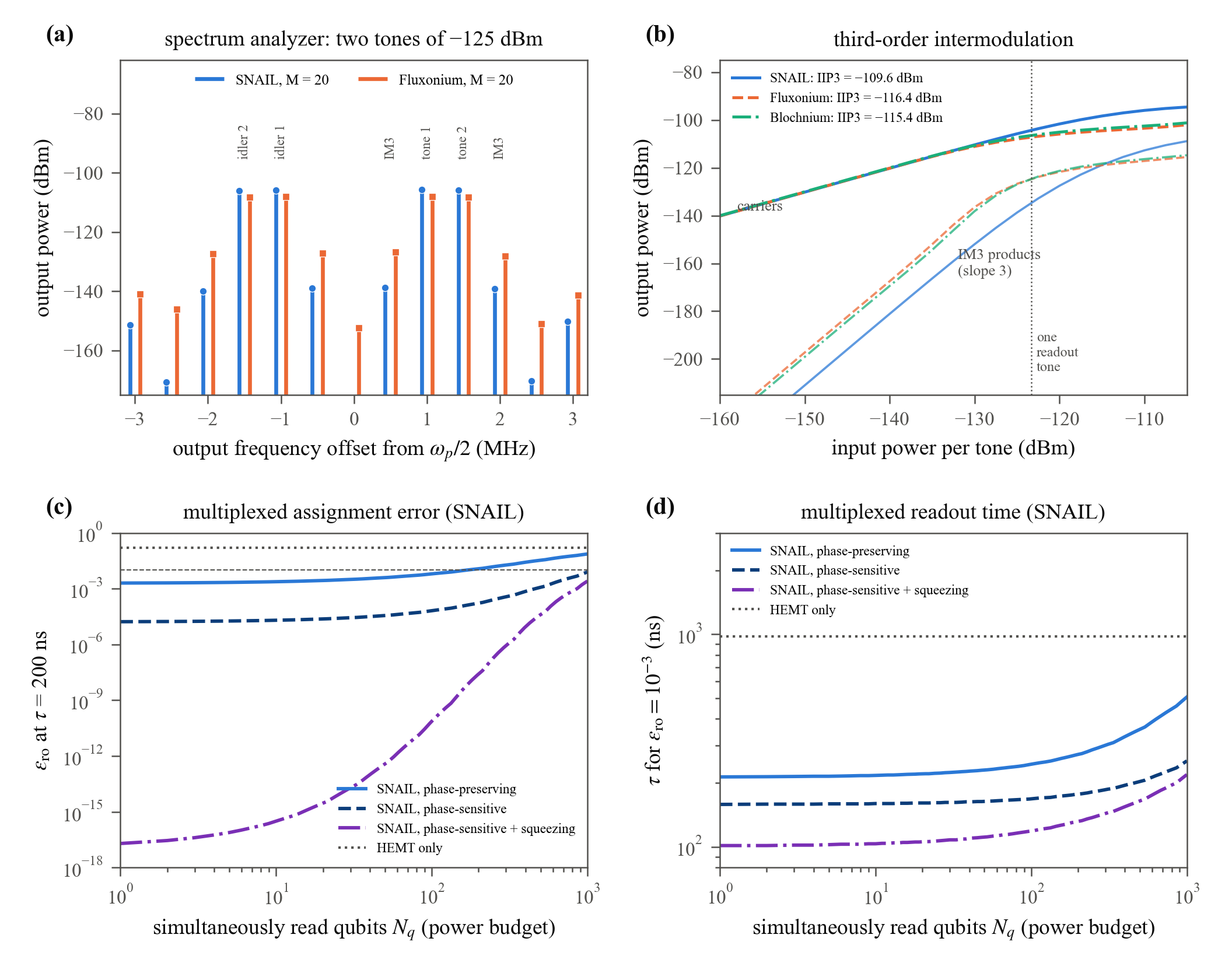}
\caption{Frequency-multiplexed readout seen as a signal. (a) Output spectrum of a two-tone test (tones 1.0 and 1.5 MHz above $\omega_{p}/2$, $-125$ dBm each) for the SNAIL and fluxonium arrays $(M = 20)$: carriers, their idlers and third-order intermodulation (IM3) products. (b) Output power of a carrier (thick lines) and of the IM3 product at $2\delta_{1} - \delta_{2}$ (thin lines) versus the input power per tone; $\mathrm{IIP}_{3}$ from the extrapolated low-power lines. (c) Assignment error at $\tau = 200$ ns and (d) integration time for $\varepsilon_{\mathrm{ro}} = 10^{-3}$ of the SNAIL array versus the number of simultaneously read qubits (power budget, $P_{\mathrm{in}} = P_{r} + 10$ $\log_{10}N_{q})$ for phase-preserving, phase-sensitive and squeezing-enhanced detection; dotted: HEMT-only chain.}
\label{fig:11}
\end{figure*}

\end{document}